\PassOptionsToPackage{table}{xcolor}
\documentclass[a4paper,onecolumn,11pt]{quantumarticle}
\pdfoutput=1
\usepackage[utf8]{inputenc}
\usepackage[english]{babel}
\usepackage[T1]{fontenc}
\usepackage{amsmath,amssymb,amsfonts,amsthm}
\usepackage{graphicx,textcomp}
\usepackage{float,algorithm,algpseudocode}
\makeatletter
\def\ftype@algorithm{4}
\makeatother
\usepackage{booktabs,multirow,makecell,array,tabularx}
\usepackage{xcolor,xspace,adjustbox,tikz,etoolbox}
\usetikzlibrary{calc,arrows.meta,decorations.pathreplacing}
\usepackage[numbers,sort&compress]{natbib}
\usepackage{hyperref}
\hypersetup{allcolors=black}
\usepackage{microtype}

\theoremstyle{plain}
\newtheorem{theorem}{Theorem}
\newtheorem{proposition}{Proposition}
\theoremstyle{definition}
\newtheorem{definition}{Definition}
\newtheorem{property}{Property}

\newcommand{\notationentry}[2]{%
  \par\noindent\begin{tabularx}{\linewidth}{@{}>{\raggedright\arraybackslash}p{.36\linewidth}@{\hspace{.025\linewidth}}>{\raggedright\arraybackslash}X@{}}
    #1 & #2
  \end{tabularx}\par\smallskip}

\newcommand{\SHAL}{\textsf{LOWER}\xspace}
\newcommand{\CNOTgate}[2]{\red{\mathrm{CNOT}(#1,#2)}}

\definecolor{stateblue}{RGB}{225,237,248}
\definecolor{scoreblue}{RGB}{70,120,170}
\definecolor{opgray}{RGB}{242,242, 242}
\definecolor{layergreen}{RGB}{225,241,228}
\definecolor{updateRed}{RGB}{185,65,55}
\definecolor{updateGreen}{RGB}{55,135,75}

\definecolor{swkeep}{RGB}{238,240,243}
\definecolor{swwindow}{RGB}{205,226,245}
\definecolor{swboundary}{RGB}{250,218,171}
\definecolor{swreplacement}{RGB}{208,235,215}

\tikzset{
  keepfill/.style={fill=swkeep},
  windowfill/.style={fill=swwindow},
  boundaryfill/.style={fill=swboundary},
  replacementfill/.style={fill=swreplacement}
}
\newcommand{\SWLayer}[6]{%
\begin{scope}[shift={(#1,#2)}]
\path[fill=#4](0,0) rectangle (0.68,0.34);
\path[fill=#5](0,0.34) rectangle (0.68,0.68);
\path[fill=#6](0,0.68) rectangle (0.68,1.02);
\draw[black!60,rounded corners=1pt,line width=0.55pt]
  (0,0) rectangle (0.68,1.02);
\draw[black!35,line width=0.4pt]
  (0,0.34)--(0.68,0.34)
  (0,0.68)--(0.68,0.68);
\node[font=\scriptsize] at (0.34,0.17) {$e$};
\node[font=\scriptsize] at (0.34,0.51) {$e$};
\node[font=\scriptsize] at (0.34,0.85) {$e$};
\node[font=\scriptsize,anchor=north]
  at (0.34,-0.10) {$L_{#3}$};
\end{scope}}

\newcommand{\SWReplacement}[3]{%
\begin{scope}[shift={(#1,#2)}]
\path[fill=#3](0,0) rectangle (0.68,1.02);
\draw[black!60,rounded corners=1pt,line width=0.55pt]
  (0,0) rectangle (0.68,1.02);
\draw[black!35,line width=0.4pt]
  (0,0.34)--(0.68,0.34)
  (0,0.68)--(0.68,0.68);
\node[font=\scriptsize] at (0.34,0.17) {$e$};
\node[font=\scriptsize] at (0.34,0.51) {$e$};
\node[font=\scriptsize] at (0.34,0.85) {$e$};
\end{scope}}

\newcommand{\SWRemnant}[4]{%
\begin{scope}[shift={(#1,#2)}]
\path[fill=white](0,0) rectangle (0.68,1.02);
\path[fill=#4](0,#3) rectangle (0.68,{#3+0.34});
\draw[black!60,rounded corners=1pt,line width=0.55pt]
  (0,0) rectangle (0.68,1.02);
\draw[black!35,line width=0.4pt]
  (0,0.34)--(0.68,0.34)
  (0,0.68)--(0.68,0.68);
\node[font=\scriptsize] at (0.34,{#3+0.17}) {$e$};
\node[font=\scriptsize,anchor=north]
  at (0.34,-0.10) {$+1$};
\end{scope}}

\newcommand{\red}[1]{\textcolor{black}{#1}}
\newcommand{\blue}[1]{\textcolor{black}{#1}}

\newenvironment{circuitstable}[1]{%
  \par\noindent\hspace*{\dimexpr(\linewidth-#1)/2\relax}%
  \begin{minipage}{#1}%
  \captionsetup{type=table}%
}{%
  \end{minipage}\par
}
\begin{document}

\title{Synthesizing Low-Depth Quantum Circuits of Linear Layers}
\author[1]{Namil Kim}
\author[2]{Seungjun Baek}
\author[1]{Wonwoo Song}
\author[1,3]{Jongsung Kim}
\email[Corresponding author: ]{jskim@kookmin.ac.kr}
\affiliation[1]{Department of Cyber Security, Kookmin University, Seoul 02707, Republic of Korea}
\affiliation[2]{Department of Financial Information Security, Kookmin University, Seoul 02707, Republic of Korea}
\affiliation[3]{Department of Information Security, Cryptology, and Mathematics, Kookmin University, Seoul 02707, Republic of Korea}
\listcsadd{author1affiliations}{\ensuremath{\ast}}
\listcsadd{author2affiliations}{\ensuremath{\ast}}
\newcommand{\articlekeywords}{Advanced Encryption Standard (AES), ancilla-free \red{CNOT} circuits, cryptographic linear layers, low-depth \red{quantum} circuit synthesis.}
\maketitle
\insert\footins{%
  \hsize=\columnwidth
  \sffamily\footnotesize\noindent
  \textsuperscript{\ensuremath{\ast}}\,These two authors contributed equally to this work.\par
  \vspace{0.5\baselineskip}%
}

\begin{abstract}
We present \SHAL (Layer-wise Optimization With Exploration and Refinement), a matrix-decomposition framework for synthesizing low-depth\red{, ancilla-free controlled-NOT (CNOT)} circuits for cryptographic linear layers.
\SHAL jointly selects compatible row or column operations from the same matrix state and updates the matrix once per layer.
It combines probabilistic exploration during layer construction with depth-oriented local refinement and global rescheduling to reduce circuit depth and \red{CNOT gate count}.
Across 73 targets, \SHAL improves the best reported \blue{\red{CNOT} depth} for 45, matches it for 14, and provides the first reported \red{ancilla-free CNOT} circuits for the remaining 14.
For the MixColumn transformation of the Advanced Encryption Standard (AES), \SHAL reduces depth from 10 to 9 and \red{CNOT gate count} from 105 to 98 relative to the previous depth-oriented circuit.
\blue{Our circuit for the full \(320\times320\) Ascon linear layer uses 1,326 \red{CNOT gates} at depth 15.}
\blue{For all four SHA-256 linear functions, \SHAL improves on prior \red{ancilla-free CNOT} circuits in both depth and \red{CNOT gate count}.
To our knowledge, it also provides the first reported \red{ancilla-free CNOT} circuits for all four SHA-512 linear functions.}
\red{We further evaluate the impact of our optimized MixColumn circuits on the overall gate count and depth of existing quantum implementations of AES-128.}
\end{abstract}

\par\smallskip
\noindent{\small\textbf{Keywords}\enspace\articlekeywords\par}
\section{Introduction}
\label{sec:introduction}

\red{A quantum circuit for a symmetric-key primitive typically implements both nonlinear components, such as S-boxes, and linear components that provide diffusion and mixing.}
\red{Because these components recur across multiple rounds, reducing their gate count or depth can lower the cost of the entire quantum circuit.}
Therefore, substantial effort has been devoted to both types of components.
For nonlinear components, the AES~\cite{AES} S-box has been a primary target~\cite{ReyTahAsh18,TCHES:HadBlo25,TCHES:JBKK25,TCHES:KBJHK25}.
For linear components, MixColumn has been a common benchmark for synthesizing circuits with low \red{CNOT gate count} and depth~\cite{ToSC:XZLBZ20,zhu2023optimizing,ToSC:YWSZZ24,AC:LPZW23,AC:ShiFen24,ZSWS24,ToSC:XuSun26}.

\red{We consider ancilla-free CNOT circuits that implement invertible linear transformations over \(\mathbb F_2\).}
\red{For an invertible \(n\times n\) binary matrix \(M\), the circuit maps \(\lvert x\rangle\) to \(\lvert Mx\rangle\) on the same \(n\) logical qubits.}
\red{On computational basis states, a CNOT gate with control qubit \(q_j\) and target qubit \(q_i\) updates \(x_i\leftarrow x_i\oplus x_j\) and leaves all other entries of \(x\) unchanged.}
\red{This update corresponds to an in-place XOR operation in the classical binary circuit model of~\cite{ToSC:JPST17}.}

\red{A CNOT layer consists of gates acting on disjoint pairs of qubits, so each qubit participates in at most one gate per layer.}
\red{We measure circuit size by the CNOT gate count and logical depth by the number of CNOT layers~\cite{zhu2023optimizing,ToSC:YWSZZ24}.}
\red{Under the same parallelism model, an ancilla-free CNOT circuit corresponds to a classical in-place XOR circuit with the same gate count and logical depth, and vice versa.}
\red{For quantum implementations, our circuits can be used without modification in both the NOT--CNOT--Toffoli (NCT) and Clifford+\(T\) gate sets, since both include CNOT.}
\red{Reducing the CNOT depth of linear layers is particularly important in Grover-based key search, where the encryption circuit is repeatedly evaluated as part of the quantum oracle~\cite{STOC:Grover96,PQCRYPTO:GLRS16,EC:JNRV20,LPS20}.}

\red{For ancilla-free CNOT circuits implementing invertible \(n\times n\) binary matrices, Patel et al.~\cite{PMH08} and Jiang et al.~\cite{Jiang20} established asymptotically optimal worst-case upper bounds of \(O(n^2/\log n)\) on the CNOT gate count and \(O(n/\log n)\) on the logical depth, respectively.}
However, despite recent progress, synthesizing low-depth linear components remains challenging.
\red{Circuit depth depends both on the choice of CNOT gates and on how they are grouped into parallel layers.}
The prior matrix-reduction methods evaluated here are all \emph{operation-wise}: each selected operation is immediately applied, after which the current matrix and candidate scores are updated before the next selection.
The framework of~\cite{ToSC:XZLBZ20}, primarily developed to reduce the \red{CNOT gate count}, and subsequent methods considering circuit depth~\cite{ToSC:YWSZZ24,AC:ShiFen24,ToSC:XuSun26} retain an operation-wise synthesis paradigm.
Consequently, even mutually compatible operations are evaluated on successively modified matrix states rather than jointly from a common state, making the resulting parallel structure sensitive to the order of local selections.
These observations motivate a \emph{layer-wise} framework that jointly selects compatible operations from a common matrix state and updates the matrix only after a complete layer is formed.

\subsection{Contributions}
In this paper, our contributions are summarized in the following \textcolor{black}{two} points.

\begin{enumerate}
    \item \textbf{Layer-Wise Synthesis and Refinement Framework for Shallow and Compact \red{Ancilla-Free CNOT} Circuits (\SHAL).}
    \SHAL takes either a target matrix or \red{a CNOT} circuit as input and produces an \red{ancilla-free CNOT} circuit, treating depth as the primary objective and \red{CNOT gate count} as the secondary objective \red{by default}.
    Unlike existing operation-wise approaches, \SHAL jointly evaluates compatible operations from a common matrix state and updates the matrix only after a complete layer is formed. 
    To guide layer construction, \SHAL evaluates operations by their induced changes in Hamming weight-based scores and considers compatible operations according to their combined gain. 
    When no positive-gain operation exists, \SHAL explores zero-gain operations to escape score plateaus before falling back to Gaussian elimination. 
    For further refinement, \SHAL uses layer-based sliding-window resynthesis over complete consecutive layers and globally reschedules the fixed \red{CNOT gates} using CP-SAT.
    We \red{develop} a fully automated implementation of \SHAL and \red{make} all reported circuits \red{publicly available} to support the re-evaluation of existing linear layers.
    
    \item \textbf{Improved Low-Depth \red{Ancilla-Free CNOT} Circuits for AES, Ascon, \mbox{SHA-2}, and Broader Benchmarks.}
    
    We evaluate \SHAL on 73 linear transformations, including AES~\cite{AES} MixColumn, the Ascon~\cite{NIST:SP800232} and \mbox{SHA-2}~\cite{FIPS180-4} linear functions, other existing primitives' and standalone diffusion matrices.
    For AES MixColumn, \SHAL obtains four \red{ancilla-free CNOT} circuits, with \((\mathcal D,\red{\mathcal G})\) equal to \((9,98)\), \((10,96)\), \((16,91)\), and \red{\((17,90)\)}, where \(\mathcal D\) and \(\red{\mathcal G}\) denote the \red{circuit depth} and \red{CNOT gate count}, respectively.
    The depth-oriented \((9,98)\) circuit improves both metrics over the previous \((10,105)\) result~\cite{ZSWS24,ToSC:XuSun26}, reducing the depth by \(10.00\%\) and the \red{CNOT gate count} by \(6.67\%\).
    At the other end, the \red{\((17,90)\)} circuit reduces the minimum reported \red{CNOT gate count} from 91 to 90 while reducing the corresponding depth from 35 to \red{17}~\cite{ToSC:YWSZZ24}.
    \red{At depth 16, the CNOT gate count decreases from 98~\cite{AC:LPZW23} to 91 (\(7.14\%\)).}
    \red{At depth 10, it decreases from 105 to 96 (\(8.57\%\)).}
    \red{These four circuits offer different trade-offs between CNOT gate count and depth.}
    \red{Appendix~\ref{app:CNOT-circuit-for-AES-MixColumns} lists their CNOT gate sequences.}
    \red{For the full \(320\times320\) Ascon linear layer, \SHAL achieves a CNOT gate count of 1,326 and a depth of 15.
    Compared with the lowest-depth prior circuit~\cite{BCC+24}, \SHAL reduces the CNOT gate count of 1,619 by \(18.10\%\) and the depth of 106 by \(85.85\%\).
    It also reduces the minimum previously reported CNOT gate count of 1,595~\cite{royquantum} by \(16.87\%\).}
   For the \mbox{SHA-2} linear functions, \SHAL reduces the minimum reported depth of the SHA-256 circuits by \(58.62\%\)--\(71.43\%\) and the minimum reported \red{CNOT gate count} by \(3.49\%\)--\(7.69\%\).
    \textcolor{black}{Jang et al.~\cite{jang2025quantum} describe out-of-place
    circuits for the SHA-256 linear functions and state that their approach
    also applies to SHA-512. To our knowledge, \SHAL provides the first
    explicit \red{ancilla-free CNOT} circuits for all four SHA-512 linear functions.}
    Table~\ref{tab:linear-circuit-comparison} compares these results with
    prior \red{ancilla-free CNOT circuits}.
    Across the remaining benchmarks, \SHAL improves the best reported depth for most comparable targets and matches the best depth for the remaining targets without increasing the \red{CNOT gate count}.
    Furthermore, \SHAL provides concrete \red{ancilla-free CNOT} circuits for several previously unreported $64\times 64$ linear components.
    Note that out-of-place implementations are outside the scope of these linear circuit comparisons.
    \red{We also evaluate the impact of replacing the original MixColumn circuits with ours on the overall gate count and depth of a forward AES-128 evaluation.}
\begin{table}[!tp]
\centering
\caption{Comparison of \red{ancilla-free CNOT} circuits for AES MixColumn, Ascon\red{,} and \mbox{SHA-2} linear functions.
$\mathcal{W}$, $\mathcal{D}$, and $\red{\mathcal{G}}$ denote the \red{number of logical qubits}, \red{circuit depth}, and \red{CNOT gate count}, respectively.
\red{The last column of each panel gives the product $\mathcal{D}\mathcal{G}$.}}
\label{tab:linear-circuit-comparison}

\begingroup
\footnotesize
\setlength{\tabcolsep}{2pt}
\setlength{\arrayrulewidth}{0.28pt}
\renewcommand{\arraystretch}{1.02}
\newcommand{\circuitmetricheaders}{%
  \makebox[1.8em][r]{$\mathcal{W}$} &
  \makebox[1.8em][r]{$\mathcal{D}$} &
  \makebox[2.6em][r]{$\red{\mathcal{G}}$} &
  \makebox[3.8em][r]{$\red{\mathcal{D}\mathcal{G}}$}}
\begin{minipage}{\textwidth}
\centering
\hrule height \heavyrulewidth
\vspace{2.5pt}
\textbf{AES MixColumn}\par
\vspace{2.5pt}
\hrule height \lightrulewidth
\vspace{1pt}
\begin{minipage}[t]{0.487\linewidth}
\centering
\begin{tabular*}{\linewidth}[t]{@{}l@{\extracolsep{\fill}}r@{\extracolsep{0pt}\hspace{1em}}r@{\hspace{1em}}r@{\hspace{1em}}r@{}}
Source & \circuitmetricheaders \\
\midrule
\cite{almazrooie2018quantum} & 32 & 200 & 275 & 55,000 \\
\cite{EC:JNRV20} & 32 & 111 & 277 & 30,747 \\
\cite{PQCRYPTO:GLRS16,AC:ZWSLW20} & 32 & 39 & 277 & 10,803 \\
\cite{ToSC:YWSZZ24} & 32 & 35 & 91 & 3,185 \\
\cite{ToSC:XZLBZ20} & 32 & 30 & 92 & 2,760 \\
\cite{zhu2023optimizing} & 32 & 28 & 92 & 2,576 \\
\textbf{This work} & 32 & \textbf{\red{17}} & \textbf{90} & \textbf{\red{1,530}} \\
\end{tabular*}
\end{minipage}\hfill\vrule width 0.28pt\hfill%
\begin{minipage}[t]{0.487\linewidth}
\centering
\begin{tabular*}{\linewidth}[t]{@{}l@{\extracolsep{\fill}}r@{\extracolsep{0pt}\hspace{1em}}r@{\hspace{1em}}r@{\hspace{1em}}r@{}}
Source & \circuitmetricheaders \\
\midrule
\cite{AC:LPZW23} & 32 & 16 & 98 & 1,568 \\
\textbf{This work} & 32 & \textbf{16} & \textbf{91} & \textbf{1,456} \\
\cite{ToSC:YWSZZ24} & 32 & 13 & 98 & 1,274 \\
\cite{AC:ShiFen24} & 32 & 10 & 131 & 1,310 \\
\cite{ZSWS24,ToSC:XuSun26} & 32 & 10 & 105 & 1,050 \\
\textbf{This work} & 32 & \textbf{10} & \textbf{96} & \textbf{960} \\
\textbf{This work} & 32 & \textbf{9} & \textbf{98} & \textbf{882} \\
\end{tabular*}
\end{minipage}\par
\vspace{4pt}
\hrule height \lightrulewidth
\vspace{2.5pt}
\begin{minipage}[t]{0.487\linewidth}
\centering
\begin{tabular*}{\linewidth}[t]{@{}c@{\hspace{.45em}}c@{\extracolsep{\fill}}r@{\extracolsep{0pt}\hspace{.35em}}r@{\hspace{.35em}}r@{\hspace{.35em}}r@{}}
\multicolumn{6}{c}{\textbf{Ascon}}\\
\midrule
Component & Source & \circuitmetricheaders \\
\midrule
\multirow{4}{*}{$\Sigma_0$} & \multirow{3}{*}{\cite{BCC+24}} & 64 & 122 & 303 & 36,966 \\
 &  & 64 & 96 & 317 & 30,432 \\
 &  & 64 & 94 & 336 & 31,584 \\
\cline{2-6}
 & \textbf{This work} & 64 & \textbf{15} & \textbf{240} & \textbf{3,600} \\
\specialrule{0.5pt}{0.9pt}{0.9pt}
\multirow{3}{*}{$\Sigma_1$} & \multirow{2}{*}{\cite{BCC+24}} & 64 & 104 & 332 & 34,528 \\
 &  & 64 & 100 & 343 & 34,300 \\
\cline{2-6}
 & \textbf{This work} & 64 & \textbf{15} & \textbf{285} & \textbf{4,275} \\
\specialrule{0.5pt}{0.9pt}{0.9pt}
\multirow{3}{*}{$\Sigma_2$} & \multirow{2}{*}{\cite{BCC+24}} & 64 & 126 & 274 & 34,524 \\
 &  & 64 & 93 & 325 & 30,225 \\
\cline{2-6}
 & \textbf{This work} & 64 & \textbf{15} & \textbf{282} & \textbf{4,230} \\
\specialrule{0.5pt}{0.9pt}{0.9pt}
\multirow{3}{*}{$\Sigma_3$} & \multirow{2}{*}{\cite{BCC+24}} & 64 & 80 & 299 & 23,920 \\
 &  & 64 & 79 & 300 & 23,700 \\
\cline{2-6}
 & \textbf{This work} & 64 & \textbf{15} & \textbf{260} & \textbf{3,900} \\
\specialrule{0.5pt}{0.9pt}{0.9pt}
\multirow{3}{*}{$\Sigma_4$} & \multirow{2}{*}{\cite{BCC+24}} & 64 & 125 & 342 & 42,750 \\
 &  & 64 & 106 & 346 & 36,676 \\
\cline{2-6}
 & \textbf{This work} & 64 & \textbf{15} & \textbf{259} & \textbf{3,885} \\
\specialrule{0.5pt}{0.9pt}{0.9pt}
\multirow{3}{*}{Linear layer$^{\dagger}$} & \cite{royquantum} & 320 & 119 & 1,595 & 189,805 \\
\cline{2-6}
 & \cite{BCC+24} & 320 & 106 & 1,619 & 171,614 \\
\cline{2-6}
 & \textbf{This work} & 320 & \textbf{15} & \textbf{1,326} & \textbf{19,890} \\
\end{tabular*}
\end{minipage}\hfill\vrule width 0.28pt\hfill%
\begin{minipage}[t]{0.487\linewidth}
\centering
\begin{tabular*}{\linewidth}[t]{@{}c@{\hspace{.45em}}c@{\extracolsep{\fill}}r@{\extracolsep{0pt}\hspace{.35em}}r@{\hspace{.35em}}r@{\hspace{.35em}}r@{}}
\multicolumn{6}{c}{\textbf{SHA-2}}\\
\midrule
Component & Source & \circuitmetricheaders \\
\midrule
\multirow{4}{*}{SHA-256 $\Sigma_0$} & \cite{lee2023t} & 32 & 55 & 166 & 9,130 \\
\cline{2-6}
 & \multirow{2}{*}{\cite{BCC+24}} & 32 & 36 & 107 & 3,852 \\
 &  & 32 & 35 & 111 & 3,885 \\
\cline{2-6}
 & \textbf{This work} & 32 & \textbf{10} & \textbf{102} & \textbf{1,020} \\
\specialrule{0.5pt}{0.9pt}{0.9pt}
\multirow{4}{*}{SHA-256 $\Sigma_1$} & \cite{lee2023t} & 32 & 44 & 166 & 7,304 \\
\cline{2-6}
 & \multirow{2}{*}{\cite{BCC+24}} & 32 & 37 & 111 & 4,107 \\
 &  & 32 & 29 & 115 & 3,335 \\
\cline{2-6}
 & \textbf{This work} & 32 & \textbf{12} & \textbf{107} & \textbf{1,284} \\
\specialrule{0.5pt}{0.9pt}{0.9pt}
\multirow{4}{*}{SHA-256 $\sigma_0$} & \cite{lee2023t} & 32 & 50 & 193 & 9,650 \\
\cline{2-6}
 & \multirow{2}{*}{\cite{BCC+24}} & 32 & 37 & 104 & 3,848 \\
 &  & 32 & 32 & 109 & 3,488 \\
\cline{2-6}
 & \textbf{This work} & 32 & \textbf{11} & \textbf{96} & \textbf{1,056} \\
\specialrule{0.5pt}{0.9pt}{0.9pt}
\multirow{4}{*}{SHA-256 $\sigma_1$} & \cite{lee2023t} & 32 & 40 & 142 & 5,680 \\
\cline{2-6}
 & \multirow{2}{*}{\cite{BCC+24}} & 32 & 43 & 86 & 3,698 \\
 &  & 32 & 31 & 101 & 3,131 \\
\cline{2-6}
 & \textbf{This work} & 32 & \textbf{10} & \textbf{83} & \textbf{830} \\
\specialrule{0.5pt}{0.9pt}{0.9pt}
SHA-512 $\Sigma_0$ & \textbf{This work} & 64 & \textbf{16} & \textbf{258} & \textbf{4,128} \\
\specialrule{0.5pt}{0.9pt}{0.9pt}
SHA-512 $\Sigma_1$ & \textbf{This work} & 64 & \textbf{16} & \textbf{253} & \textbf{4,048} \\
\specialrule{0.5pt}{0.9pt}{0.9pt}
SHA-512 $\sigma_0$ & \textbf{This work} & 64 & \textbf{14} & \textbf{220} & \textbf{3,080} \\
\specialrule{0.5pt}{0.9pt}{0.9pt}
SHA-512 $\sigma_1$ & \textbf{This work} & 64 & \textbf{14} & \textbf{218} & \textbf{3,052} \\
\end{tabular*}
\end{minipage}\par
\vspace{2pt}
\hrule height \heavyrulewidth
\vspace{3pt}
{\footnotesize\raggedright $^{\dagger}$ Parallel composition of the five $64\times64$ Ascon
linear functions, minimizing overall depth first and total \red{CNOT gate count} second.\par}
\end{minipage}
\endgroup
\end{table}

\end{enumerate}

\subsection{Organization}
Section~\ref{sec:preliminaries} reviews the notation, the connection between elementary operations and \red{CNOT} circuits, and previous matrix decomposition and depth-oriented optimization methods.
Section~\ref{sec:low_depth_synthesis} presents the proposed \SHAL framework and discusses its advantages over prior synthesis methods.
Section~\ref{sec:benchmarks_circuit_evaluation} evaluates \SHAL on random matrices and cryptographic linear layers and examines its implications for quantum AES.
Finally, Section~\ref{sec:conclusion} concludes the paper.

\section{Preliminaries}
\label{sec:preliminaries}
In this section, we introduce the notation and algebraic background used throughout this paper.
We then review prior approaches for synthesizing and optimizing \red{CNOT} circuits.

\subsection{Notation}
\notationentry{\(\mathbb{F}_2\)}{the finite field with elements \(0\) and \(1\).}
\notationentry{\(\mathrm{GL}(n,\mathbb{F}_2)\)}{the set of all invertible \(n\times n\) matrices over
\(\mathbb{F}_2\).}
\notationentry{\(I\)}{the identity matrix over \(\mathbb{F}_2\).}
\notationentry{\(E(i\leftrightarrow j)\)}{the elementary matrix obtained by exchanging rows \(i\) and \(j\) of
the identity matrix.}
\notationentry{\(E(i+j)\)}{the elementary matrix obtained by adding row \(j\) to row \(i\) of
the identity matrix.}
\notationentry{\(\tau\in\{\mathrm{row},\mathrm{col}\}\)}{the operation type, either row or column.}
\notationentry{\(e=(d,s,\tau)\)}{an operation candidate with destination index \(d\), source index \(s\),
and operation type \(\tau\), where \(d\neq s\).}
\notationentry{\(L=\{e_0,\blue{e_1},\ldots,e_t\}\)}{a layer consisting of operation candidates \(e_i=(d_i,s_i,\tau_i)\);
\(e_i\) corresponds to \(E(d_i+s_i)\) for \(\tau_i=\mathrm{row}\).}
\notationentry{\(M\)}{the current matrix during the reduction process.}
\notationentry{\(R_i\) (or \(C_i\))}{the \(i\)-th row (or column) of \(M\).}
\notationentry{\(M^{t}\)}{the matrix state after the $t$-th update during reduction, where \(M^{0}\) denotes the input target matrix.}
\notationentry{\(M_{e}\)}{the matrix state after applying operation $e$.}
\notationentry{\(M_L\)}{the matrix state obtained by applying all operations in \(L\) to \(M\).}
\notationentry{\(P\)}{the permutation matrix obtained at the end of the reduction process.}
\notationentry{\(\mathcal{C}\)}{an \red{ancilla-free CNOT} circuit implementing a binary linear transformation.}
\notationentry{\(\CNOTgate{s}{d}\)}{\red{a CNOT gate with control qubit \(q_s\) and target qubit \(q_d\).}}
\notationentry{\(\mathcal{D}(\mathcal{C})\), \(\red{\mathcal{G}}(\mathcal{C})\)}{the \red{circuit depth} and \red{CNOT gate count} of \(\mathcal{C}\), respectively.}

\subsection{Elementary-Matrix Decomposition and \red{CNOT} Circuits}
\label{subsec:matrix_operations_as_sequences}

Elementary row and column operations over a finite field are classified into three types. Because this paper considers only invertible linear transformations over $\mathbb{F}_2$, we use the following elementary row (or column) operations\footnote{We follow the conventional numbering of elementary
operations. Type-2 scaling is trivial over $\mathbb{F}_2$ because the only
nonzero scalar is $1$.}:
\[
\adjustbox{max width=\linewidth}{$\displaystyle
\begin{array}{ll}
\text{type-1:} &
R_i \leftrightarrow R_j
\quad
\left(\text{or } C_i \leftrightarrow C_j\right), \\[1.5mm]
\text{type-3:} &
R_i \leftarrow R_i + R_j,\quad i\neq j
\quad
\left(\text{or } C_i \leftarrow C_i + C_j\right).
\end{array}
$}
\]
\red{The elementary matrix \(E(i+j)\) implements the CNOT gate \(\CNOTgate{j}{i}\) on computational basis states.}
The matrices \(E(i\leftrightarrow j)\) and \(E(i+j)\) correspond to type-1 and type-3 operations, respectively.
Left (resp.\ right) multiplication by these matrices yields the \red{following row} (resp.\ column) operations:
\[
\adjustbox{max width=\linewidth}{$\displaystyle
\begin{aligned}
E(i\leftrightarrow j)M
&\;\Longleftrightarrow\;
R_i \leftrightarrow R_j,\quad
E(i+j)M
&\;\Longleftrightarrow\;
R_i \leftarrow R_i + R_j,\\
ME(i\leftrightarrow j)
&\;\Longleftrightarrow\;
C_i \leftrightarrow C_j,\quad
ME(i+j)
&\;\Longleftrightarrow\;
C_j \leftarrow C_i + C_j.
\end{aligned}
$}
\]
Note that the index order is reversed for right multiplication: \(E(i+j)M\) updates row \(i\) using row \(j\), whereas \(ME(i+j)\) updates column \(j\) using column \(i\).
Therefore, \(e=(d,s,\tau)\) is equivalent to \(E(d+s)M\) when
\(\tau=\mathrm{row}\) and to \(ME(s+d)\) when \(\tau=\mathrm{col}\). 



The following theorem states that any invertible matrix can be expressed as
a product of elementary matrices.

\begin{theorem}[{\cite[Theorem~1.2.16]{Art11}}]
\label{thm:elementary_decomposition}
Any $M\in\mathrm{GL}(n,\mathbb{F})$ can be transformed into the identity matrix by elementary row operations. Equivalently, there exist finitely many elementary matrices $E_0,\ldots,E_k$ such that
\[
    M = E_0E_1\cdots E_k .
\]

\end{theorem}
Specializing Theorem~\ref{thm:elementary_decomposition} to $\mathbb{F}_2$, every $M \in GL(n,\mathbb{F}_2)$ can be reduced to the identity using only type-1 and type-3 elementary operations.
The following property demonstrates how these two types of elementary matrices can be interchanged by relabeling indices.

\begin{property}[{\cite[Property~1]{ToSC:XZLBZ20}}]
\label{prop:commutative_transfer}
Let $f_{k,l}$ be the index permutation defined as follows.
\[
    f_{k,l}(x)
    =
    \begin{cases}
        k, & x=l,\\
        l, & x=k,\\
        x, & \text{otherwise}.
    \end{cases}
\]
Then, the following identities hold.
\[
    E(i+j)E(k \leftrightarrow l)
    =
    E(k \leftrightarrow l)E(f_{k,l}(i)+f_{k,l}(j)),
\]
\[
    E(k \leftrightarrow l)E(i+j)
    =
    E(f_{k,l}(i)+f_{k,l}(j))E(k \leftrightarrow l).
\]
\end{property}
Property~\ref{prop:commutative_transfer} allows adjacent type-1 and type-3 elementary matrices to be interchanged by relabeling indices. Repeated application of this property yields the following decomposition theorem.
\begin{theorem}[{\cite[Theorem~2]{ToSC:XZLBZ20}}]
\label{thm:xzl_type3_type1_decomposition}
Any $M\in\mathrm{GL}(n,\mathbb{F}_2)$ admits the following decomposition into type-3 and type-1 elementary matrices:
\[
\adjustbox{max width=\linewidth}{$\displaystyle
    M
    =
    E(i_t+j_t)\cdots E(i_0+j_0)
    E(i'_s\leftrightarrow j'_s)\cdots E(i'_0\leftrightarrow j'_0).
$}
\]
\end{theorem}
Theorem~\ref{thm:xzl_type3_type1_decomposition} expresses \(M\) as a product of type-3 elementary matrices and a permutation matrix \(P\) generated by type-1 operations.
Rather than constructing this product directly, we consider reducing \(M\) to \(P\) by applying type-3 operations to its rows and columns.
Suppose that the selected operations satisfy
\[
\adjustbox{max width=\linewidth}{$\displaystyle
    E(i_k+j_k)\cdots E(i_0+j_0)
    M
    E(i'_0+j'_0)\cdots E(i'_\ell+j'_\ell)
    =
    P.
$}
\]
Because every type-3 elementary matrix is self-inverse over \(\mathbb{F}_2\), this equation yields
\[
\adjustbox{max width=\linewidth}{$\displaystyle
    M
    =
    E(i_0+j_0)\cdots E(i_k+j_k)
    P
    E(i'_\ell+j'_\ell)\cdots E(i'_0+j'_0).
$}
\]
By repeatedly applying Property~\ref{prop:commutative_transfer}, the type-3 matrices on the right of \(P\) can be moved to its left with appropriately relabeled indices.
Therefore,
\[
\adjustbox{max width=\linewidth}{$\displaystyle
    M
    =
    E(i_0+j_0)\cdots E(i_k+j_k)
    E(\hat{i}_\ell+\hat{j}_\ell)\cdots
    E(\hat{i}_0+\hat{j}_0)P.
$}
\]
\red{We implement \(P\) by relabeling the logical qubits.}
\red{Thus, each selected row or column addition contributes one CNOT gate, and each layer of type-3 operations contributes one CNOT layer in the direct implementation.}

After circuit construction, the method of~\cite{ToSC:XZLBZ20} uses swapping rules and seven reduction properties to reduce the \red{CNOT gate count}.
The subsequent work~\cite{ToSC:YWSZZ24} introduced five additional reduction properties.
These swapping and reduction properties are summarized in
Properties~\ref{prop:swapping_xzl} and~\ref{prop:reduction_properties},
respectively.

\begin{property}[Swapping properties~\cite{ToSC:XZLBZ20}]
\label{prop:swapping_xzl}
The following swapping properties hold when the indices within each identity are pairwise distinct:
\[
\adjustbox{max width=\linewidth}{$\displaystyle
\begin{alignedat}{2}
\mathrm{(S1)}\quad&
    E(k+l)E(i+j)
    &={}&E(i+j)E(k+l),\\
\mathrm{(S2)}\quad&
    E(i+j)E(k+j)
    &={}&E(k+j)E(i+j),\\
\mathrm{(S3)}\quad&
    E(i+j)E(i+k)
    &={}&E(i+k)E(i+j).
\end{alignedat}
$}
\]
\end{property}

\begin{property}[Reduction properties]
\label{prop:reduction_properties}
For pairwise distinct indices \(i,j,k\), the following properties hold.
Properties \(\mathrm{(R1)}\)--\(\mathrm{(R7)}\) are from~\cite{ToSC:XZLBZ20}, and properties \(\mathrm{(R8)}\)--\(\mathrm{(R12)}\) are from~\cite{ToSC:YWSZZ24}.\footnote{In~\cite{ToSC:YWSZZ24}, \(E(j+k)\) on the right-hand side of \(\mathrm{(R12)}\) is given as \(E(i+j)\); we use the corrected expression.}
\begingroup
\allowdisplaybreaks[1]
\small
\medmuskip=3mu
\thickmuskip=4mu
\begin{alignat*}{1}
\mathrm{(R1)}&\enspace E(k+i)E(k+j)E(i+j) =E(i+j)E(k+i),\\
\mathrm{(R2)}&\enspace E(i+k)E(k+j)E(i+j) =E(k+j)E(i+k),\\
\mathrm{(R3)}&\enspace E(i+k)E(j+k)E(i+j) =E(i+j)E(j+k),\\
\mathrm{(R4)}&\enspace E(j+k)E(i+k)E(i+j) =E(i+j)E(j+k),\\
\mathrm{(R5)}&\enspace E(k+j)E(k+i)E(i+j) =E(i+j)E(k+i),\\
\mathrm{(R6)}&\enspace E(k+j)E(i+k)E(i+j) =E(i+k)E(k+j),\\
\mathrm{(R7)}&\enspace E(j+i)E(i+j) =E(i\leftrightarrow j)E(j+i),\\
\mathrm{(R8)}&\enspace E(i+j)E(i+j) =I,\\
\mathrm{(R9)}&\enspace E(i+j)E(k+i)E(i+j)=E(k+i)E(k+j)=E(k+j)E(k+i),\\
\mathrm{(R10)}&\enspace E(i+j)E(j+k)E(i+j)=E(i+k)E(j+k)=E(j+k)E(i+k),\\
\mathrm{(R11)}&\enspace E(k+i)E(i+j)E(j+k)E(k+i)E(i+j)=E(i\leftrightarrow k)E(j\leftrightarrow k)E(k+i)E(j+k),\\
\mathrm{(R12)}&\enspace E(j+k)E(i+j)E(k+i)E(j+k)E(i+j)=E(i\leftrightarrow j)E(j\leftrightarrow k)E(j+k)E(k+i).
\end{alignat*}
\endgroup
\end{property}

\red{Reordering gates using Property~\ref{prop:swapping_xzl} can reduce the CNOT gate count whenever the resulting sequence satisfies one of the conditions in Property~\ref{prop:reduction_properties}.}
However, the reordering and reduction may increase the circuit depth.
Therefore, when searching for a low-depth circuit, such a transformation should be applied only if it does not increase the current depth.

\subsection{Related Work}
\label{sec:relatedworks}
Next, we review the matrix decomposition and depth optimization methods most closely related to our setting.

\subsubsection{Matrix-Decomposition-Based Synthesis}
\label{subsec:matrix_decomposition_synthesis}

\red{The matrix-decomposition approach of Xiang et al.~\cite{ToSC:XZLBZ20} synthesizes a linear transformation using type-3 elementary operations, each corresponding to a CNOT gate.}
Starting from the target matrix, their method greedily selects a row or column operation that maximally reduces the matrix Hamming weight, with random tie-breaking, and continues until reaching a permutation matrix. 
If no operation yields a further reduction, the remaining matrix is completed using a Gaussian elimination-based procedure. 
The resulting ordered sequence of elementary operations provides an initial decomposition of the target matrix.

Subsequently, the initial sequence is optimized using algebraic rewriting and sliding-window replacement.
The method first reorders operations using the swapping properties in Property~\ref{prop:swapping_xzl} so that applicable identities from (R1)--(R7) in Property~\ref{prop:reduction_properties} can be applied.
It then repeatedly resynthesizes consecutive windows of the sequence and replaces a window whenever a shorter equivalent sequence is found. 
The same rewriting procedure is applied to both the initial decomposition and the sequences generated during window replacement.
Finally, the row and column operations are converted into \red{a CNOT} circuit following the correspondence described in Section~\ref{subsec:matrix_operations_as_sequences}.

\subsubsection{Depth-Oriented Optimization Methods}
\label{subsec:depth_oriented_follow_up_works}

Although the framework of~\cite{ToSC:XZLBZ20} primarily minimizes the \red{CNOT gate count},
subsequent studies have focused on reducing the depth of \red{ancilla-free CNOT} circuits.

\paragraph{Reordering a Given \red{CNOT} Circuit}
Zhu and Huang~\cite{zhu2023optimizing} introduced a reordering-based approach for reducing the depth of an existing \red{CNOT} circuit.
\red{Their method uses move-equivalence and exchange-equivalence to reorder gates while preserving the implemented transformation and the CNOT gate count.}
\red{Gates acting on disjoint pairs of qubits are then placed in the same layer whenever possible.}

\paragraph{Depth-Oriented Local Replacement}
Yuan et al.~\cite{ToSC:YWSZZ24} extended the framework of~\cite{ToSC:XZLBZ20} by introducing the additional identities (R8)--(R12) in Property~\ref{prop:reduction_properties}.
Their method uses graph-isomorphism-based equivalence testing to find equivalent replacements for selected type-3 subsequences and first optimizes the circuit depth, with the \red{CNOT gate count} used as a secondary criterion.

\paragraph{Operation-Wise Depth-Oriented Synthesis}
Shi and Feng~\cite{AC:ShiFen24} proposed a depth-oriented synthesis method that selects and applies row or column operations one at a time.
During the search, the selected operations are accumulated into row or column layers: an operation is considered available only if it can be executed in parallel with the operations already included in the corresponding layer. When no further compatible operation is available, the layer is closed and a new one is started.
After each selected operation, the current matrix and its inverse are updated, and the remaining candidates are re-evaluated on the updated state.
Candidate operations are ranked using direction-specific cost functions based on the row or column Hamming weights of the current matrix and its inverse. These functions may take either a logarithmic or squared-weight form.
Thus, the synthesis proceeds through successive operation-level decisions, with each selected operation updating the matrix state and contributing to the current parallel row or column layer.

\paragraph{Circulant-Structure Preprocessing}
Xu and Sun~\cite{ToSC:XuSun26} combined circulant-structure preprocessing with the heuristics of~\cite{AC:ShiFen24} and~\cite{ToSC:XZLBZ20} to optimize depth and \red{CNOT gate count}, respectively.
Their method exploits the circulant block structure to generate structurally simplified candidate matrices through recursive row and column transformations, and then applies the heuristic synthesizer to each candidate.
Multiple transformations and recursion depths are explored when computationally feasible, while randomized or heuristic choices are used for larger search spaces. 
This preprocessing can improve the subsequent search by exposing algebraic structures that are difficult to capture directly over \(\mathbb{F}_2\). However, the proposed preprocessing is limited to matrices admitting the required generalized circulant representation.

\paragraph{Generalization from Gate Count to Circuit Depth}
\red{Webster et al.~\cite{Webster2026heuristicoptimal} proposed three algorithms to minimize either the CNOT gate count or the circuit depth.
Optimal enumerates circuits by adding individual gates for the first objective and layers of disjoint gates for the second.
Using pruning and graph-isomorphism-based equivalence testing, the authors built databases for optimal synthesis on up to seven qubits, allowing logical qubit relabeling.
A* and Greedy reduce the target matrix to a permutation matrix through successive column operations.
A* maintains multiple paths in a bounded priority queue and expands the state with the smallest \(g+h\).
Here, \(g\) is the current CNOT gate count or circuit depth, and \(h\) estimates the remaining CNOT gate count using a scaled, normalized variant of the sum or logarithmic criterion~\cite{TQE:GBVMA21}.
Greedy follows a single path, selecting each operation using a scalar heuristic or the sorted vector of row and column Hamming weights of the matrix and its inverse.
For depth optimization, Greedy penalizes operations that worsen the heuristic and minimizes the penalized depth, using the heuristic to break ties.
Neither A* nor Greedy uses Gaussian elimination to complete the remaining reduction.}

\section{\SHAL: Framework for Low-Depth Linear Component Optimization}
\label{sec:low_depth_synthesis}
This section presents \SHAL, a layer-wise synthesis and refinement framework for constructing shallow and compact \red{ancilla-free CNOT} circuits.
We begin by defining which type-3 operation candidates can be selected together as a layer.

\begin{definition}[Feasible layer]
\label{def:feasible_layer}
A set \(L\) of type-3 operation candidates is a feasible layer if, for
every two distinct candidates \(e_a=(d_a,s_a,\tau_a)\) and
\(e_b=(d_b,s_b,\tau_b)\) in \(L\),
\[
    \tau_a=\tau_b
    \qquad\text{and}\qquad
    \{d_a,s_a\}\cap\{d_b,s_b\}=\emptyset.
\]
\end{definition}
Thus, all operations in a feasible layer have the same type, either row or column, and act on pairwise disjoint index pairs.
The corresponding \red{CNOT gates} can therefore be executed in parallel.

\subsection{Overview of \SHAL}
\label{subsec:LOWER_overview}
\begin{figure}[!tp]
\centering
\includegraphics[width=\textwidth]{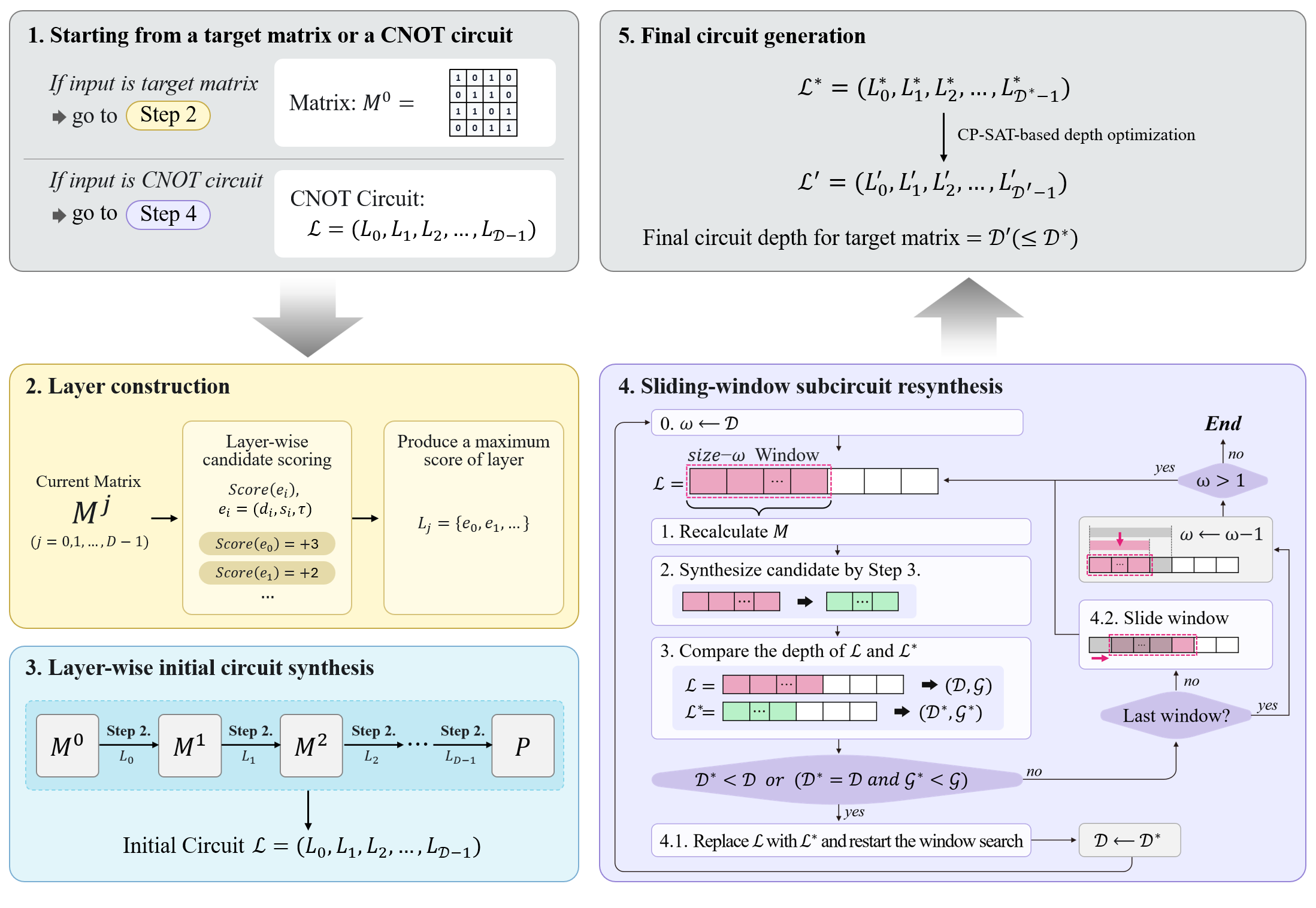}
\caption{Overview of the \SHAL framework \red{for synthesizing and optimizing ancilla-free CNOT circuits}.}
\label{fig:LOWER_framework}
\end{figure}

Figure~\ref{fig:LOWER_framework} illustrates the overall workflow of \SHAL.
The main pipeline is summarized as follows.

\begin{enumerate}

\item \textbf{Starting from a target matrix or \red{a CNOT} circuit.}
\SHAL takes either a target matrix or an existing \red{CNOT} circuit as input.
For a target matrix, the procedure starts from Step~2.
\red{For a CNOT circuit, \SHAL first partitions the gates into layers and proceeds directly to Step~4.}
\red{This allows \SHAL to further optimize a previously synthesized circuit.}

\item \textbf{Layer construction.}
\SHAL scores row and column candidates on the common pre-layer matrix using one of the sum, logarithmic, or squared Hamming weight criteria together with inverse matrix information.
To make the selection layer-oriented, \SHAL \red{defines the gain of a} feasible layer \red{as the sum of} the individual score reductions of its operations and selects \red{a layer} that maximizes this \red{gain}.
To broaden the layer search, \SHAL also introduces a parameter that probabilistically admits zero-gain operations, allowing alternative matrix states to be explored.
See Sections~\ref{subsec:layerwise} and~\ref{subsec:s} for details.

\item \textbf{Layer-wise initial circuit synthesis.} 
The constructed layer is applied to the current matrix, and Step~2 is repeated until the matrix becomes a permutation matrix.
If no additional feasible layer can be selected or the iteration limit is reached before a permutation matrix is obtained, Gaussian elimination is used to complete the remaining reduction. 
Operations generated during this completion are grouped into additional feasible layers and merged with adjacent layers whenever possible.

\item \textbf{Sliding-window subcircuit resynthesis.}
\red{\SHAL first applies the reduction rules in Properties~\ref{prop:swapping_xzl} and~\ref{prop:reduction_properties} to the current circuit.}
\red{It then} resynthesizes windows of complete consecutive layers using the same layer-wise procedure.
Preserving layer boundaries ensures that a reduction in window depth reduces the depth of the entire circuit.
A replacement is accepted if it reduces the circuit depth or preserves the depth while reducing the \red{CNOT gate count}.
\red{After each accepted replacement, the same reduction rules are reapplied to the entire circuit.}
See Section~\ref{subsec:advanced-optimization} for details.

\item \textbf{Final circuit generation.}
After sliding-window optimization, \SHAL globally reschedules the fixed \red{CNOT gates} using CP-SAT and returns the \red{resulting CNOT circuit}.
See Section~\ref{subsec:advanced-optimization} and Appendix~\ref{app:cpsat-details} for details.

\end{enumerate}

\subsection{From Operation-Wise to Layer-Wise Reduction}
\label{subsec:layerwise}

The depth-oriented synthesis procedure of~\cite{AC:ShiFen24} selects and applies row or column operations one at a time, re-evaluating candidates on the updated matrix after each operation. We refer to this update rule as \emph{operation-wise} reduction.

To motivate layer-wise reduction, we first examine how feasible layers contribute to \red{CNOT gate count} and circuit depth.
\begin{proposition}[Resource bounds from feasible layers]
\label{prop:feasible_layer_resource_bounds}
Let \(\mathcal{L}\) be a sequence of \(m\) nonempty feasible layers,
written as \(\mathcal{L}=(L_0,\ldots,L_{m-1})\).
The \red{CNOT} circuit induced by \(\mathcal{L}\) can be implemented with \red{CNOT gate count} \(\red{\mathcal{G}}\) and depth \(\mathcal{D}\) satisfying
\begin{equation}
    \red{\mathcal{G}}\leq\sum_{k=0}^{m-1}|L_k|,
    \qquad
    \mathcal{D}\leq m.
\label{eq:operation-layer-objectives}
\end{equation}
\end{proposition}

\begin{proof}
Let $\widetilde{\mathcal C}$ be the direct layer-by-layer implementation
of $\mathcal L$, and let $\mathcal C$ be the circuit after gate
cancellation and valid layer merging.
Since each feasible layer $L_k$ consists of $|L_k|$ parallel \red{CNOT gates},
\begin{align*}
\red{\mathcal G}(\mathcal C)
&\leq
\red{\mathcal G}(\widetilde{\mathcal C})
=
|L_0|+\cdots+|L_{m-1}|,
\\
\mathcal D(\mathcal C)
&\leq
\mathcal D(\widetilde{\mathcal C})
=
\underbrace{1+\cdots+1}_{m}=m.
\qedhere
\end{align*}
\end{proof}



Because \(\mathcal D\) is determined by the number of layers rather than the number of operations, a feasible layer is a natural unit of selection when circuit depth is the primary objective.
This motivates a layer-wise reduction in which the matrix is updated once per selected feasible layer, rather than once per individual operation, so that compatible operations remain available for selection on a common state.
The following definition formalizes this update rule independently of how candidate layers are generated or scored.

\begin{definition}[Layer-wise reduction]
\label{def:layerwise-reduction}
Let \(M\) be the current matrix. A layer-wise reduction step selects a nonempty feasible layer \(L\) from candidates evaluated with respect to the same \(M\) without modifying the matrix during the selection of \(L\). Once \(L\) has been fixed, all operations in \(L\) are applied and the matrix is updated to the next state.
\end{definition}

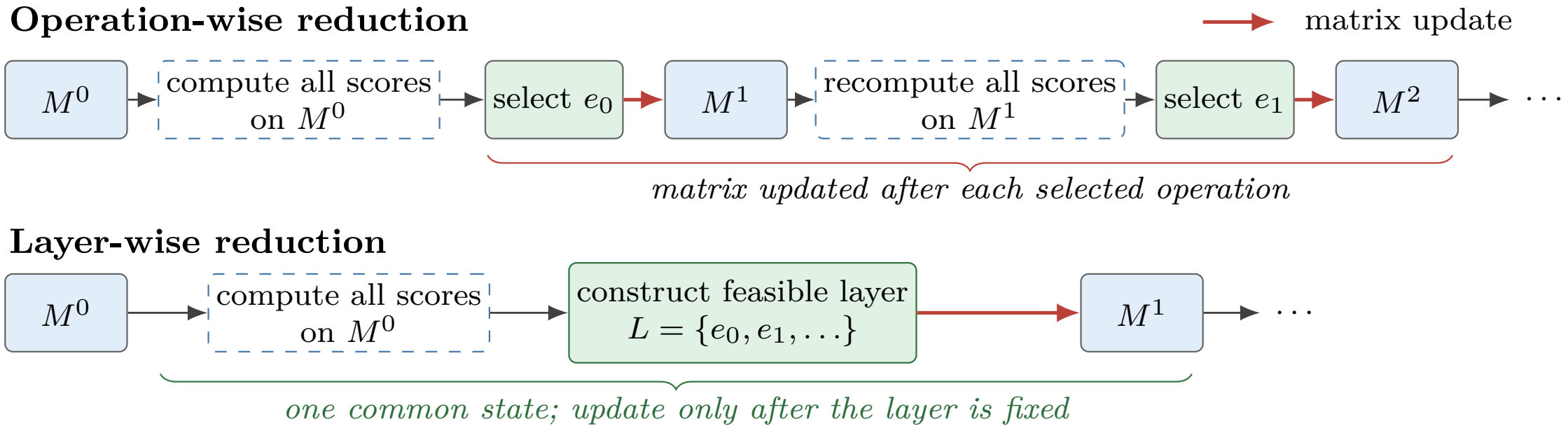
\begin{figure}[!tp]
\centering
\resizebox{\textwidth}{!}{%
\begin{tikzpicture}[
    >=Latex,
    every node/.style={font=\scriptsize},
    title/.style={font=\footnotesize\bfseries, anchor=west},
    state/.style={
        draw=black!60,
        fill=stateblue,
        rounded corners=2pt,
        minimum width=11mm,
        minimum height=7mm,
        inner sep=2pt
    },
    score/.style={
        draw=scoreblue,
        dashed,
        rounded corners=2pt,
        minimum height=7mm,
        inner sep=2pt,
        align=center
    },
    op/.style={
        draw=black!60,
        fill=layergreen,
        rounded corners=2pt,
        minimum height=7mm,
        inner sep=2pt
    },
    layer/.style={
        draw=updateGreen!85!black,
        fill=layergreen,
        rounded corners=2pt,
        minimum width=28mm,
        minimum height=9mm,
        inner sep=2pt,
        align=center
    },
    normalarrow/.style={
        -{Latex[length=1.8mm,width=1.4mm]},
        line width=0.5pt,
        draw=black!75
    },
    updatearrow/.style={
        -{Latex[length=2.1mm,width=1.7mm]},
        line width=0.9pt,
        draw=updateRed
    },
    layerarrow/.style={
        -{Latex[length=2.1mm,width=1.7mm]},
        line width=0.9pt,
        draw=updateRed
    },
    annotation/.style={
        font=\scriptsize\itshape
    },
    legendtext/.style={
        font=\scriptsize,
        anchor=west
    }
]


\node[title] at (0,0.70) {Operation-wise reduction};

\draw[
    -{Latex[length=2.1mm,width=1.7mm]},
    line width=0.9pt,
    draw=updateRed
] (10.90,0.70) -- (11.55,0.70);
\node[legendtext] at (11.68,0.70) {matrix update};

\node[state] (m0) at (0.65,0) {$M^{0}$};
\node[score, minimum width=23mm] (s0) at (2.75,0) {compute all scores\\on $M^{0}$};
\node[op] (e1) at (5.05,0) {select $e_0$};
\node[state] (m1) at (6.60,0) {$M^{1}$};
\node[score, minimum width=23mm] (s1) at (8.80,0) {recompute all scores\\on $M^{1}$};
\node[op] (e2) at (11.10,0) {select $e_1$};
\node[state] (m2) at (12.65,0) {$M^{2}$};
\node (moreop) at (14.00,0) {$\cdots$};

\draw[normalarrow] (m0) -- (s0);
\draw[normalarrow] (s0) -- (e1);
\draw[updatearrow] (e1) -- (m1);
\draw[normalarrow] (m1) -- (s1);
\draw[normalarrow] (s1) -- (e2);
\draw[updatearrow] (e2) -- (m2);
\draw[normalarrow] (m2) -- (moreop);

\draw[
    decorate,
    decoration={brace,mirror,amplitude=4pt},
    draw=updateRed
] (4.45,-0.50) -- (13.15,-0.50);

\node[annotation, text=black] at (8.80,-0.82)
{matrix updated after each selected operation};


\node[title] at (0,-1.30) {Layer-wise reduction};

\node[state] (lm0) at (0.65,-1.92) {$M^{0}$};
\node[score, minimum width=25mm] (ls) at (3.20,-1.92) {compute all scores\\on $M^{0}$};
\node[layer] (L) at (6.75,-1.92) {construct feasible layer\\$L=\{e_0,e_1,\ldots\}$};
\node[state] (lm1) at (10.35,-1.92) {$M^{1}$};
\node (morelayer) at (11.75,-1.92) {$\cdots$};

\draw[normalarrow] (lm0) -- (ls);
\draw[normalarrow] (ls) -- (L);
\draw[layerarrow] (L) -- (lm1);
\draw[normalarrow] (lm1) -- (morelayer);

\draw[
    decorate,
    decoration={brace,mirror,amplitude=4pt},
    draw=updateGreen!90!black
] (1.50,-2.47) -- (10.80,-2.47);

\node[annotation, text=updateGreen!80!black] at (6.15,-2.80)
{one common state; update only after the layer is fixed};

\end{tikzpicture}%
}
\caption{Comparison of operation-wise and layer-wise reduction.}
\label{fig:operation-layerwise}
\end{figure}

Figure~\ref{fig:operation-layerwise} illustrates the distinction. 
The following proposition provides two immediate consequences of the feasibility conditions.

\begin{proposition}[Feasible layer propositions]
\label{prop:feasible_layer_properties}
Let \(L\) be a nonempty feasible layer over \(n\) indices. 
Then, the following propositions hold:
\begin{enumerate}
    \item[(i)] The size of \(L\) satisfies
    \begin{equation}
        1\leq |L|\leq \left\lfloor\frac{n}{2}\right\rfloor,
    \label{eq:layer-size-bound}
    \end{equation}
    and all operations in \(L\) can be executed in a single circuit layer.

    \item[(ii)] The elementary matrices associated with the operations in \(L\) commute pairwise. Consequently, the matrix obtained by applying \(L\) is independent of the order of its operations.
\end{enumerate}
\end{proposition}

\begin{proof}
Since \(L\) is nonempty, \(|L|\geq 1\). 
Each operation uses two distinct indices, and the index pairs of distinct operations in \(L\) are disjoint by Definition~\ref{def:feasible_layer}. 
Therefore, \(2|L|\leq n\), which yields \(|L|\leq\lfloor n/2\rfloor\) and proves the bound in (i).
Moreover, the disjointness condition ensures that no two \red{gates in a layer} act on the same \red{qubit}.
Therefore, all operations in \(L\) can be executed in parallel.

For (ii), the disjointness of the index pairs implies that the associated elementary matrices commute by the swapping rule (S1) in Property~\ref{prop:swapping_xzl}. 
Because all operations in \(L\) have the same type, these matrices are multiplied on the same side of the current matrix. 
Consequently, the resulting matrix is independent of the order in which the operations are applied.
\end{proof}



\red{Appendix~\ref{app:operation-layer-comparison} gives a concrete \(4\times4\) matrix example in which switching from operation-wise to layer-wise initial circuit synthesis reduces the depth from \(5\) to \(3\).}

\subsection{Operation Selection for Layer-Wise Synthesis}
\label{subsec:s}

In this section, we describe how \SHAL constructs a feasible layer from the candidates
evaluated on a common pre-layer matrix. 

\subsubsection{Candidate Scoring}
To score row and column candidates evaluated on the common pre-layer state, we use three Hamming weight criteria from prior matrix-based synthesis: the sum and logarithmic criteria \cite{TQE:GBVMA21} and the squared criterion \cite{AC:ShiFen24}, with all three also considered in \cite{ToSC:XuSun26}.
For a matrix $M\in\mathrm{GL}(n,\mathbb{F}_2)$, let

\begin{equation}
\operatorname{wt}\left(M_{i,*}\right)=\sum_{j=0}^{n-1}M_{i,j}
\label{eq:row-weight}
\end{equation}
denote the Hamming weight of the $i$-th row of $M$. For $f\in\{\mathrm{sum},\mathrm{log},\mathrm{sq}\}$, define  

\begin{equation}
\begin{aligned}
h_f(M)&=\sum_{i=0}^{n-1}\phi_f\bigl(\operatorname{wt}(M_{i,*})\bigr),\\
\phi_f(a)&=
\begin{cases}
a, & f=\mathrm{sum},\\
\log_2 a, & f=\mathrm{log},\\
a^2, & f=\mathrm{sq}.
\end{cases}
\end{aligned}
\label{eq:hamming-costs}
\end{equation}
Thus, $h_{\mathrm{sum}}(M)=\operatorname{wt}(M)$.
The inverse matrix is also used together with these criteria \cite{TQE:GBVMA21,AC:ShiFen24,ToSC:XuSun26}. For a candidate operation $e=(d,s,\tau)$, the score associated with $e$ on $M$ is defined as follows:

\begin{equation}
H_f(M_e)=
\begin{cases}
h_f(M_e)+h_f\left((M_e^{-1})^{\mathsf T}\right),
& \tau=\mathrm{row},\\[2pt]
h_f(M_e^{\mathsf T})+h_f(M_e^{-1}),
& \tau=\mathrm{col}.
\end{cases}
\label{eq:sf-direction-cost}
\end{equation}

The three criteria emphasize different aspects of the Hamming weight distribution: the sum criterion reflects the overall Hamming weight, the logarithmic criterion gives priority to rows or columns with small Hamming weights, and the squared criterion emphasizes those with large Hamming weights, which may require more gates in the resulting circuit. The inverse-matrix term can further help escape local minima and provide a more balanced estimate of the distance to a permutation matrix. 
For a candidate operation \(e=(d,s,\tau)\), let \(H_f(M)\) denote the score in
Eq.~\eqref{eq:sf-direction-cost} evaluated on the current matrix \(M\) for the
type \(\tau\), and define the score reduction as follows:
\begin{equation}
\Delta H_f(e;M)=H_f(M)-H_f(M_e).
\label{eq:score-gain}
\end{equation}

Within a fixed operation type \(\tau\), \(H_f(M)\) is independent of the source
and destination indices.
Hence, maximizing \(\Delta H_f(e;M)\) is equivalent to minimizing \(H_f(M_e)\)
among candidates of the same type.
This equivalence may not hold across row and column candidates, because
\(H_f(M)\) computed for row candidates may differ from that computed for
column candidates.
The sum criterion is an exception: since
\begin{equation}
H_{\mathrm{sum}}(M)
=\operatorname{wt}(M)+\operatorname{wt}((M^{-1})^{\mathsf T})
\label{eq:sum-row-col-equivalence}
\end{equation}
\(H_{\mathrm{sum}}(M)\) is always the same for row and column candidates,
and thus maximizing \(\Delta H_{\mathrm{sum}}(e;M)\) is equivalent to minimizing
\(H_{\mathrm{sum}}(M_e)\) across all candidates.
Under the logarithmic and squared criteria, however, \(H_f(M)\) can
differ between row and column candidates, so this equivalence may not hold.
Whereas prior methods~\cite{AC:ShiFen24,ToSC:XuSun26} compare post-operation
scores \(H_f(M_e)\), we rank all candidates by \(\Delta H_f(e;M)\),
explicitly measuring their improvement from the corresponding current-state
score \(H_f(M)\).
The two rankings can therefore favor different operation types.
In summary, $\Delta H_{\mathrm{sum}}(e;M)$ induces the same operation choice as $H_{\mathrm{sum}}(M_e)$ (up to tie-breaking), while $\Delta H_{\mathrm{log}}(e;M)$ and $\Delta H_{\mathrm{sq}}(e;M)$ may induce different choices than $H_{\mathrm{log}}(M_e)$ and $H_{\mathrm{sq}}(M_e)$, potentially yielding equal or better gains.

\subsubsection{Layer-Gain Selection}
\label{subsubsec:layer-gain}

\SHAL uses the gain of a feasible layer as its selection criterion. This gain is the sum of the individual operation gains, as stated in
Proposition~\ref{prop:layer-gain-additivity}.

\begin{proposition}[Operation-gain additivity within a layer]
\label{prop:layer-gain-additivity}
For a feasible layer $L=\{e_0,\blue{e_1},\ldots,e_t\}$ and
$f\in\{\mathrm{sum},\mathrm{log},\mathrm{sq}\}$, the gain of $L$ satisfies
\begin{equation}
\begin{aligned}
\Delta H_f(L;M)
&:= H_f(M)-H_f(M_L)= \sum_{e\in L}\Delta H_f(e;M).
\end{aligned}
\label{eq:layer-gain-additivity}
\end{equation}
\end{proposition}

\begin{proof}
Consider a row layer and let \(e=(d,s,\mathrm{row})\).
The operation \(R_d\leftarrow R_d\oplus R_s\) on \(M\) corresponds to
the column operation \(C_s\leftarrow C_s\oplus C_d\) on \(M^{-1}\).
After transposition, this becomes
\(R_s\leftarrow R_s\oplus R_d\) on \((M^{-1})^{\mathsf T}\).
Consequently, only one row in each matrix is affected by \(e\), and the score change
is determined by these two rows. Therefore,
\begin{equation}
\begin{aligned}
\Delta H_f(e;M) &= \phi_f\bigl(\operatorname{wt}(M_{d,*})\bigr)-\phi_f\bigl(\operatorname{wt}((M_e)_{d,*})\bigr)\\
&\quad {}+\phi_f\bigl(\operatorname{wt}(((M^{-1})^{\mathsf T})_{s,*})\bigr)-\phi_f\bigl(\operatorname{wt}(((M_e^{-1})^{\mathsf T})_{s,*})\bigr).
\end{aligned}
\label{eq:row-operation-gain}
\end{equation}
By Definition~\ref{def:feasible_layer}, the operations in \(L\) are pairwise
index-disjoint. Thus, distinct operations involve disjoint row indices in
both \(M\) and \((M^{-1})^{\mathsf T}\).
Therefore, the score reduction of each operation is unchanged by the other
operations in the layer.
Since \(h_f(M)=\sum_i\phi_f\bigl(\operatorname{wt}(M_{i,*})\bigr)\), these score reductions are additive.
The same reasoning applies to a column layer using
\(M^{\mathsf T}\) and \(M^{-1}\), proving the result for
\(f\in\{\mathrm{sum},\mathrm{log},\mathrm{sq}\}\).
\end{proof}

\SHAL adopts \(\Delta H_f(L;M)\) as its score criterion, excluding negative-gain operations.
For a fixed \(f\), it selects a feasible layer of maximum gain to update the current matrix $M$.
The layer of maximum gain does not always contain the operation of maximum gain, which an operation-wise selection would take first.
\red{\SHAL therefore searches for a compatible operation set with the maximum layer gain.} By Proposition~\ref{prop:feasible_layer_properties}, such a set contains at most
\(\lfloor n/2\rfloor\) operations for an \(n\times n\) matrix, and the number of these sets is given by
\begin{equation}
N
=
2\sum_{j=1}^{\lfloor n/2\rfloor}
\frac{n!}{(n-2j)!j!},
\label{eq:number-operation-sets}
\end{equation}
where the factor \(2\) accounts for row and column operation sets and each term counts the sets of exactly \(j\) operations. Therefore, \SHAL constructs a feasible layer containing up to
\(\lfloor n/2\rfloor\) operations in a single selection, applies it to the
current matrix, and repeats the same selection manner on the updated matrix until a
permutation matrix is obtained. However, the number \(N\) of operation sets increases rapidly with \(n\).
For \(n=32\) it already exceeds \(2^{79}\) so that explicitly enumerating and
storing them is difficult.
Rather than enumerating them, \SHAL obtains the layer with the maximum gain by
representing the candidate operations as a graph.

For a fixed operation type, let \(G\) be the weighted graph in which each vertex is a row (or column) index according to the operation type.
The two operations \(R_i\leftarrow R_i\oplus R_j\) and \(R_j\leftarrow R_j\oplus R_i\) on a pair \(\{i,j\}\) involve the same indices and are therefore never compatible.
Because they also have the same compatibility relation to every other candidate operation, we retain only the operation with the larger gain $\Delta H_f(e;M)$ on the current matrix $M$, breaking ties at random.
If the larger gain is positive, we add ${i,j}$ as an edge whose weight is this gain and record the corresponding operation.
Thus, $G$ has at most $n(n-1)/2$ edges.

\begin{figure}[!tp]
\centering
\begin{adjustbox}{width=0.85\textwidth}
\begin{tikzpicture}[
  every node/.style={font=\footnotesize},
  vtx/.style={circle,draw,black!60,line width=0.5pt,
              minimum size=6.5mm,inner sep=0pt},
  cand/.style={draw,black!35,line width=0.5pt},
  sel/.style={draw,black,line width=1.4pt},
  wt/.style={font=\scriptsize,inner sep=1.5pt}
]

\begin{scope}
  \node[vtx] (a0) at (0,1.8)   {$0$};
  \node[vtx] (a1) at (1.9,1.8) {$1$};
  \node[vtx] (a2) at (1.9,0)   {$2$};
  \node[vtx] (a3) at (0,0)     {$3$};
  \draw[cand] (a0)--(a2) node[wt,pos=0.40,above right] {$4$};
  \draw[cand] (a1)--(a2) node[wt,midway,right]         {$3$};
  \draw[cand] (a0)--(a3) node[wt,midway,left]          {$3$};
  \draw[cand] (a2)--(a3) node[wt,midway,below]         {$1$};
  \node at (0.95,-0.8)  {(a) weighted graph $G$};
\end{scope}

\begin{scope}[xshift=5.5cm]
  \node[vtx] (b0) at (0,1.8)   {$0$};
  \node[vtx] (b1) at (1.9,1.8) {$1$};
  \node[vtx] (b2) at (1.9,0)   {$2$};
  \node[vtx] (b3) at (0,0)     {$3$};
  \draw[cand,dashed] (b0)--(b2);
  \draw[cand,dashed] (b2)--(b3);
  \draw[sel] (b1)--(b2) node[wt,midway,right] {$3$};
  \draw[sel] (b0)--(b3) node[wt,midway,left]  {$3$};
  \node at (0.95,-0.8) {(b) selected feasible layer};
\end{scope}
\end{tikzpicture}
\end{adjustbox}
\caption{Graph representation of candidate operations and the selected feasible
layer.}
\label{fig:layer-graph}
\end{figure}
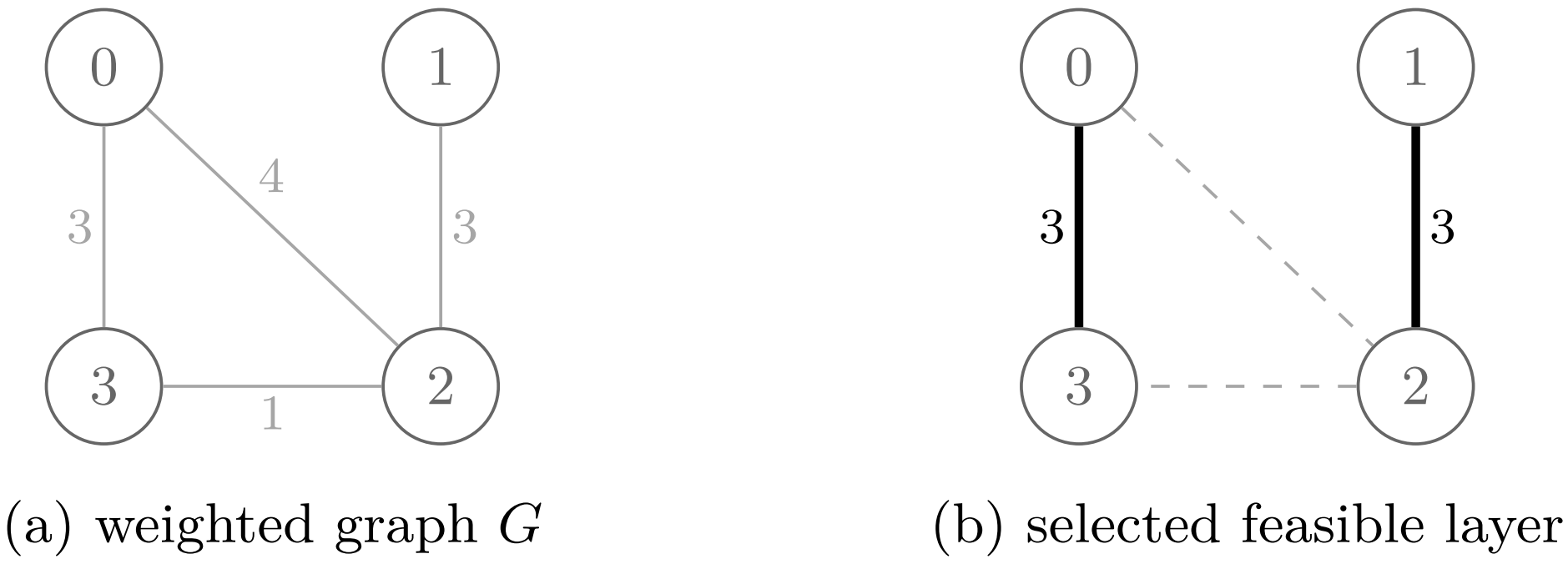

We call a set of pairwise vertex-disjoint edges a matching of $G$.
Each matching represents a feasible layer of retained operations, and Proposition~\ref{prop:layer-gain-additivity} implies that its total weight equals the gain of the corresponding layer. Therefore, maximizing the gain over feasible layers composed of positive-gain operations reduces to finding a maximum-weight matching of $G$~\cite{Edmonds65}.
Figure~\ref{fig:layer-graph} illustrates a graph $G$ with four candidate operations. Its maximum-weight matching has weight \(6\) and does not contain the edge of maximum weight \(4\), so the selected feasible layer consists of two operations of gain \(3\).

\SHAL constructs separate graphs for row and column operations, computes maximum-weight matching in each, and selects the corresponding layer with the larger gain.
Throughout the reduction process, it maintains the current matrix and its inverse.
For each operation type, evaluating the $n(n-1)$ candidate gains requires $O(n^3)$ time because each gain is computed from a linear number of entries in the relevant rows or columns of these matrices.
Maximum-weight matching on the resulting graph has the same asymptotic complexity~\cite{Gabow90}, so the complete layer selection step satisfies the same bound.
We compute both matchings using the \texttt{maximum\_weighted\_matching} implementation of the Boost Graph Library~\cite{BGL}.

Next, we examine the role of zero-gain operations in layer selection.
Prior matrix-based synthesis methods~\cite{ToSC:XZLBZ20,TQE:GBVMA21,AC:ShiFen24,ToSC:XuSun26} restrict score-based selection to positive-gain operations.
This is natural \red{when minimizing the CNOT gate count} because every selected operation increases $\red{\mathcal G}$.
A zero-gain operation $e$ leaves the score unchanged, i.e., $\Delta H_f(e;M)=0$, but diversifies the subsequent matrix states, which may ultimately lead to a better circuit.
This transition is particularly useful at a \emph{plateau}, a state satisfying $\Delta H_f(e;M)\leq 0$ for every candidate operation $e$.
Therefore, \SHAL considers zero-gain operations probabilistically.

\begin{figure}[!tp]
\centering
\includegraphics[width=\textwidth]{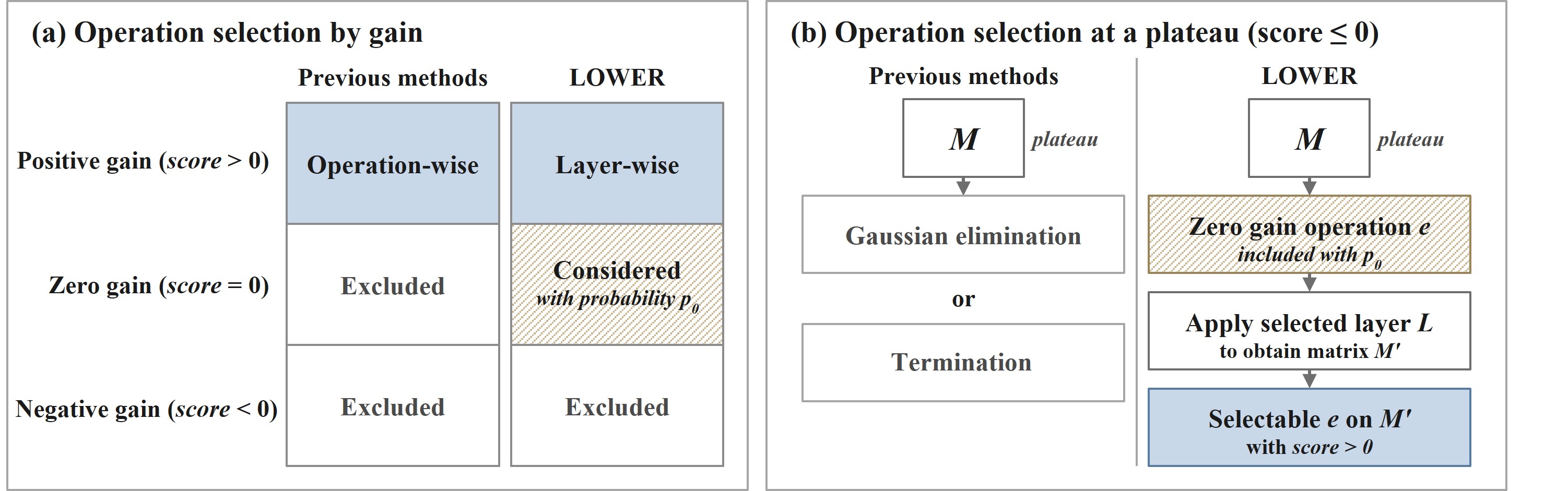}
\caption{Comparison of \SHAL with prior methods: (a) operation selection by gain and (b) behavior at a plateau.}
\label{fig:zero-gain-selection}
\end{figure}

To construct each layer, \SHAL proceeds as follows.
\begin{itemize}
\item If at least one positive-gain operation exists, \SHAL sets $L$ to a maximum-gain feasible layer of such operations using the maximum-weight matching procedure.
It then scans the compatible zero-gain operations in random order, samples each independently with probability $p_0\in[0,1]$, and adds them into $L$.
These additions do not increase the number of layers.
\item Otherwise (i.e., at a plateau), $L$ is initialized as empty and the same zero-gain scan is applied.
The added operations form a zero-gain layer; if none is added, $L$ remains empty.
\end{itemize}
Figure~\ref{fig:zero-gain-selection} summarizes the difference between \SHAL and previous methods in operation selection and plateau handling.

We limit the number of selected layers to avoid infinite loops, and complete the remaining reduction by Gaussian elimination whenever $L$ is empty or the limit is reached.
Increasing $p_0$ generally reduces the circuit depth at the cost of a larger \red{CNOT gate count}.
See Section~\ref{subsec:layer-wise-analysis} for more details.

\subsection{Further Optimization Techniques}
\label{subsec:advanced-optimization}

The layer-wise synthesis described in Sections~\ref{subsec:layerwise} and~\ref{subsec:s} produces an initial circuit as an ordered sequence of feasible layers.
Nevertheless, further depth reduction may be possible, so \SHAL applies local sliding-window resynthesis followed by global CP-SAT rescheduling.
The former replaces complete consecutive layers, while the latter keeps the operations fixed and changes only their schedule.

\subsubsection{Layer-Based Sliding-Window Resynthesis}
\label{subsubsec:sliding_window}

Xiang et al.~\cite{ToSC:XZLBZ20} applied sliding-window resynthesis over
consecutive \red{CNOT gates}, hereafter called operation-based windows.
\red{\SHAL first applies the reduction rules in Properties~\ref{prop:swapping_xzl} and~\ref{prop:reduction_properties} to the entire circuit.}
\red{It then} adopts their decreasing-window strategy, with each window containing \(\omega\) complete consecutive layers.
Starting from \(\omega=\mathcal D\), where \(\mathcal D\) is the current circuit depth, \SHAL examines windows one layer apart and resynthesizes each using the layer-wise procedure.

For each candidate, let \(\mathcal D_{\mathrm{old}}\) and \(\mathcal D_{\mathrm{new}}\) denote the depths of the entire circuit before and after replacement, respectively.
A replacement is accepted if \(\mathcal D_{\mathrm{new}}<\mathcal D_{\mathrm{old}}\), or if it preserves the circuit depth while reducing the \red{CNOT gate count}.
\red{After each accepted replacement, \SHAL reapplies the reduction rules in Properties~\ref{prop:swapping_xzl} and~\ref{prop:reduction_properties} to the entire circuit.}
The search then restarts with \(\omega\) set to the updated circuit depth.
If a complete sweep at size \(\omega\) accepts no replacement, \(\omega\) is decreased by one.
The search stops when \(\omega\) reaches 1.

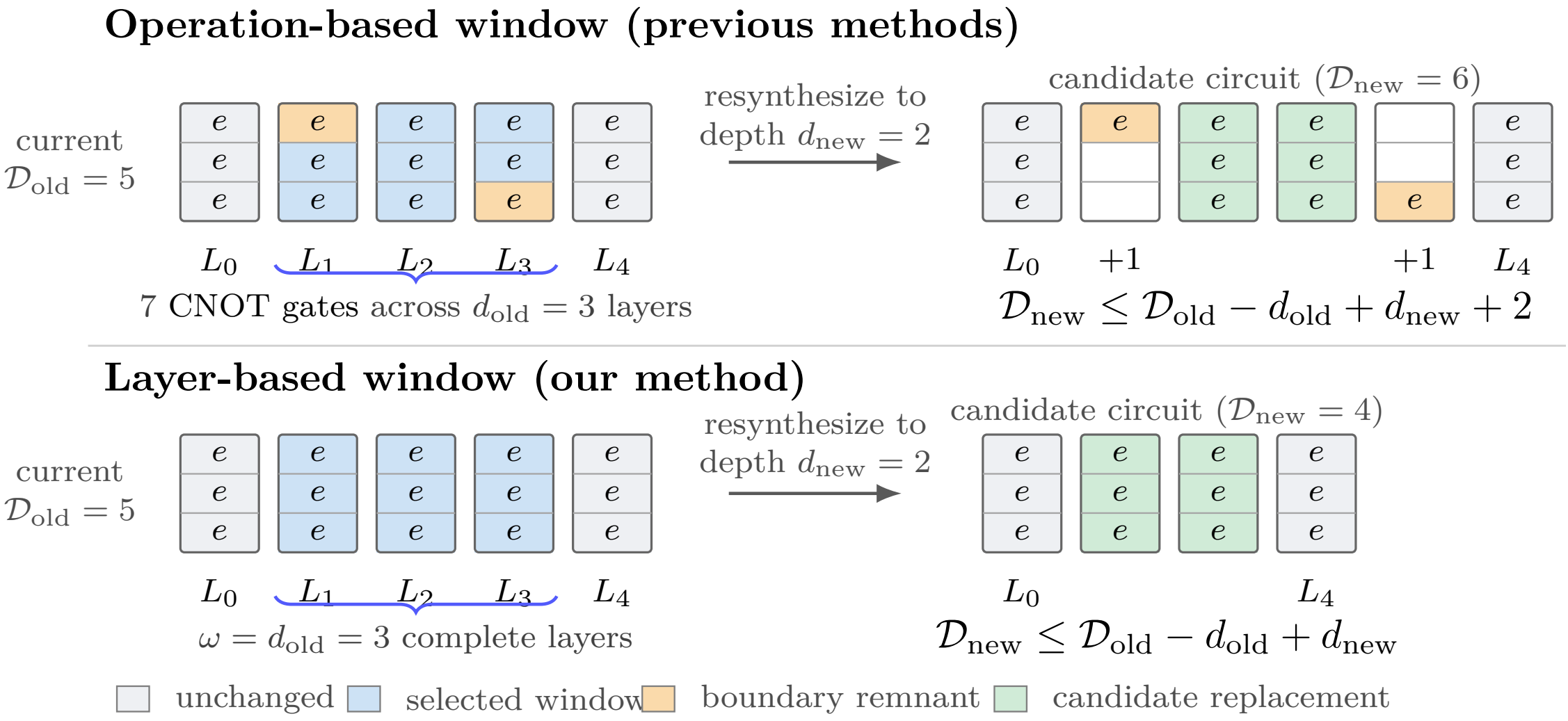
\begin{figure}[!tp]
\centering
\resizebox{\textwidth}{!}{%
\begin{tikzpicture}[
  font=\small,
  >={Latex[length=2.2mm]},
  flow/.style={->,line width=0.8pt,black!65},
  panel/.style={font=\small\bfseries,anchor=west},
  formula/.style={font=\small,align=center},
  note/.style={font=\scriptsize,align=center,text=black!70}
]

\node[panel] at (0,5.78) {Operation-based window (previous methods)};
\node[note,anchor=east] at (0.55,4.61)
{current\\$\mathcal D_{\mathrm{old}}=5$};

\SWLayer{0.80}{4.10}{0}{swkeep}{swkeep}{swkeep}
\SWLayer{1.65}{4.10}{1}
  {swwindow}{swwindow}{swboundary}
\SWLayer{2.50}{4.10}{2}
  {swwindow}{swwindow}{swwindow}
\SWLayer{3.35}{4.10}{3}
  {swboundary}{swwindow}{swwindow}
\SWLayer{4.20}{4.10}{4}{swkeep}{swkeep}{swkeep}

\draw[
  decorate,
  decoration={brace,mirror,amplitude=4pt},
  swwindow!40!blue,
  line width=0.8pt
]
(1.62,3.72)--(4.06,3.72)
node[midway,below=3pt,note,text=black!75]
{$7$ \red{CNOT gates} across $d_{\mathrm{old}}=3$ layers};

\node[note] at (6.30,5.00)
{resynthesize to\\depth $d_{\mathrm{new}}=2$};
\draw[flow] (5.55,4.61)--(7.05,4.61);

\node[note] at (10.20,5.32)
{candidate circuit $(\mathcal D_{\mathrm{new}}=6)$};

\SWLayer{7.75}{4.10}{0}{swkeep}{swkeep}{swkeep}
\SWRemnant{8.60}{4.10}{0.68}{swboundary}
\SWReplacement{9.45}{4.10}{swreplacement}
\SWReplacement{10.30}{4.10}{swreplacement}
\SWRemnant{11.15}{4.10}{0}{swboundary}
\SWLayer{12.00}{4.10}{4}{swkeep}{swkeep}{swkeep}

\node[formula] at (10.20,3.35)
{$\mathcal D_{\mathrm{new}}
  \leq
  \mathcal D_{\mathrm{old}}
  -d_{\mathrm{old}}
  +d_{\mathrm{new}}
  +2$};

\draw[black!18,line width=0.5pt]
(0,3.02)--(12.80,3.02);

\node[panel] at (0,2.72) {Layer-based window (our method)};
\node[note,anchor=east] at (0.55,1.74)
{current\\$\mathcal D_{\mathrm{old}}=5$};

\SWLayer{0.80}{1.23}{0}{swkeep}{swkeep}{swkeep}
\SWLayer{1.65}{1.23}{1}
  {swwindow}{swwindow}{swwindow}
\SWLayer{2.50}{1.23}{2}
  {swwindow}{swwindow}{swwindow}
\SWLayer{3.35}{1.23}{3}
  {swwindow}{swwindow}{swwindow}
\SWLayer{4.20}{1.23}{4}{swkeep}{swkeep}{swkeep}

\draw[
  decorate,
  decoration={brace,mirror,amplitude=4pt},
  swwindow!40!blue,
  line width=0.8pt
]
(1.62,0.85)--(4.06,0.85)
node[midway,below=3pt,note,text=black!75]
{$\omega=d_{\mathrm{old}}=3$ complete layers};

\node[note] at (6.30,2.16)
{resynthesize to\\depth $d_{\mathrm{new}}=2$};
\draw[flow] (5.55,1.74)--(7.05,1.74);

\node[note] at (9.35,2.45)
{candidate circuit $(\mathcal D_{\mathrm{new}}=4)$};

\SWLayer{7.75}{1.23}{0}{swkeep}{swkeep}{swkeep}
\SWReplacement{8.60}{1.23}{swreplacement}
\SWReplacement{9.45}{1.23}{swreplacement}
\SWLayer{10.30}{1.23}{4}{swkeep}{swkeep}{swkeep}

\node[formula] at (9.35,0.50)
{$\mathcal D_{\mathrm{new}}
  \leq
  \mathcal D_{\mathrm{old}}
  -d_{\mathrm{old}}
  +d_{\mathrm{new}}$};

\path[fill=swkeep,draw=black!50]
(0.25,-0.15) rectangle +(0.28,0.22);
\node[note,anchor=west] at (0.62,-0.04)
  {unchanged};

\path[fill=swwindow,draw=black!50]
(2.25,-0.15) rectangle +(0.28,0.22);
\node[note,anchor=west] at (2.62,-0.04)
  {selected window};

\path[fill=swboundary,draw=black!50]
(4.80,-0.15) rectangle +(0.28,0.22);
\node[note,anchor=west] at (5.17,-0.04)
  {boundary remnant};

\path[fill=swreplacement,draw=black!50]
(7.85,-0.15) rectangle +(0.28,0.22);
\node[note,anchor=west] at (8.22,-0.04)
  {candidate replacement};

\end{tikzpicture}}
\caption{Comparison of operation-based and layer-based sliding windows.}
\label{fig:sliding-window-units}
\end{figure}

Figure~\ref{fig:sliding-window-units} compares operation-based windows with the layer-based windows used in \SHAL, with each cell representing one \red{CNOT gate}.
Let \(d_{\mathrm{old}}\) denote the number of layers intersected by the original window and \(d_{\mathrm{new}}\) the depth of its resynthesized replacement.
When operations are ordered layer by layer, an operation-based window may include only part of its first or last layer, leaving nonempty boundary remnants.
Each remnant is a subset of one feasible layer and therefore contributes at most one additional layer.
Consequently,

$$
\mathcal D_{\mathrm{new}}
\leq
\mathcal D_{\mathrm{old}}
-d_{\mathrm{old}}
+d_{\mathrm{new}}
+2.
$$
The \(+2\) term is required only in the worst case, when both remnants
are nonempty and neither can be merged with an adjacent layer.
Therefore, \(d_{\mathrm{new}}<d_{\mathrm{old}}\) alone does not guarantee
\(\mathcal D_{\mathrm{new}}<\mathcal D_{\mathrm{old}}\).

In contrast, a layer-based window contains \(\omega\) complete
consecutive layers, so \(d_{\mathrm{old}}=\omega\), and leaves no
boundary remnant.
Therefore,

$$
\mathcal D_{\mathrm{new}}
\leq
\mathcal D_{\mathrm{old}}
-d_{\mathrm{old}}
+d_{\mathrm{new}}.
$$
Thus, \(d_{\mathrm{new}}\leq d_{\mathrm{old}}\) guarantees that the
circuit depth does not increase, and
\(d_{\mathrm{new}}<d_{\mathrm{old}}\) guarantees a strict decrease.
Under this depth-oriented acceptance rule, the operation-based candidate
in Figure~\ref{fig:sliding-window-units} would be rejected because the circuit depth increases from
5 to 6, whereas the layer-based candidate is accepted because it
decreases from 5 to 4.

For a fixed layer decomposition and the corresponding layer-by-layer
operation order, the numbers of possible operation-based windows
containing at least two operations and layer-based windows containing
at least two layers are
\(\red{\mathcal G}(\red{\mathcal G}-1)/2\) and
\(\mathcal D(\mathcal D-1)/2\), respectively. 
\red{For a fixed window size, the number of operations in a layer-based window may vary as it slides, whereas an operation-based window contains a fixed number of operations. Therefore, neither family of windows is necessarily contained in the other at fixed window sizes.}

\subsubsection{CP-SAT-Based Global Depth Rescheduling}
\label{subsubsec:cpsat_depth_scheduling}

The preceding synthesis and sliding-window resynthesis produce \red{a sequence of CNOT gates}.
However, exchangeable \red{gates} may remain in different layers
because of the resulting \red{gate} order.
Therefore, we apply global depth rescheduling as the final optimization step
to examine whether reordering exchangeable \red{gates} can further reduce the
circuit depth.
Only exchangeable \red{gates} are reordered, so the represented linear
transformation is preserved.

Zhu and Huang~\cite{zhu2023optimizing} previously addressed this problem through a bidirectional greedy procedure that moves exchangeable \red{gates} toward earlier layers in both the forward and reversed sequences.
However, because their search is inherently sensitive to the initial \red{gate} order and local greedy choices, it cannot guarantee the minimum depth over the entire exchange-equivalence class.
\red{To address this limitation, we use CP-SAT to find a minimum-depth schedule within the exchange-equivalence class.}
Specifically, each \red{CNOT gate} is assigned to a circuit layer such that the relative order of non-exchangeable \red{gates} is preserved, while \red{gates sharing a qubit} are constrained to distinct layers to ensure pairwise \red{qubit-disjointness}.
By minimizing the total number of utilized layers under these constraints, CP-SAT directly optimizes the circuit depth.
The complete formulation and implementation details are provided in Appendix~\ref{app:cpsat-details}.

\subsection{Main \SHAL Algorithm}
\label{subsec:main_algorithm}


Algorithm~\ref{alg:SHAL_main} integrates the preceding components for either a \red{target matrix} or an existing \red{CNOT circuit}.
The parameters \(f\) and \(p_0\) specify the scoring rule and zero-gain selection probability, respectively.
To prevent unbounded exploration caused by zero-gain moves, the maximum total number of selected layers is set at \(\lceil n^2/4\rceil\).
In preliminary experiments on separate random matrices, we evaluated selected-layer limits in \(\{\lceil n^2/8\rceil,\lceil n^2/4\rceil, \lceil n^2/2\rceil\}\) and observed no further improvement in the best \((\mathcal D,\red{\mathcal G})\) results beyond \(\lceil n^2/4\rceil\).
For a matrix input, \SHAL performs layer-wise reduction and constructs \(\mathcal C\) from the recorded row and column layers and the final permutation matrix.
For \red{a CNOT} circuit input, this initial-synthesis stage is skipped.
In either case, \(\mathcal C\) \red{is refined} through layer-based sliding-window resynthesis and CP-SAT-based global depth rescheduling, as described in Section~\ref{subsec:advanced-optimization}.
A concrete \(6\times6\) matrix example is provided in Appendix~\ref{app:SHAL-algorithm-example}.

\begingroup
\begin{algorithm}[!tp]
\footnotesize
\caption{Overall procedure of \SHAL Algorithm}
\label{alg:SHAL_main}
\begin{algorithmic}
\Statex \textbf{Input:} \(M\in\mathrm{GL}(n,\mathbb F_2)\) or \red{a CNOT} circuit
\(\mathcal C\), scoring rule \(\Delta H_f\), where
\(f\in\{\mathrm{sum},\mathrm{log},\mathrm{sq}\}\), and zero-gain probability \(p_0\)
\Statex \textbf{Output:} optimized \red{ancilla-free CNOT} circuit \(\mathcal C\)
\If{the input is a matrix \(M\)}
    \State \(\mathcal L_{\rm r},\mathcal L_{\rm c}\gets(\,)\)
    \Comment{sequences of selected row and column layers}
    \While{\(M\) is not a permutation matrix \(\land\)
           \(|\mathcal L_{\rm r}|+|\mathcal L_{\rm c}|<\left\lceil\tfrac{n^2}{4}\right\rceil\)}
        \Comment{iteration limit}
        \State \(L\gets\) maximum-gain feasible layer of positive-gain operations on \(M\)       
        \ForAll{operations \(e\) with \(\Delta H_f(e;M)=0\), in random order}
            \State with probability \(p_0\), set \(L\gets L\cup\{e\}\)
                   if \(L\cup\{e\}\) is a feasible layer
        \EndFor
        \If{\(L=\emptyset\)}
            \State \textbf{break}
        \EndIf
        \If{\(L\) is a row layer}
            \State apply \(L\) from the left to \(M\); append \(L\) to \(\mathcal L_{\rm r}\)
        \Else
            \State apply \(L\) from the right to \(M\); append \(L\) to \(\mathcal L_{\rm c}\)
        \EndIf
    \EndWhile
    \If{\(M\) is not a permutation matrix}
        \State complete and record the remaining reduction by Gaussian elimination
    \EndIf
    \State construct \(\mathcal C\) from \(\mathcal L_{\rm r}\), \(M\), and \(\mathcal L_{\rm c}\)
\EndIf
\State \(\mathcal C\gets\) Layer-based sliding-window resynthesis of \(\mathcal C\) as described in \red{Section~\ref{subsubsec:sliding_window}}
\State \(\mathcal C\gets\) CP-SAT-based global depth rescheduling of \(\mathcal C\) as described in Section~\ref{subsubsec:cpsat_depth_scheduling}
\State \Return\(\mathcal C\)
\end{algorithmic}
\end{algorithm}
\endgroup


\subsection{Advantages of \SHAL}
Table~\ref{tab:method_comparison} summarizes the main differences between \SHAL and representative prior approaches.
We complement this comparison by discussing the versatility of \SHAL and its applicability to larger matrices. 
A key advantage of \SHAL is full automation: once the input type and algorithmic parameters are specified, it performs the corresponding synthesis and refinement stages without requiring manual circuit decomposition or primitive-specific synthesis rules.
By default, \SHAL prioritizes circuit depth over \red{CNOT gate count}, but the same procedure also supports reverse ordering.
The \red{\((17,90)\)} AES MixColumn circuit in Table~\ref{tab:linear-circuit-comparison} illustrates this flexibility.

Both de~Brugière et al.~\cite{TQE:GBVMA21} and Shi and Feng~\cite{AC:ShiFen24} reported that their greedy methods are effective primarily for small matrices, roughly \(n<40\), but often encounter local minima for larger \(n\).
Similarly, Yuan et al. reported efficiency limitations for most \(64\times64\) matrices~\cite{ToSC:YWSZZ24}.
To address these limitations, \SHAL uses zero-gain exploration to move beyond score plateaus and maximum-weight matching to avoid exhaustive layer enumeration.
In particular, \SHAL synthesizes \red{ancilla-free CNOT} circuits for all 13 targets of size \(64\times64\) evaluated in Tables~\ref{tab:cnot-depth-comparison} and~\ref{tab:matrix-cnot-depth-comparison}.
Prior work reported \red{ancilla-free CNOT} circuits for only three of these targets.
\SHAL provides the first reported circuits for the other 10, improves the best previously reported \(\red{\mathcal D\mathcal G}\) value for two of the three targets with prior results, and matches it for the third.
Together, these capabilities support the design of new low-depth linear layers through automated evaluation of candidate matrices.

\begingroup
\newcommand{\innerline}{%
  \arrayrulecolor{black!30}%
  \specialrule{0.04pt}{0.22ex}{0.22ex}%
  \arrayrulecolor{black}%
}

\begin{table}[!tp]
\centering
\caption{Comparison of \SHAL with representative prior methods for \red{ancilla-free CNOT} circuit synthesis.}
\label{tab:method_comparison}
\adjustbox{max totalsize={\linewidth}{.78\textheight}}{%
\setlength{\tabcolsep}{3.5pt}%
\begin{tabular}{lcccccccc}
\toprule
Method
& Input
& Target
& Gaussian
& Sliding-window
& Depth scheduling
& Score
& Score update
& Year\\
\midrule
\cite{ToSC:XZLBZ20}
& \makecell[c]{Matrix}
& \makecell[c]{\red{CNOT gate count}}
& Yes
& Operation
& No
& \(h_{\mathrm{sum}}\)
& Operation & 2020\\
\innerline
\cite{zhu2023optimizing}
& \makecell[c]{Circuit}
& \makecell[c]{Depth}
& No
& Operation
& Greedy
& --
& --& 2023\\
\innerline
\cite{ToSC:YWSZZ24}
& \makecell[c]{Matrix}
& \makecell[c]{\red{CNOT gate count}/\\ Depth}
& Yes
& Operation
& No
& \(h_{\mathrm{sum}}\)
& Operation & 2024\\
\innerline
\cite{AC:ShiFen24}
& \makecell[c]{Matrix}
& \makecell[c]{Depth}
& No
& No
& No
& \(H_{\mathrm{log}},H_{\mathrm{sq}}\)
& Operation & 2024\\
\innerline
\cite{ToSC:XuSun26}
& \makecell[c]{Matrix}
& \makecell[c]{\red{CNOT gate count}/\\ Depth}
& No
& No
& No
& \(H_f\)
& Operation & 2026\\
\innerline
\red{\cite{Webster2026heuristicoptimal}}
& \red{Matrix}
& \makecell[c]{\red{CNOT gate count/}\\ \red{Depth}}
& \red{No}
& \red{No}
& \red{No}
& \makecell[c]{\red{\(H_{\mathrm{sum}},H_{\mathrm{log}}\),}\\ \red{Vector\(^{\ddagger}\)}}
& \red{Operation} & \red{2026}\\
\innerline
\SHAL
& \makecell[c]{\textbf{Matrix/}\\ \textbf{Circuit}$^\dagger$}
& \textbf{\makecell[c]{Depth}}
& \textbf{Yes}
& \makecell[c]{\textbf{Layer}}
& \textbf{CP-SAT}
& \textbf{\(\Delta H_f\)}
& \makecell[c]{\textbf{Layer}}
& \textbf{2026}\\
\bottomrule
\end{tabular}%
}
\par\noindent
\parbox{\linewidth}{\raggedright\footnotesize
  \({}^{\dagger}\) \red{Ancilla-free CNOT circuits} \blue{only}.\par
  \red{\({}^{\ddagger}\) Among A* and Greedy in~\cite{Webster2026heuristicoptimal}, only Greedy uses the vector heuristic.}%
}
\end{table}
\endgroup
\section{Experimental Evaluation}
\label{sec:benchmarks_circuit_evaluation}

\red{In this section, we present the experimental results of \SHAL and discuss their implications for quantum circuits implementing AES}.

\subsection{Experiments on Random Matrices}
\label{subsec:layer-wise-analysis}

We conduct \red{three} experiments to examine the effect of zero-gain operations, compare \SHAL with the depth-oriented methods of~\cite{AC:ShiFen24,Webster2026heuristicoptimal}, \red{and assess the contribution of each optimization stage.}
Throughout this subsection, the \emph{density} of an \(n\times n\) binary matrix is defined as the number of its nonzero entries divided by \(n^2\).
We generate the input matrices using a fixed random seed and reuse the same matrices across methods and parameter settings within each experiment.
\red{Although the other scoring criteria yielded similar results, we report results for \SHAL using \(\Delta H_{\mathrm{sum}}\) in all three experiments, as it generally performed slightly better.}
\red{We vary the zero-gain selection probability \(p_0\) in the first experiment and set \(p_0=0.9\) in the other two.}
We ran the C++20 implementations of \SHAL and the method of~\cite{AC:ShiFen24} on an AMD Ryzen Threadripper 2990WX with 32 cores and 64 threads, 128~GiB of RAM, and CentOS Linux~7.
We ran the public Python implementation of~\cite{Webster2026heuristicoptimal} on an AMD Ryzen 9 7950X.

\subsubsection{Effect of Zero-Gain Operations}
We consider random invertible \(32\times32\) binary matrices with densities ranging from \(1/8\) to \(7/8\).
For each density, we use 100 fixed matrices and perform 1,000 independent initial-synthesis runs per matrix for every \(p_0\in\{0,0.1,0.25,0.5,0.75,0.9,1\}\).
Across the tested densities, increasing \(p_0\) generally lowers the best circuit depth, increases the corresponding \red{CNOT gate count}, and sharply reduces the number of runs that return an empty layer.
For example, at a density of \(4/8\), the average per-matrix best \((\mathcal D,\red{\mathcal G})\) changes from \((33.76,289.23)\) at \(p_0=0\) to \((29.86,309.56)\) at \(p_0=1\).
Over the same range, the percentage of runs that return an empty layer decreases from \(47.525\%\) to \(0.004\%\).
Appendix~\ref{app:Zero-gain_effects} presents the complete results for all densities and \(p_0\) values.

\subsubsection{Depth Comparison}
We evaluate random invertible binary matrices of sizes \(20\times20\), \(24\times24\), \(28\times28\), and \(32\times32\) at seven densities ranging from \(1/8\) to \(7/8\).
For each size and density, we use ten matrices, giving 280 matrices in total.
We first compare the \red{mean depths} of \SHAL and the depth-oriented methods of~\cite{AC:ShiFen24,Webster2026heuristicoptimal}.\footnote{\red{We could not find public synthesis code for~\cite{zhu2023optimizing,ToSC:YWSZZ24}.}
The implementation of~\cite{ToSC:XuSun26} is restricted to circulant-structured matrices.}
\red{For the method of~\cite{AC:ShiFen24} (\(H_{\mathrm{log}}\)) and \SHAL (\(\Delta H_{\mathrm{sum}}\), \(p_0=0.9\)), we averaged the depths of all completed runs within one hour of accumulated algorithm time per matrix across all worker threads.
Since A* and Greedy~\cite{Webster2026heuristicoptimal} are deterministic, we ran each once per matrix and parameter setting.
For Greedy, we tested 16 configurations and selected the one with the lowest mean depth among those that synthesized all 280 matrices.\footnote{We fixed the scaling factor (\texttt{hr=1}) and stagnation threshold (\texttt{wMax=10}).
The selected configuration prioritizes the vector heuristic (\texttt{hv=1}), uses the logarithmic criterion for tie-breaking (\texttt{hl=1}), and considers both the inverse (\texttt{hi=1}) and transpose (\texttt{ht=1}).}
With this configuration, Greedy achieved a lower mean depth than A* on the matrices synthesized by both.
For each of the three methods, we selected the scoring criterion and heuristic configuration that performed best overall in terms of circuit depth in our experiments.
The selected configuration was fixed across all 280 matrices.
Table~\ref{tab:random-mean-depth} reports mean depths over 70 matrices per size.
Overall, \SHAL reduced the mean depth by \(29.64\%\) relative to~\cite{AC:ShiFen24} and \(31.96\%\) relative to Greedy.}

\begin{table}[!t]
\centering
\caption{Mean-depth comparison on random invertible \(n\times n\) matrices.}
\label{tab:random-mean-depth}
\footnotesize
\setlength{\tabcolsep}{2.5pt}
\renewcommand{\arraystretch}{1.12}
\begin{tabular*}{.62\linewidth}{@{\extracolsep{\fill}}cccc@{}}
\toprule
\(n\) & \cite{AC:ShiFen24} & \cite{Webster2026heuristicoptimal} & \SHAL \\
\midrule
20 & 14.48 & 16.70 & \textbf{11.01} \\
24 & 18.54 & 20.14 & \textbf{13.52} \\
28 & 23.60 & 24.30 & \textbf{16.42} \\
32 & 30.12 & 28.56 & \textbf{20.08} \\
\midrule
Overall & 21.69 & 22.43 & \textbf{15.26} \\
\bottomrule
\end{tabular*}
\end{table}

\begin{figure}[!t]
    \centering
    \includegraphics[width=\textwidth]{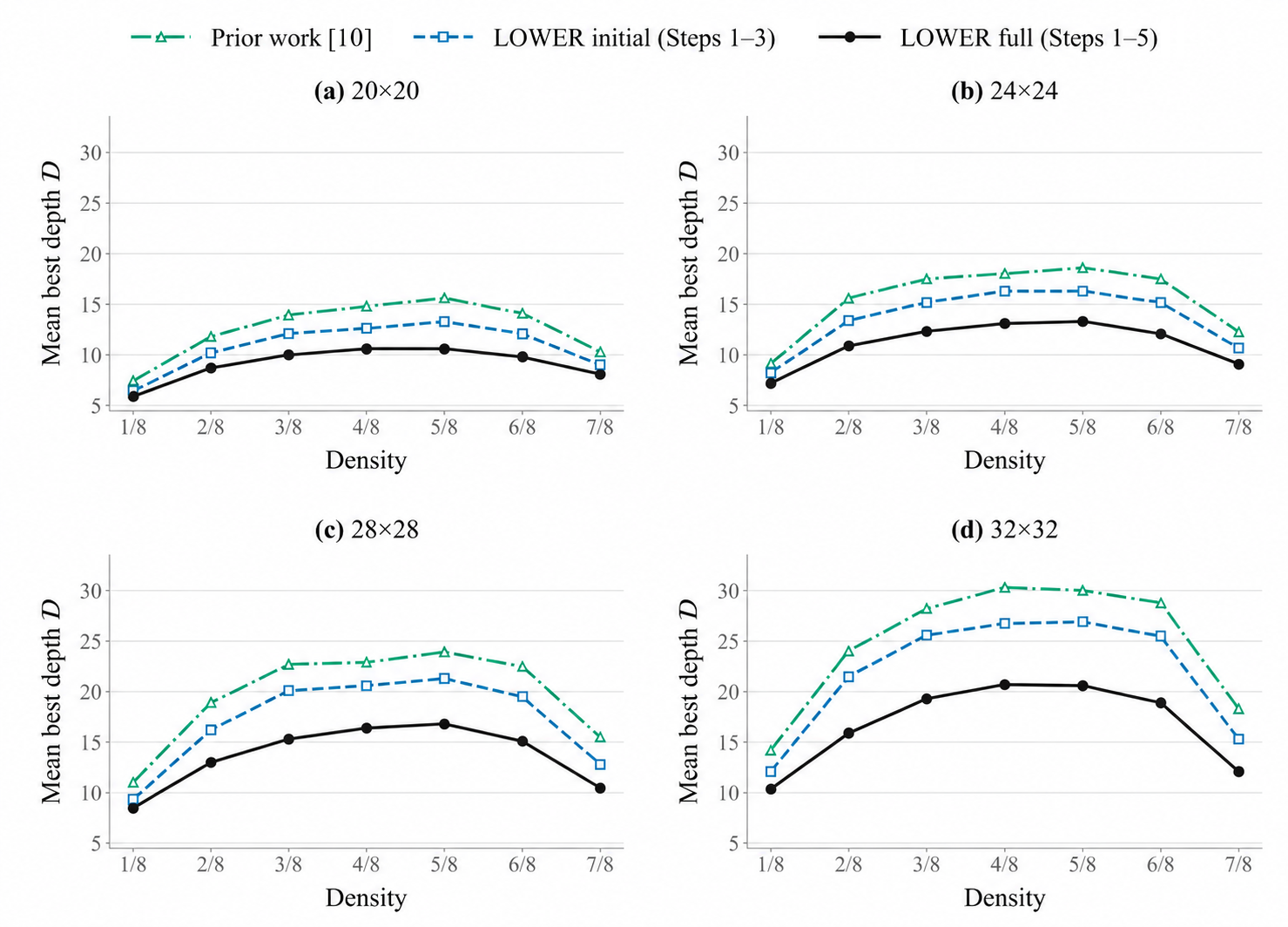}
    \caption{Best-depth comparison between the method of~\cite{AC:ShiFen24} and \SHAL on random invertible matrices under an equal time budget.}
    \label{fig:random-best-depth-1hour}
\end{figure}

\red{Our primary objective is the minimum depth attainable within one hour, which the mean alone does not determine.
We omit A* and Greedy here because repeated runs yield identical results.}
For each matrix \red{of the same 280 matrices used in Table~\ref{tab:random-mean-depth}}, we record the minimum depth \(\mathcal D\) and average these minima over the ten matrices at each size and density.
Figure~\ref{fig:random-best-depth-1hour} compares the method of~\cite{AC:ShiFen24} with the initial and fully optimized circuits produced by \SHAL.
Even before refinement, the layer-wise initial synthesis achieves a lower average of the best depths at every tested size and density.
Layer-based sliding-window resynthesis and CP-SAT rescheduling further reduce depth, with the gap relative to the prior method generally increasing with matrix size and becoming more pronounced at densities near \(1/2\).

\subsubsection{\red{Effect of Each Optimization Stage}}
\red{We reuse the 70 random invertible \(32\times32\) binary matrices from the preceding depth comparison, with ten matrices at each of seven densities from \(1/8\) to \(7/8\).}
\red{We perform 100 runs per matrix.}
\red{Table~\ref{tab:stage-comparison} reports the mean depth after each stage across the same 1,000 runs per density.}
\red{Sliding-window resynthesis accounts for most of the depth reduction, decreasing the mean depth from 32.24 to 20.26, while CP-SAT rescheduling further reduces it to 20.08.}

\begin{table}[!t]
\centering
\caption{\red{Mean circuit depth after Steps~3--5 of \SHAL for random invertible \(32\times32\) binary matrices.}}
\label{tab:stage-comparison}
\footnotesize
\setlength{\tabcolsep}{3pt}
\renewcommand{\arraystretch}{1.12}
{\color{black}
\begin{tabular*}{.72\linewidth}{@{\extracolsep{\fill}}cccc@{}}
\toprule
Density
& \shortstack{Step 3\\Initial synthesis}
& \shortstack{Step 4\\Sliding-window}
& \shortstack{Step 5\\CP-SAT} \\
\midrule
\(1/8\) & 15.55 & 12.47 & 12.42 \\
\(2/8\) & 30.74 & 19.39 & 19.23 \\
\(3/8\) & 38.88 & 23.26 & 23.01 \\
\(4/8\) & 40.99 & 24.43 & 24.19 \\
\(5/8\) & 41.16 & 24.68 & 24.41 \\
\(6/8\) & 38.40 & 22.83 & 22.63 \\
\(7/8\) & 19.96 & 14.75 & 14.68 \\
\midrule
\textbf{Overall} & \textbf{32.24} & \textbf{20.26} & \textbf{20.08} \\
\bottomrule
\end{tabular*}
}
\end{table}

\subsection{Evaluation of Cryptographic Linear Layers}
\label{subsec:cryptographic-linear-layers}

We evaluate a total of 73 linear transformations.
Our benchmark set includes all 53 transformations considered in the prior work~\cite{ToSC:XZLBZ20}, along with 20 additional targets drawn primarily from NIST, ISO/IEC, and national standards, as well as related studies.
The targets are organized into three groups:
\begin{enumerate}
\item AES MixColumn, the five Ascon and the eight \mbox{SHA-2} linear functions.
\item 30 linear components used in block ciphers and hash functions.
\item 29 diffusion matrices proposed in prior studies.
\end{enumerate}

\red{We synthesized the circuits in the environment described in Section~\ref{subsec:layer-wise-analysis}.}
Detailed comparisons are provided in Appendix~\ref{app:detailed-circuit-comparisons}. 
For 14 of the 73 targets, \SHAL provides the first reported \red{ancilla-free CNOT} circuits.
Among the remaining targets, it reduces the best prior \(\mathcal D\) for 45 targets and matches it for 14.
Although \(\mathcal D\) and \(\red{\mathcal G}\) generally exhibit a trade-off, \SHAL strictly improves the minimum reported \(\mathcal D\red{\mathcal G}\) for 48 out of the 59 comparable targets and matches it for the remaining 11.

Beyond the improvements for NIST-standardized primitives summarized in Table~\ref{tab:linear-circuit-comparison}, \SHAL strictly improves both \(\mathcal D\) and \(\red{\mathcal G}\) for several other targets, including Fox MU4, Whirlwind~\(M_0\), and Whirlwind~\(M_1\).
For the diffusion-matrix benchmarks, \SHAL improves the best prior result for the previously studied $64\times64$ matrix and provides the first reported \red{ancilla-free CNOT} circuits for five additional matrices of the same width.
Overall, these results demonstrate that \SHAL effectively synthesizes compact, low-depth \red{ancilla-free CNOT} circuits for linear layers.

\subsection{Implications for AES Quantum Circuits}
\label{subsec:quantum-aes}
\blue{We \red{evaluate} how replacing the \red{ancilla-free} MixColumn circuits with \SHAL circuits affects the \red{overall gate count} and depth of one forward AES evaluation, with all other components held fixed.
In a Grover oracle, running the AES circuit in reverse to uncompute its output after marking incurs an additional cost beyond this forward evaluation.
For a single MixColumn circuit, let \(\Delta\red{\mathcal G}\) denote the \red{change} in \red{CNOT gate count}, computed as the replacement value minus the original value.
AES applies MixColumn to all four columns in each of the first \(N_r-1\) rounds, where \(N_r\) is the number of rounds.
The total \red{CNOT gate count} therefore changes by \(4(N_r-1)\Delta\red{\mathcal G}\).
\red{The change in overall circuit depth, however, depends on the gate dependencies within each AES implementation.}}

\blue{\red{To assess these effects, we use the publicly available AES-128 quantum implementations of Huang et al.~\cite{EC:HuaZhaLin25} and Jang et al.~\cite{CiC:JBKSSC25}.
For Jang et al., we consider all 12 AES-128 implementations of their regular and shallow architectures, which use ancilla-free MixColumn circuits.
We replace only the ancilla-free MixColumn circuits, retaining the original S-boxes and key schedules.
We measure the circuit depth and gate count using ProjectQ with its default compiler.}}

\blue{\red{For the six implementations of Jang et al.~\cite{CiC:JBKSSC25} using the $(10,131)$ MixColumn circuit~\cite{AC:ShiFen24}, our $(9,98)$ circuit reduces the overall depth by $1.16\%$--$2.51\%$ and the gate count by $0.22\%$--$0.61\%$.
For their six implementations using the $(35,91)$ MixColumn circuit~\cite{ToSC:YWSZZ24}, our $(17,90)$ circuit reduces the gate count by $0.007\%$--$0.019\%$ and the overall depth by $5.06\%$ in one implementation while preserving it in the remaining five.
For the implementation of Huang et al.~\cite{EC:HuaZhaLin25}, replacing the $(13,105)$ MixColumn circuit with our $(17,90)$ circuit reduces the gate count by $0.19\%$ while preserving the overall depth.}}

\section{Conclusion and Future Work}
\label{sec:conclusion}

\red{In this paper, we introduced \SHAL, a framework that explicitly accounts for circuit-level parallelism by jointly selecting matrix operations whose CNOT gates act on disjoint qubits.}
Across the 73 evaluated linear components, \SHAL improves or matches the best reported \red{trade-offs between depth and CNOT gate count} \blue{for \red{ancilla-free CNOT} circuits} and provides the first \blue{such circuits} for several targets not covered by prior work.
Notably, \SHAL improves \red{ancilla-free CNOT} implementations of linear components from the NIST standards AES, Ascon, and \mbox{SHA-2}.
For AES MixColumn, \red{optimizing first for depth or first for CNOT gate count yields new reported minima for the respective objectives} \blue{among \red{ancilla-free CNOT} circuits}.
\red{Across all 13 AES-128 implementations evaluated, replacing the original MixColumn circuits with ours reduces the overall gate count without increasing the circuit depth.}
More broadly, these results demonstrate the value of optimized linear circuits
\blue{as standalone components and illustrate their potential use in quantum
implementations of cryptographic primitives.}

For Ascon and SHA-256, straightforward out-of-place linear circuits already achieve depth 3~\cite{OhEtAl2024ASCON,jang2025quantum}.
Our \red{ancilla-free \red{CNOT}} circuits avoid \red{a separate output register} but incur greater depth and generally higher \red{CNOT gate counts}, making direct substitution unlikely to improve the overall quantum resource trade-off.
Whether the depth of the nonlinear components can be reduced sufficiently to offset this increase remains unclear.
We therefore leave joint optimization with in-place nonlinear circuits to future work, \red{aiming to reduce the number of qubits through qubit reuse}, uncomputation, and global scheduling.

\section*{Code and Data Availability}

All reported circuits are publicly available at
\url{https://github.com/DFNC-Lab/LOWER}.
Upon acceptance, the source code of \SHAL will also be made publicly available in the same repository.


\section*{Acknowledgments}
This work was supported by the National Research Foundation of Korea (NRF) grant funded by the Korea government (MSIT) (No.~RS-2025-00564126) and by the Basic Science Research Program through the National Research Foundation of Korea (NRF) funded by the Ministry of Education (No.~RS-2025-25411243).

\section*{Author Contributions}

\textbf{Namil Kim:} Conceptualization, Writing -- original draft.
\textbf{Seungjun Baek:} Methodology, Writing -- review \& editing.
\textbf{Wonwoo Song:} Validation, Writing -- review \& editing.
\textbf{Jongsung Kim:} Supervision.

The authors used OpenAI's ChatGPT and Codex to assist with manuscript revision, figure editing, and literature searches. 
The authors reviewed the final manuscript and take full responsibility for its content.

\bibliographystyle{quantum}
\bibliography{reference}

@techreport{AES,
  author       = {{National Institute of Standards and Technology}},
  title        = {{Advanced Encryption Standard} ({AES})},
  institution  = {National Institute of Standards and Technology},
  type         = {{FIPS PUB}},
  number       = {197},
  year         = {2001},
  doi          = {10.6028/NIST.FIPS.197}
}

@article{ReyTahAsh18,
  author       = {Arash Reyhani-Masoleh and Mostafa Taha and Doaa Ashmawy},
  title        = {Smashing the Implementation Records of {AES} {S}-box},
  journal      = {{IACR} Transactions on Cryptographic Hardware and Embedded Systems},
  volume       = {2018},
  number       = {2},
  pages        = {298--336},
  year         = {2018},
  doi          = {10.46586/tches.v2018.i2.298-336}
}

@article{TCHES:HadBlo25,
  author       = {Vedad Had{\v z}i{\'c} and Roderick Bloem},
  title        = {Efficient and Composable Masked {AES} {S}-Box Designs Using Optimized Inverters},
  journal      = {{IACR} Transactions on Cryptographic Hardware and Embedded Systems},
  volume       = {2025},
  number       = {1},
  pages        = {656--683},
  publisher    = {Ruhr-Universit{\"a}t Bochum},
  year         = {2025},
  doi          = {10.46586/tches.v2025.i1.656-683}
}

@article{TCHES:JBKK25,
  author       = {Yongjin Jeon and Seungjun Baek and Giyoon Kim and Jongsung Kim},
  title        = {A Framework for Generating {S}-Box Circuits with {Boyar--Peralta} Algorithm-Based Heuristics, and Its Applications to {AES}, {SNOW3G}, and {Saturnin}},
  journal      = {{IACR} Transactions on Cryptographic Hardware and Embedded Systems},
  volume       = {2025},
  number       = {1},
  pages        = {586--631},
  publisher    = {Ruhr-Universit{\"a}t Bochum},
  year         = {2025},
  doi          = {10.46586/tches.v2025.i1.586-631}
}

@article{TCHES:KBJHK25,
  author       = {Kim, Giyoon and Baek, Seungjun and Jeon, Yongjin and Had{\v z}i{\'c}, Vedad and Kim, Jongsung},
  title        = {Bitsliced Segment-Based Search Technique for Low-Depth and Hardware-Efficient {S}-Box Circuits},
  journal      = {{IACR} Transactions on Cryptographic Hardware and Embedded Systems},
  volume       = {2026},
  number       = {3},
  pages        = {1152--1176},
  year         = {2026},
  doi          = {10.46586/tches.v2026.i3.1152-1176}
}

@article{ToSC:XZLBZ20,
  author       = {Zejun Xiang and Xiangyong Zeng and Da Lin and Zhenzhen Bao and Shasha Zhang},
  title        = {Optimizing Implementations of Linear Layers},
  journal      = {{IACR} Transactions on Symmetric Cryptology},
  volume       = {2020},
  number       = {2},
  pages        = {120--145},
  publisher    = {Ruhr-Universit{\"a}t Bochum},
  year         = {2020},
  issn         = {2519-173X},
  doi          = {10.46586/tosc.v2020.i2.120-145}
}

@inproceedings{zhu2023optimizing,
  author       = {Zhu, Chengkai and Huang, Zhenyu},
  title        = {Optimizing the Depth of Quantum Implementations of Linear Layers},
  editor       = {Yi Deng and Moti Yung},
  booktitle    = {Inscrypt~2022},
  pages        = {129--147},
  publisher    = {Springer, Cham},
  year         = {2023},
  doi          = {10.1007/978-3-031-26553-2_7}
}

@article{ToSC:YWSZZ24,
  author       = {Yufei Yuan and Wenling Wu and Tairong Shi and Lei Zhang and Yu Zhang},
  title        = {A Framework to Improve the Implementations of Linear Layers},
  journal      = {{IACR} Transactions on Symmetric Cryptology},
  volume       = {2024},
  number       = {2},
  pages        = {322--347},
  publisher    = {Ruhr-Universit{\"a}t Bochum},
  year         = {2024},
  doi          = {10.46586/tosc.v2024.i2.322-347}
}

@inproceedings{AC:LPZW23,
  author       = {Qun Liu and Bart Preneel and Zheng Zhao and Meiqin Wang},
  title        = {Improved Quantum Circuits for {AES}: Reducing the Depth and the Number of Qubits},
  editor       = {Jian Guo and Ron Steinfeld},
  booktitle    = {ASIACRYPT~2023, Part~III},
  pages        = {67--98},
  publisher    = {Springer, Singapore},
  year         = {2023},
  doi          = {10.1007/978-981-99-8727-6_3}
}

@inproceedings{AC:ShiFen24,
  author       = {Haotian Shi and Xiutao Feng},
  title        = {Quantum Circuits of {AES} with a Low-Depth Linear Layer and a New Structure},
  editor       = {Kai-Min Chung and Yu Sasaki},
  booktitle    = {ASIACRYPT~2024, Part~VIII},
  pages        = {358--395},
  publisher    = {Springer, Singapore},
  year         = {2025},
  doi          = {10.1007/978-981-96-0944-4_12}
}

@article{ZSWS24,
  author       = {Zhang, Mengyuan and Shi, Tairong and Wu, Wenling and Sui, Han},
  title        = {Optimized quantum circuit of {AES} with interlacing-uncompute structure},
  journal      = {IEEE Transactions on Computers},
  volume       = {73},
  number       = {11},
  pages        = {2563--2575},
  publisher    = {IEEE},
  year         = {2024},
  doi          = {10.1109/TC.2024.3449094}
}

@article{ToSC:XuSun26,
  author       = {Buji Xu and Xiaoming Sun},
  title        = {Utilizing Circulant Structure to Optimize the Implementations of Linear Layers},
  journal      = {{IACR} Transactions on Symmetric Cryptology~},
  volume       = {2026},
  number       = {2},
  publisher    = {Ruhr-Universit{\"a}t Bochum},
  year         = {2026},
  doi          = {10.46586/tosc.an2i89ylpgf9},
  note         = {24 pages}
}

@article{ToSC:JPST17,
  author       = {J{\'e}r{\'e}my Jean and Thomas Peyrin and Siang Meng Sim and Jade Tourteaux},
  title        = {Optimizing Implementations of Lightweight Building Blocks},
  journal      = {{IACR} Transactions on Symmetric Cryptology},
  volume       = {2017},
  number       = {4},
  pages        = {130--168},
  publisher    = {Ruhr-Universit{\"a}t Bochum},
  year         = {2017},
  issn         = {2519-173X},
  doi          = {10.46586/tosc.v2017.i4.130-168}
}

@inproceedings{STOC:Grover96,
  author       = {Lov K. Grover},
  title        = {A Fast Quantum Mechanical Algorithm for Database Search},
  booktitle    = {{STOC}~1996},
  pages        = {212--219},
  publisher    = {{ACM} Press},
  month        = {May},
  year         = {1996},
  doi          = {10.1145/237814.237866}
}

@inproceedings{PQCRYPTO:GLRS16,
  author       = {Markus Grassl and Brandon Langenberg and Martin Roetteler and Rainer Steinwandt},
  title        = {Applying {Grover}'s Algorithm to {AES}: Quantum Resource Estimates},
  editor       = {Tsuyoshi Takagi},
  booktitle    = {PQCrypto~2016},
  pages        = {29--43},
  publisher    = {Springer, Cham},
  year         = {2016},
  doi          = {10.1007/978-3-319-29360-8_3}
}

@inproceedings{EC:JNRV20,
  author       = {Samuel Jaques and Michael Naehrig and Martin Roetteler and Fernando Virdia},
  title        = {Implementing {Grover} Oracles for Quantum Key Search on {AES} and {LowMC}},
  editor       = {Anne Canteaut and Yuval Ishai},
  booktitle    = {EUROCRYPT~2020, Part~II},
  pages        = {280--310},
  publisher    = {Springer, Cham},
  year         = {2020},
  doi          = {10.1007/978-3-030-45724-2_10}
}

@article{LPS20,
  author       = {Brandon Langenberg and Hai Pham and Rainer Steinwandt},
  title        = {Reducing the Cost of Implementing the {Advanced Encryption Standard} as a Quantum Circuit},
  journal      = {IEEE Transactions on Quantum Engineering},
  volume       = {1},
  pages        = {1--12},
  year         = {2020},
  doi          = {10.1109/TQE.2020.2965697}
}

@techreport{NIST:SP800232,
  author       = {S{\"o}nmez Turan, Meltem and Kerry A. McKay and Donghoon Chang and Jinkeon Kang and John Kelsey},
  title        = {{Ascon}-Based Lightweight Cryptography Standards for Constrained Devices: Authenticated Encryption, Hash, and Extendable Output Functions},
  institution  = {National Institute of Standards and Technology},
  type         = {NIST Special Publication},
  number       = {800-232},
  month        = {August},
  year         = {2025},
  doi          = {10.6028/NIST.SP.800-232}
}

@techreport{FIPS180-4,
  author       = {{National Institute of Standards and Technology}},
  title        = {Secure Hash Standard ({SHS})},
  institution  = {National Institute of Standards and Technology},
  type         = {{FIPS PUB}},
  number       = {180-4},
  year         = {2015},
  doi          = {10.6028/NIST.FIPS.180-4}
}

@inproceedings{BCC+24,
  author       = {Baksi, Anubhab and Chakraborty, Sumanta and Chattopadhyay, Anupam and Chun, Matthew and Islam, SK Hafizul and Jang, Kyungbae and Kim, Hyunji and Oh, Yujin and Roy, Soham and Seo, Hwajeong and Wang, Siyi},
  title        = {Quantum implementation of linear and non-linear layers},
  booktitle    = {{SOCC}~2024},
  pages        = {1--6},
  publisher    = {IEEE},
  year         = {2024},
  doi          = {10.1109/SOCC62300.2024.10737862}
}

@misc{royquantum,
  author       = {Roy, Soham and Baksi, Anubhab and Chattopadhyay, Anupam},
  title        = {Quantum Implementation of {ASCON} Linear Layer},
  howpublished = {\href{https://csrc.nist.gov/csrc/media/Events/2023/lightweight-cryptography-workshop-2023/documents/accepted-papers/06-quantum-implementation-ascon-linear-layer.pdf}{{NIST} Lightweight Cryptography Workshop}},
  year         = {2023},
  url          = {https://csrc.nist.gov/csrc/media/Events/2023/lightweight-cryptography-workshop-2023/documents/accepted-papers/06-quantum-implementation-ascon-linear-layer.pdf},
  shorturl     = {csrc.nist.gov}
}

@article{jang2025quantum,
  author       = {Jang, Kyungbae and Lim, Sejin and Oh, Yujin and Kim, Hyunjun and Baksi, Anubhab and Chakraborty, Sumanta and Seo, Hwajeong},
  title        = {Quantum implementation and analysis of {SHA}-2 and {SHA}-3},
  journal      = {IEEE Transactions on Emerging Topics in Computing},
  volume       = {13},
  number       = {3},
  pages        = {919--934},
  publisher    = {IEEE},
  year         = {2025},
  doi          = {10.1109/TETC.2025.3546648}
}

@article{almazrooie2018quantum,
  author       = {Almazrooie, Mishal and Samsudin, Azman and Abdullah, Rosni and Mutter, Kussay N.},
  title        = {Quantum reversible circuit of {AES}-128},
  journal      = {Quantum Information Processing},
  volume       = {17},
  number       = {5},
  pages        = {112},
  publisher    = {Springer},
  year         = {2018},
  doi          = {10.1007/s11128-018-1864-3}
}

@inproceedings{AC:ZWSLW20,
  author       = {Jian Zou and Zihao Wei and Siwei Sun and Ximeng Liu and Wenling Wu},
  title        = {Quantum Circuit Implementations of {AES} with Fewer Qubits},
  editor       = {Shiho Moriai and Huaxiong Wang},
  booktitle    = {ASIACRYPT~2020, Part~II},
  pages        = {697--726},
  publisher    = {Springer, Cham},
  year         = {2020},
  doi          = {10.1007/978-3-030-64834-3_24}
}

@article{lee2023t,
  author       = {Lee, Jongheon and Lee, Sokjoon and Lee, You-Seok and Choi, Dooho},
  title        = {{T}-depth reduction method for efficient {SHA}-256 quantum circuit construction},
  journal      = {IET Information Security},
  volume       = {17},
  number       = {1},
  pages        = {46--65},
  publisher    = {Wiley Online Library},
  year         = {2023},
  doi          = {10.1049/ise2.12074}
}

@book{Art11,
  author       = {Michael Artin},
  title        = {Algebra},
  edition      = {2nd},
  publisher    = {Pearson Prentice Hall},
  year         = {2011},
  isbn         = {9780132413770},
  lccn         = {2010017573},
  url          = {https://books.google.com/books?id=QsOfPwAACAAJ},
  shorturl     = {books.google.com}
}

@article{Webster2026heuristicoptimal,
  author       = {Webster, Mark and Koutsioumpas, Stergios and Browne, Dan E.},
  title        = {Heuristic and Optimal Synthesis of {CNOT} and {Clifford} Circuits},
  journal      = {Quantum},
  volume       = {10},
  pages        = {2212},
  month        = {September},
  year         = {2026},
  doi          = {10.22331/q-2026-09-21-2212}
}

@article{TQE:GBVMA21,
  author       = {Goubault de Brugi{\`e}re, Timoth{\'e}e and Marc Baboulin and Beno{\^i}t Valiron and Simon Martiel and Cyril Allouche},
  title        = {Reducing the depth of linear reversible quantum circuits},
  journal      = {IEEE Transactions on Quantum Engineering},
  volume       = {2},
  pages        = {1--22},
  publisher    = {IEEE},
  year         = {2021},
  doi          = {10.1109/TQE.2021.3091648}
}

@article{Edmonds65,
  author       = {Jack Edmonds},
  title        = {Maximum Matching and a Polyhedron with 0,1-Vertices},
  journal      = {Journal of Research of the National Bureau of Standards, Section B: Mathematics and Mathematical Physics},
  volume       = {69B},
  number       = {1--2},
  pages        = {125--130},
  year         = {1965},
  doi          = {10.6028/jres.069B.013}
}

@inproceedings{Gabow90,
  author       = {Harold N. Gabow},
  title        = {Data Structures for Weighted Matching and Nearest Common Ancestors with Linking},
  booktitle    = {{SODA}~1990},
  pages        = {434--443},
  publisher    = {{SIAM}},
  year         = {1990},
  url          = {https://web.eecs.umich.edu/~pettie/matching/Gabow-maximum-matching-LCA-with-linking.pdf},
  shorturl     = {web.eecs.umich.edu}
}

@book{BGL,
  author       = {Siek, Jeremy G. and Lee, Lie-Quan and Lumsdaine, Andrew},
  title        = {The {Boost Graph Library}: User Guide and Reference Manual},
  publisher    = {Addison-Wesley Professional},
  year         = {2002},
  isbn         = {9780201729146},
  url          = {https://www.informit.com/store/boost-graph-library-user-guide-and-reference-manual-9780201729146},
  shorturl     = {www.informit.com}
}

@inproceedings{EC:HuaZhaLin25,
  author       = {Zhenyu Huang and Fuxin Zhang and Dongdai Lin},
  title        = {Constructing Quantum Implementations with the Minimal {T}-depth or Minimal Width and Their Applications},
  editor       = {Serge Fehr and Pierre-Alain Fouque},
  booktitle    = {EUROCRYPT~2025, Part~I},
  pages        = {155--185},
  publisher    = {Springer, Cham},
  year         = {2025},
  doi          = {10.1007/978-3-031-91107-1_6}
}

@article{CiC:JBKSSC25,
  author       = {Kyungbae Jang and Anubhab Baksi and Hyunji Kim and Gyeongju Song and Hwajeong Seo and Anupam Chattopadhyay},
  title        = {Quantum Analysis of {AES}},
  journal      = {{IACR} Communications in Cryptology},
  volume       = {2},
  number       = {1},
  pages        = {25},
  publisher    = {IACR},
  year         = {2025},
  doi          = {10.62056/ay11zo-3y}
}

@article{OhEtAl2024ASCON,
  author       = {Yujin Oh and Kyungbae Jang and Anubhab Baksi and Hwajeong Seo},
  title        = {Depth-Optimized Quantum Circuits for {ASCON}: {AEAD} and {HASH}},
  journal      = {Mathematics},
  volume       = {12},
  number       = {9},
  pages        = {1337},
  year         = {2024},
  doi          = {10.3390/math12091337}
}

@misc{ORTools,
  author       = {Laurent Perron and Fr{\'e}d{\'e}ric Didier},
  title        = {{OR-Tools CP-SAT} v9.15},
  howpublished = {\href{https://developers.google.com/optimization/cp/cp_solver/}{Google}},
  year         = {2026},
  url          = {https://developers.google.com/optimization/cp/cp_solver/},
  shorturl     = {developers.google.com}
}

@inproceedings{INDOCRYPT:WJBCLC25,
  author       = {Siyi Wang and Kyungbae Jang and Anubhab Baksi and Sumanta Chakraborty and Bryan Lee and Anupam Chattopadhyay and Hwajeong Seo},
  title        = {New Results in Quantum Analysis of {LED}: Featuring One and Two Oracle Attacks},
  editor       = {Ratna Dutta and Luca De Feo and Sugata Gangopadhyay},
  booktitle    = {INDOCRYPT~2025},
  pages        = {339--364},
  publisher    = {Springer, Cham},
  year         = {2026},
  doi          = {10.1007/978-3-032-13301-4_15}
}

@article{lin2023quantum,
  author       = {Lin, Da and Xiang, Zejun and Xu, Runqing and Zeng, Xiangyong and Zhang, Shasha},
  title        = {Quantum circuit implementations of {SM}4 block cipher based on different gate sets},
  journal      = {Quantum Information Processing},
  volume       = {22},
  number       = {7},
  pages        = {282},
  publisher    = {Springer},
  year         = {2023},
  doi          = {10.1007/s11128-023-04002-4}
}

@article{zou2022new,
  author       = {Zou, Jian and Li, Liji and Wei, Zihao and Luo, Yiyuan and Liu, Qian and Wu, Wenling},
  title        = {New quantum circuit implementations of {SM}4 and {SM}3},
  journal      = {Quantum Information Processing},
  volume       = {21},
  number       = {5},
  pages        = {181},
  publisher    = {Springer},
  year         = {2022},
  doi          = {10.1007/s11128-022-03518-5}
}

@inproceedings{SVCC:OJYS24,
  author       = {Oh, Yujin and Jang, Kyungbae and Yang, Yujin and Seo, Hwajeong},
  title        = {Quantum Implementation and Analysis of {ARIA}},
  booktitle    = {{SVCC}~2024},
  pages        = {1--7},
  publisher    = {IEEE},
  year         = {2024},
  doi          = {10.1109/SVCC61185.2024.10637311}
}

@article{zou2022some,
  author       = {Zou, Jian and Wei, Zihao and Sun, Siwei and Luo, Yiyuan and Liu, Qian and Wu, Wenling},
  title        = {Some efficient quantum circuit implementations of {Camellia}},
  journal      = {Quantum Information Processing},
  volume       = {21},
  number       = {4},
  pages        = {131},
  publisher    = {Springer},
  year         = {2022},
  doi          = {10.1007/s11128-022-03477-x}
}

@inproceedings{FSE:SKOP15,
  author       = {Siang Meng Sim and Khoongming Khoo and Fr{\'e}d{\'e}rique Oggier and Thomas Peyrin},
  title        = {Lightweight {MDS} Involution Matrices},
  editor       = {Gregor Leander},
  booktitle    = {{FSE}~2015},
  pages        = {471--493},
  publisher    = {Springer, Berlin, Heidelberg},
  year         = {2015},
  doi          = {10.1007/978-3-662-48116-5_23}
}

@inproceedings{C:BeiKraLea16,
  author       = {Christof Beierle and Thorsten Kranz and Gregor Leander},
  title        = {Lightweight Multiplication in {$\text{GF}(2^n)$} with Applications to {MDS} Matrices},
  editor       = {Matthew Robshaw and Jonathan Katz},
  booktitle    = {CRYPTO~2016, Part~I},
  pages        = {625--653},
  publisher    = {Springer, Berlin, Heidelberg},
  year         = {2016},
  doi          = {10.1007/978-3-662-53018-4_23}
}

@inproceedings{FSE:LiuSim16,
  author       = {Meicheng Liu and Siang Meng Sim},
  title        = {Lightweight {MDS} Generalized Circulant Matrices},
  editor       = {Thomas Peyrin},
  booktitle    = {{FSE}~2016},
  pages        = {101--120},
  publisher    = {Springer, Berlin, Heidelberg},
  year         = {2016},
  doi          = {10.1007/978-3-662-52993-5_6}
}

@inproceedings{FSE:LiWan16,
  author       = {Yongqiang Li and Mingsheng Wang},
  title        = {On the Construction of Lightweight Circulant Involutory {MDS} Matrices},
  editor       = {Thomas Peyrin},
  booktitle    = {{FSE}~2016},
  pages        = {121--139},
  publisher    = {Springer, Berlin, Heidelberg},
  year         = {2016},
  doi          = {10.1007/978-3-662-52993-5_7}
}

@article{SarSye16,
  author       = {Sumanta Sarkar and Habeeb Syed},
  title        = {Lightweight Diffusion Layer: Importance of {Toeplitz} Matrices},
  journal      = {{IACR} Transactions on Symmetric Cryptology},
  volume       = {2016},
  number       = {1},
  pages        = {95--113},
  year         = {2016},
  doi          = {10.46586/tosc.v2016.i1.95-113}
}

@inproceedings{ACISP:SarSye17,
  author       = {Sumanta Sarkar and Habeeb Syed},
  title        = {Analysis of {Toeplitz} {MDS} Matrices},
  editor       = {Josef Pieprzyk and Suriadi Suriadi},
  booktitle    = {{ACISP}~2017, Part~II},
  pages        = {3--18},
  publisher    = {Springer, Cham},
  year         = {2017},
  doi          = {10.1007/978-3-319-59870-3_1}
}

@article{PMH08,
  author       = {Ketan N. Patel and Igor L. Markov and John P. Hayes},
  title        = {Optimal synthesis of linear reversible circuits},
  journal      = {Quantum Information and Computation},
  volume       = {8},
  number       = {3--4},
  pages        = {282--294},
  year         = {2008},
  doi          = {10.26421/QIC8.3-4-4}
}

@inproceedings{Jiang20,
  author       = {Jiaqing Jiang and Xiaoming Sun and Shang-Hua Teng and Bujiao Wu and Kewen Wu and Jialin Zhang},
  title        = {Optimal Space-Depth Trade-Off of {CNOT} Circuits in Quantum Logic Synthesis},
  booktitle    = {{SODA}~2020},
  pages        = {213--229},
  publisher    = {{SIAM}},
  year         = {2020},
  doi          = {10.1137/1.9781611975994.13}
}

\clearpage
\raggedbottom
\appendix
\ifdefined\theHsubsection
  \renewcommand{\theHsection}{appendix.\Alph{section}}
  \renewcommand{\theHsubsection}{\theHsection.\arabic{subsection}}
\fi

\section{Illustrative Comparison of Operation-Wise and Layer-Wise Synthesis}
\label{app:operation-layer-comparison}

This appendix illustrates the difference between the operation-wise and our layer-wise construction using a simple \(4\times4\) matrix example.
Both constructions use the basic Hamming weight criterion of matrix-decomposition
synthesis~\cite{ToSC:XZLBZ20}.
Under this criterion, a candidate operation \(e\) applied to \(M\) has gain
\begin{equation}
    \operatorname{wt}(M)-\operatorname{wt}(M_e).
    \label{eq:layerwise-simple-score}
\end{equation}
Zero-gain operations are excluded, corresponding to \(p_0=0\), and all indices below start
from \(0\). For an \(n\times n\) matrix, there are \(n(n-1)\) row and \(n(n-1)\) column operations,
so evaluating all of them requires \(2n(n-1)=24\) score computations for \(n=4\).

Consider
\[
M^0=
\begin{pmatrix}
0&1&1&1\\
1&0&1&1\\
1&1&0&1\\
1&1&1&0
\end{pmatrix},
\qquad
\operatorname{wt}(M^0)=12.
\]
Every row and column operation has gain \(1\) on \(M^0\), so all \(24\) operations are tied.

\subsection{Operation-Wise Construction}
The operation-wise construction selects one of these tied operations.
Consider an operation-wise run in which random tie-breaking selects
\[
e_0:\quad R_0\leftarrow R_0\oplus R_1.
\]
Applying \(e_0\) immediately updates \(M^0\) to
\[
M^1=
\begin{pmatrix}
1&1&0&0\\
1&0&1&1\\
1&1&0&1\\
1&1&1&0
\end{pmatrix},
\qquad
\operatorname{wt}(M^1)=11.
\]
After re-evaluation on \(M^1\), the highest gain operation is
\[
e_1:\quad C_0\leftarrow C_0\oplus C_1,
\qquad
\operatorname{wt}(M^1)-\operatorname{wt}(M^1_{e_1})=3.
\]
Thus the operation-wise construction selects \(e_1\) next. 
Since \(e_1\) is a column operation and \(e_0\) a row operation, the two cannot
belong to the same feasible layer.

\subsection{Layer-Wise Construction}

In contrast to the operation-wise construction, the layer-wise construction compares feasible layers by their combined gains on the common pre-layer state. 
The maximum-layer gain is therefore \(2\). 
Likewise, consider a layer-wise run in which random tie-breaking selects the maximum-gain layer
\[
L_0=\{e_0,e_2\},
\qquad
e_2:\quad R_2\leftarrow R_2\oplus R_3.
\]
The complete layer is selected at once and its two
operations are then applied simultaneously, resulting in a matrix with a Hamming weight
of \(10\).

Repeating the two selection rules gives the following representative
matrix-reduction sequences. For operation-wise construction,
\begin{center}
\resizebox{\linewidth}{!}{%
$\displaystyle
\begin{aligned}
M^0
&=
\left(\begin{smallmatrix}
0&1&1&1\\
1&0&1&1\\
1&1&0&1\\
1&1&1&0
\end{smallmatrix}\right)
\xrightarrow{R_0\leftarrow R_0\oplus R_1}
\left(\begin{smallmatrix}
1&1&0&0\\
1&0&1&1\\
1&1&0&1\\
1&1&1&0
\end{smallmatrix}\right)
\xrightarrow{C_0\leftarrow C_0\oplus C_1}
\left(\begin{smallmatrix}
0&1&0&0\\
1&0&1&1\\
0&1&0&1\\
0&1&1&0
\end{smallmatrix}\right)
\xrightarrow{R_2\leftarrow R_2\oplus R_0}
\left(\begin{smallmatrix}
0&1&0&0\\
1&0&1&1\\
0&0&0&1\\
0&1&1&0
\end{smallmatrix}\right)
\\[2mm]
&\xrightarrow{R_1\leftarrow R_1\oplus R_2}
\left(\begin{smallmatrix}
0&1&0&0\\
1&0&1&0\\
0&0&0&1\\
0&1&1&0
\end{smallmatrix}\right)
\xrightarrow{R_3\leftarrow R_3\oplus R_0}
\left(\begin{smallmatrix}
0&1&0&0\\
1&0&1&0\\
0&0&0&1\\
0&0&1&0
\end{smallmatrix}\right)
\xrightarrow{R_1\leftarrow R_1\oplus R_3}
\left(\begin{smallmatrix}
0&1&0&0\\
1&0&0&0\\
0&0&0&1\\
0&0&1&0
\end{smallmatrix}\right)
=P.
\end{aligned}
$}
\end{center}
For layer-wise construction,
\begin{center}
\resizebox{\linewidth}{!}{%
$\displaystyle
M^0=
\left(\begin{smallmatrix}
0&1&1&1\\1&0&1&1\\1&1&0&1\\1&1&1&0
\end{smallmatrix}\right)
\xrightarrow{\substack{R_0\leftarrow R_0\oplus R_1\\R_2\leftarrow R_2\oplus R_3}}
\left(\begin{smallmatrix}
1&1&0&0\\1&0&1&1\\0&0&1&1\\1&1&1&0
\end{smallmatrix}\right)
\xrightarrow{\substack{R_1\leftarrow R_1\oplus R_2\\R_3\leftarrow R_3\oplus R_0}}
\left(\begin{smallmatrix}
1&1&0&0\\1&0&0&0\\0&0&1&1\\0&0&1&0
\end{smallmatrix}\right)
\xrightarrow{\substack{R_0\leftarrow R_0\oplus R_1\\R_2\leftarrow R_2\oplus R_3}}
\left(\begin{smallmatrix}
0&1&0&0\\1&0&0&0\\0&0&0&1\\0&0&1&0
\end{smallmatrix}\right)
=P.
$}
\end{center}

The three layer gains are \(2\), \(4\), and \(2\); the second layer combines two
operations of gain \(2\) that are evaluated on the same pre-layer matrix.
\red{Both constructions use six CNOT gates but differ in how many gates can be executed in parallel.}
In the operation-wise construction, only the index-disjoint row operations
\(R_1\leftarrow R_1\oplus R_2\) and \(R_3\leftarrow R_3\oplus R_0\) can be executed in parallel, resulting in depth \(5\) with
\(24\cdot6=144\) score computations. In contrast, the layer-wise construction achieves depth \(3\) with \(24\cdot3=72\) score computations.
\red{An exhaustive enumeration of all possible tie-breaking choices confirms that the operation-wise construction yields depth \(5\) or \(6\), whereas the layer-wise construction always yields depth \(3\).}

\section{CP-SAT-Based Global Depth Rescheduling}
\label{app:cpsat-details}

\newcommand{\CX}[4]{
  \draw[line width=0.7pt] (#1,{-0.62*#3}) -- (#1,{-0.62*#2});
  \fill (#1,{-0.62*#3}) circle (1.9pt);
  \draw[line width=0.7pt,fill=white] (#1,{-0.62*#2}) circle (0.115);
  \draw[line width=0.7pt] (#1,{-0.62*#2-0.115}) -- (#1,{-0.62*#2+0.115});
  \draw[line width=0.7pt] (#1-0.115,{-0.62*#2}) -- (#1+0.115,{-0.62*#2});
  \node[font=\scriptsize] at (#1,0.46) {#4};}
\newcommand{\Halo}[2]{\fill[#2,rounded corners=2pt]
  (#1-0.26,-2.72) rectangle (#1+0.26,0.22);}
\newcommand{\Band}[2]{\fill[keepfill,rounded corners=2pt]
  (#1,-2.76) rectangle (#2,0.26);}
  
This appendix details the CP-SAT rescheduling step described in Section~\ref{subsubsec:cpsat_depth_scheduling}, including its constraint model, solution strategy, and an illustrative example.

\subsection{Constraint Model}
\label{app:cpsat-model}

\red{Let \(\mathcal C=(e_0,\ldots,e_{m-1})\) be the CNOT gate sequence before rescheduling.}
\red{We write \(e_k=(d_k,s_k)\) for \(\CNOTgate{s_k}{d_k}\) with control qubit \(q_{s_k}\) and target qubit \(q_{d_k}\).}
\red{We omit the operation type because the row and column operations have already been converted into CNOT gates.}
\red{Let \(Q_k=\{d_k,s_k\}\) be the set of qubit indices used by \(e_k\).}

For \(i<j\), the relative order of \(e_i\) and \(e_j\) must be preserved when
\red{the target qubit of either gate is the control qubit of the other.}
We write \(i\prec j\), or equivalently \(e_i\prec e_j\), and define
\begin{equation}
i\prec j
\quad\Longleftrightarrow\quad
i<j
\ \land\
\bigl(d_i=s_j\ \lor\ s_i=d_j\bigr).
\label{eq:cpsat-precedence-relation}
\end{equation}
\red{CNOT gates that share only a control qubit or only a target qubit may be reordered, but they cannot occupy the same layer.}

Let \(U\) be a valid upper bound on the rescheduled depth.
For each \red{gate} \(e_k\), we introduce a layer variable
\(t_k\in\{0,\ldots,U-1\}\), where \(t_k\) denotes the index of the layer in
which \(e_k\) is executed.
\red{Gates} assigned the same value of \(t_k\) form one layer.
We also introduce \(\mathcal D\in\{1,\ldots,U\}\) to denote the depth of the
rescheduled circuit.
The rescheduling problem is
\begin{align}
\text{minimize}\quad
    & \mathcal D,
\label{eq:cpsat-objective}\\
\text{subject to}\quad
    & t_j\geq t_i+1,
    && \text{for every } i\prec j,
\label{eq:cpsat-precedence-constraint}\\
    & t_i\neq t_j,
    && \text{for every } 0\leq i<j\leq m-1
       \text{ with } \red{Q_i}\cap \red{Q_j}\neq\emptyset,
\label{eq:cpsat-qubit-constraint}\\
    & \mathcal D\geq t_k+1,
    && 0\leq k\leq m-1.
\label{eq:cpsat-makespan}
\end{align}
\red{Equation~\eqref{eq:cpsat-precedence-constraint} preserves the order of non-exchangeable gates, and Eq.~\eqref{eq:cpsat-qubit-constraint} ensures that each qubit participates in at most one gate per layer.}
Because the layers are indexed from zero, minimizing \(\mathcal D\)
under the last constraint gives
\[
\mathcal D=\max_{0\leq k\leq m-1}(t_k+1),
\]
which is the circuit depth.

The formulation is exact for the fixed sequence \(\mathcal C\).
Every feasible assignment defines a valid exchange-equivalent layered circuit, and every layered ordering obtainable from \(\mathcal C\) through the exchanges allowed by Property~\ref{prop:swapping_xzl} satisfies these constraints.
Therefore, the optimal value of \(\mathcal D\) is the minimum depth within the exchange-equivalence class of \(\mathcal C\).
This guarantee applies only to rescheduling the fixed \red{CNOT gates}.
A different decomposition of the same matrix may still yield a shallower circuit.
Such changes are handled by the preceding synthesis and resynthesis stages.

\subsection{Solving the Model}
\label{app:cpsat-solving}

We solve the resulting optimization model using Google OR-Tools CP-SAT~\cite{ORTools}.
\red{To accelerate the search, we take the maximum of two lower bounds.}
\red{The first is the maximum number of gates on a directed path in the precedence graph induced by \(\prec\).}
\red{The second is the maximum number of gates acting on any single qubit.}
\red{We use the depth of a greedy schedule as the upper bound \(U\) and provide its layer assignment as a solution hint.}

If the lower and upper bounds coincide, optimality follows immediately.
Otherwise, CP-SAT minimizes \(\mathcal D\) over all assignments satisfying the precedence and \red{qubit-disjointness} constraints.
An \texttt{OPTIMAL} status certifies that no schedule of smaller depth exists within the fixed-gate exchange-equivalence class.
\red{If the time limit is reached after a valid schedule has been found but before optimality is proven, CP-SAT returns \texttt{FEASIBLE}, which does not guarantee optimality.}

\red{In a separate verification run, we solved the model for each of the 77 circuits reported for \SHAL in Tables~\ref{tab:linear-circuit-comparison}, \ref{tab:cnot-depth-comparison}, and~\ref{tab:matrix-cnot-depth-comparison}, using OR-Tools 9.15 with one worker and a time limit of 180 seconds per circuit.
CP-SAT returned \texttt{OPTIMAL} in every case, certifying each reported depth within its exchange-equivalence class.}

\subsection{Illustrative Example of Depth Rescheduling}
\label{app:cpsat-example}

\begin{figure}[H]
\centering
\resizebox{0.88\linewidth}{!}{%
\begin{tikzpicture}[font=\small]

\begin{scope}[shift={(3.6,5.6)}]
  \Band{0.55}{1.15}\Band{1.35}{1.95}\Band{2.15}{2.75}
  \Band{2.95}{3.55}\Band{3.75}{4.35}
  \foreach \i in {0,1,2,3,4}{
    \draw[black!55,line width=0.6pt] (0.25,{-0.62*\i}) -- (4.65,{-0.62*\i});
    \node[font=\scriptsize,anchor=east] at (0.20,{-0.62*\i}) {$\red{q_{\i}}$};}
  \CX{0.85}{0}{1}{$e_0$}
  \CX{1.65}{4}{1}{$e_1$}
  \CX{2.45}{3}{1}{$e_2$}
  \CX{3.25}{0}{3}{$e_3$}
  \CX{4.05}{2}{3}{$e_4$}
  \foreach \x/\l in {0.85/0,1.65/1,2.45/2,3.25/3,4.05/4}{
    \node[font=\scriptsize,anchor=north,text=black!65] at (\x,-2.84) {$L_{\l}$};}
  \node[font=\small,anchor=north] at (2.45,-3.24)
    {(a) Initial circuit, $\mathcal D=5$};
\end{scope}

\draw[-{Latex[length=2.4mm]},line width=0.9pt,black!60]
  (5.10,1.80) -- (3.70,0.90);
\draw[-{Latex[length=2.4mm]},line width=0.9pt,black!60]
  (7.00,1.80) -- (8.40,0.90);

\begin{scope}[shift={(0,0)}]
  \Band{0.55}{1.15}\Band{1.35}{1.95}\Band{2.15}{2.75}\Band{2.95}{4.15}
  \foreach \i in {0,1,2,3,4}{
    \draw[black!55,line width=0.6pt] (0.25,{-0.62*\i}) -- (4.45,{-0.62*\i});
    \node[font=\scriptsize,anchor=east] at (0.20,{-0.62*\i}) {$\red{q_{\i}}$};}
  \CX{0.85}{0}{1}{$e_0$}
  \CX{1.65}{3}{1}{$e_2$}
  \CX{2.45}{0}{3}{$e_3$}
  \CX{3.25}{4}{1}{$e_1$}\CX{3.85}{2}{3}{$e_4$}
  \foreach \x/\l in {0.85/0,1.65/1,2.45/2,3.55/3}{
    \node[font=\scriptsize,anchor=north,text=black!65] at (\x,-2.84) {$L_{\l}$};}
  \node[font=\small,anchor=north] at (2.35,-3.24)
    {(b) Bidirectional greedy~\cite{zhu2023optimizing}, $\mathcal D=4$};
\end{scope}
\begin{scope}[shift={(7.6,0)}]
  \Band{0.55}{1.15}\Band{1.35}{2.55}\Band{2.75}{3.95}
  \Halo{0.85}{replacementfill}\Halo{3.05}{boundaryfill}
  \foreach \i in {0,1,2,3,4}{
    \draw[black!55,line width=0.6pt] (0.25,{-0.62*\i}) -- (4.25,{-0.62*\i});
    \node[font=\scriptsize,anchor=east] at (0.20,{-0.62*\i}) {$\red{q_{\i}}$};}
  \CX{0.85}{3}{1}{$e_2$}
  \CX{1.65}{4}{1}{$e_1$}\CX{2.25}{0}{3}{$e_3$}
  \CX{3.05}{0}{1}{$e_0$}\CX{3.65}{2}{3}{$e_4$}
  \foreach \x/\l in {0.85/0,1.95/1,3.35/2}{
    \node[font=\scriptsize,anchor=north,text=black!65] at (\x,-2.84) {$L_{\l}$};}
  \node[font=\small,anchor=north] at (2.25,-3.24)
    {(c) CP-SAT rescheduling, $\mathcal D=3$ (optimal)};
\end{scope}

\end{tikzpicture}}
\caption{Comparison of circuit depths before and after rescheduling within the exchange-equivalence class of \(\mathcal C\).}
\label{fig:cpsat-example}
\end{figure}
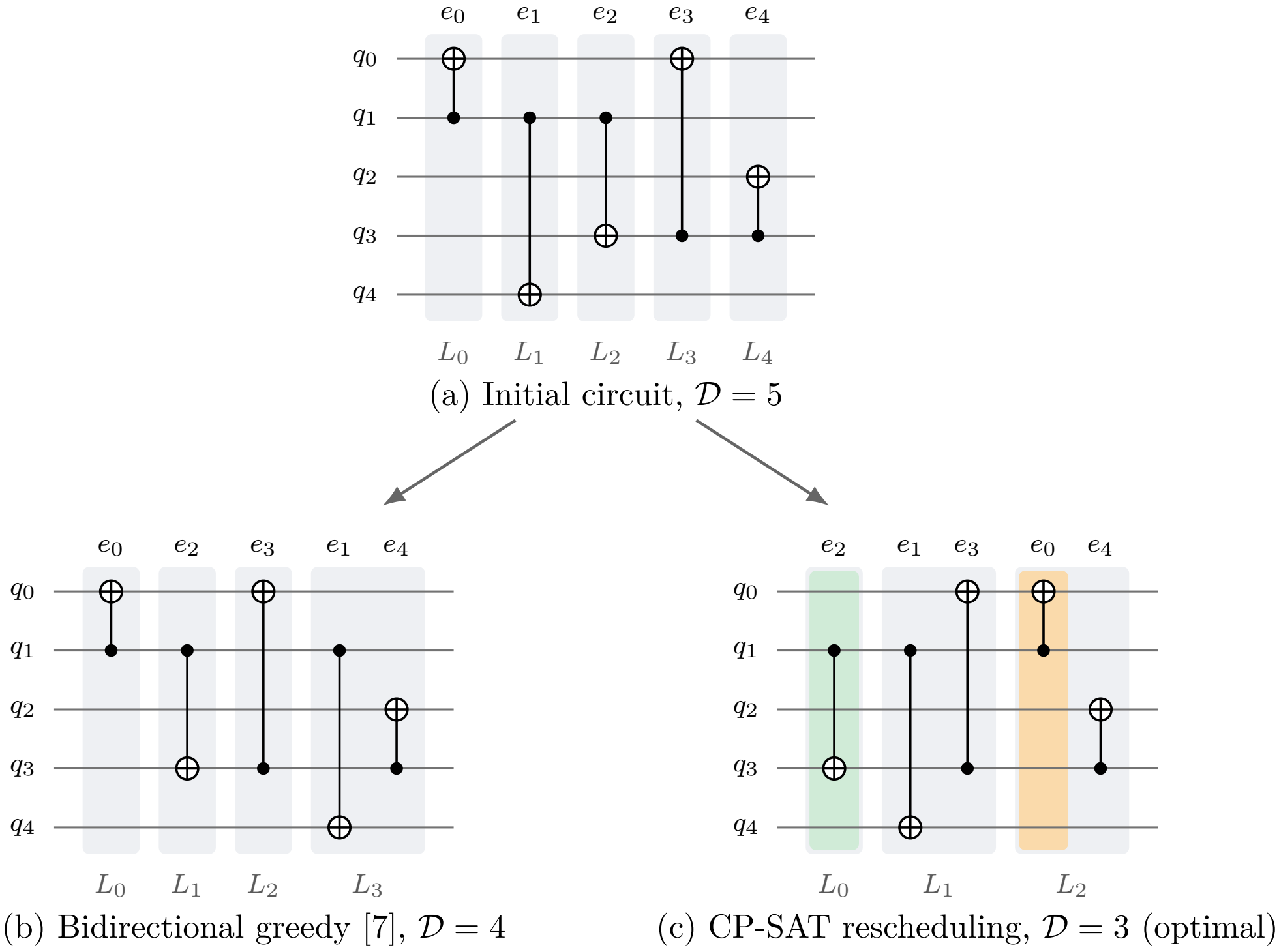

We illustrate the CP-SAT rescheduling with the following sequence
\[
\mathcal C=(e_0,\ldots,e_4)
=\bigl((0,1),(4,1),(3,1),(0,3),(2,3)\bigr).
\]
By Eq.~\eqref{eq:cpsat-precedence-relation}, the only \red{gates} that must keep their relative order are \(e_2\prec e_3\) and \(e_2\prec e_4\).
The remaining pairs are exchangeable, although those sharing \red{a qubit} cannot be placed in the same layer by Eq.~\eqref{eq:cpsat-qubit-constraint}.
\red{Each of \(q_1\) and \(q_3\) participates in three CNOT gates, so any schedule requires at least three layers.}
\red{The schedule in Figure~\ref{fig:cpsat-example}(c) attains this lower bound.}

Figure~\ref{fig:cpsat-example}(a) shows the initial circuit of depth five, in
which \(e_0\), \(e_1\), and \(e_2\) occupy separate layers because \red{they share \(q_1\)},
and \(e_3\) and \(e_4\) occupy two additional layers because \red{they share \(q_3\)}.
The bidirectional greedy procedure of~\cite{zhu2023optimizing} scans the
sequence in both directions, but always keeps the first \red{gate} in the first
layer.
Therefore, scanning forward leaves the depth at five, while scanning backward
places \(e_1\) together with \(e_4\), giving the depth-4 schedule shown in
Figure~\ref{fig:cpsat-example}(b).
This is the best such a procedure can reach.
\red{Delaying \(e_0\) to \(L_2\) yields the optimal three-layer schedule \(\{e_2\}\), \(\{e_1,e_3\}\), \(\{e_0,e_4\}\) shown in Figure~\ref{fig:cpsat-example}(c).}

\red{For 7 circuits from~\cite{ToSC:XZLBZ20}, our CP-SAT rescheduling achieves lower depths than the bidirectional greedy procedure of~\cite{zhu2023optimizing} at the same CNOT gate count.}
\red{Furthermore, CP-SAT rescheduling reduces the depth of 44 out of 112 publicly available circuits from more recent studies~\cite{ToSC:YWSZZ24,AC:ShiFen24,ToSC:XuSun26}.}

Although the CP-SAT formulation itself preserves the set of \red{gates}, the resulting reordering may expose additional simplifications.
Reduction rules such as those in Property~\ref{prop:reduction_properties}, or other circuit simplifications, can then be applied iteratively when beneficial.
Since this may be computationally expensive for large or complex circuits, such refinement is best applied selectively to already well-optimized circuits.

\section{Example of the \SHAL Algorithm}
\label{app:SHAL-algorithm-example}

We demonstrate the operation of the \SHAL algorithm using the following
invertible \(6\times6\) binary matrix:
\[
M=
\begin{pmatrix}
1&1&1&0&1&0\\
0&1&1&0&1&1\\
1&0&0&1&0&1\\
1&1&1&1&1&1\\
0&1&0&1&1&1\\
0&0&1&1&1&1
\end{pmatrix}.
\]
The initial synthesis uses the \(\Delta H_{\mathrm{sum}}\) score with \(p_0=0.9\).
\subsection{Layer-Wise Initial Circuit Synthesis}
Reducing the matrix to a permutation matrix \(P\) records the row-layer sequence
\(\mathcal L_{\mathrm r}\) and the column-layer sequence
\(\mathcal L_{\mathrm c}\).
\red{We convert the recorded row and column layers into a CNOT circuit and implement \(P\) by relabeling the output qubits.}
The resulting initial circuit \(\mathcal C_{\mathrm{init}}\) has \((\mathcal D,\red{\mathcal G})=(6,13)\).
\red{We use \(\CNOTgate{s}{d}\) for a gate with control qubit \(q_s\) and target qubit \(q_d\).}
\red{The initial circuit consists of the following layers:}
\[
\begin{aligned}
L_0={}&
\{\CNOTgate{2}{0},\;
  \CNOTgate{4}{1},\;
  \CNOTgate{5}{3}\},\\
L_1={}&
\{\CNOTgate{0}{2},\;
  \CNOTgate{3}{5}\},\\
L_2={}&
\{\CNOTgate{0}{1},\;
  \CNOTgate{3}{2}\},\\
L_3={}&
\{\CNOTgate{1}{5},\;
  \CNOTgate{0}{4}\},\\
L_4={}&
\{\CNOTgate{1}{3},\;
  \CNOTgate{2}{5}\},\\
L_5={}&
\{\CNOTgate{2}{4},\;
  \CNOTgate{3}{0}\},
\end{aligned}
\]
\red{where the outputs \(y_0,\ldots,y_5\) correspond to qubits \(q_1,q_5,q_2,q_3,q_0,q_4\), respectively.}

\subsection{Circuit Reduction}

After applying the swapping rules in Property~\ref{prop:swapping_xzl},
the sequence
\((\CNOTgate{4}{1},\allowbreak\;
   \CNOTgate{0}{1},\allowbreak\;
   \CNOTgate{0}{4})\)
is replaced by
\((\CNOTgate{0}{4},\allowbreak\;
   \CNOTgate{4}{1})\)
using \(\mathrm{(R1)}\) of Property~\ref{prop:reduction_properties}.
This replacement removes one \red{CNOT gate} without increasing the circuit depth.
The resulting reduced circuit \(\mathcal C_{\mathrm{red}}\) has \((\mathcal D,\red{\mathcal G})=(6,12)\), with
\[
\begin{aligned}
L_0={}&
\{\CNOTgate{2}{0},\;
  \CNOTgate{5}{3}\},\\
L_1={}&
\{\CNOTgate{0}{4},\;
  \CNOTgate{3}{5}\},\\
L_2={}&
\{\CNOTgate{4}{1},\;
  \CNOTgate{3}{2}\},\\
L_3={}&
\{\CNOTgate{0}{2},\;
  \CNOTgate{1}{3}\},\\
L_4={}&
\{\CNOTgate{1}{5},\;
  \CNOTgate{2}{4},\;
  \CNOTgate{3}{0}\},\\
L_5={}&
\{\CNOTgate{2}{5}\}.
\end{aligned}
\]

\subsection{Layer-Based Sliding-Window Resynthesis}

The four-layer window
\(\mathcal C_{\mathrm{old}}=(L_0,L_1,L_2,L_3)\)
is replaced by the three-layer window
\(\mathcal C_{\mathrm{new}}=(L'_0,L'_1,L'_2)\), where
\[
\begin{aligned}
L'_0={}&
\{\CNOTgate{0}{2},\;
  \CNOTgate{4}{1},\;
  \CNOTgate{3}{5}\},\\
L'_1={}&
\{\CNOTgate{5}{0},\;
  \CNOTgate{2}{1}\},\\
L'_2={}&
\{\CNOTgate{2}{4},\;
  \CNOTgate{1}{5}\}.
\end{aligned}
\]
\red{The replacement permutes the output qubit labels, so we reindex the remaining layers accordingly.}
The entire circuit after replacement and reindexing is
\[
\begin{aligned}
L'_0={}&
\{\CNOTgate{0}{2},\;
  \CNOTgate{4}{1},\;
  \CNOTgate{3}{5}\},\\
L'_1={}&
\{\CNOTgate{5}{0},\;
  \CNOTgate{2}{1}\},\\
L'_2={}&
\{\CNOTgate{2}{4},\;
  \CNOTgate{1}{5}\},\\
L'_3={}&
\{\CNOTgate{1}{3},\;
  \CNOTgate{0}{4},\;
  \CNOTgate{5}{2}\},\\
L'_4={}&
\{\CNOTgate{0}{3}\},
\end{aligned}
\]
\red{where the outputs \(y_0,\ldots,y_5\) correspond to qubits \(q_1,q_3,q_0,q_5,q_2,q_4\), respectively.}

\subsection{CP-SAT-Based Global Depth Rescheduling}

CP-SAT reschedules the eleven \red{CNOT gates} into four layers,
reducing the entire-circuit metrics from $(\mathcal{D},\red{\mathcal{G}})=(5,11)$ to \((4,11)\).
The final circuit is given by
\[
\begin{aligned}
L''_0={}&
\{\CNOTgate{0}{2},\;
  \CNOTgate{4}{1},\;
  \CNOTgate{3}{5}\},\\
L''_1={}&
\{\CNOTgate{5}{0},\;
  \CNOTgate{2}{1}\},\\
L''_2={}&
\{\CNOTgate{2}{4},\;
  \CNOTgate{1}{5},\;
  \CNOTgate{0}{3}\},\\
L''_3={}&
\{\CNOTgate{1}{3},\;
  \CNOTgate{0}{4},\;
  \CNOTgate{5}{2}\}.
\end{aligned}
\]

Table~\ref{tab:SHAL-example-final-circuit} summarizes the final circuit,
\red{with each output label \(y_i\) shown beside the last gate targeting the corresponding qubit.}

\begin{table}[!htbp]
\centering
\scriptsize
\setlength{\tabcolsep}{5pt}
\renewcommand{\arraystretch}{1.05}
\newcommand{\cnotopsix}[2]{%
\makebox[3.25cm][l]{$\CNOTgate{#2}{#1}$}%
}
\newcommand{\cnotoutsix}[3]{%
\makebox[3.25cm][l]{$\CNOTgate{#2}{#1}$\hfill $(y_{#3})$}%
}
\caption{Final circuit obtained by \SHAL for the \(6\times6\) example, with \((\mathcal D,\red{\mathcal G})=(4,11)\).}
\label{tab:SHAL-example-final-circuit}
\resizebox{0.82\linewidth}{!}{%
\begin{tabular}{c|l|c|l}
\toprule
Depth & \red{Gate} & Depth & \red{Gate} \\
\midrule
1 & \cnotopsix{2}{0}
& 3 & \cnotoutsix{5}{1}{3} \\
1 & \cnotopsix{1}{4}
& 3 & \cnotopsix{3}{0} \\
1 & \cnotopsix{5}{3}
& 4 & \cnotoutsix{3}{1}{1} \\
2 & \cnotoutsix{0}{5}{2}
& 4 & \cnotoutsix{4}{0}{5} \\
2 & \cnotoutsix{1}{2}{0}
& 4 & \cnotoutsix{2}{5}{4} \\
3 & \cnotopsix{4}{2}
&   & \\
\bottomrule
\end{tabular}%
}
\end{table}

\clearpage
\section{Zero-Gain Exploration Effects}
\label{app:Zero-gain_effects}

To isolate the effect of zero-gain exploration, we use only the \(\Delta H_{\mathrm{sum}}\) scoring function.
The matrix density is varied from \(1/8\) to \(7/8\), so that the effect of \(p_0\) can be observed across different matrix characteristics.
For each density, we use 100 fixed random invertible \(32\times32\) matrices.

For each density and \(p_0\in\{0,0.1,0.25,0.5,0.75,0.9,1\}\), we perform 1,000 independent runs of only the initial circuit search on each of 100 matrices, yielding 100,000 runs per setting and 4.9 million runs in total.

\begin{figure}[!htb]
\centering
\includegraphics[width=0.85\linewidth]{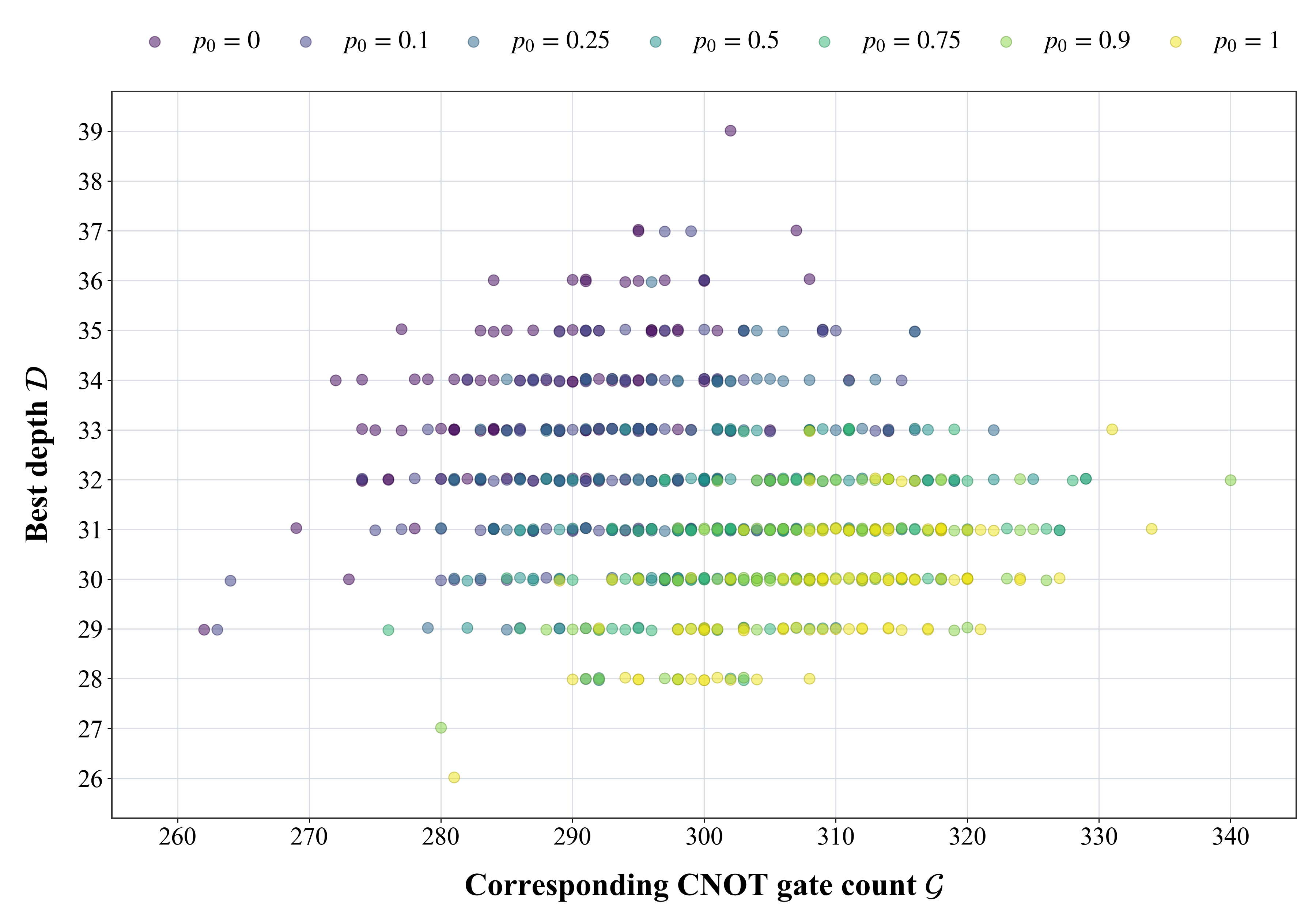}
\caption{\red{Best observed depth \(\mathcal D\) and corresponding CNOT gate count \(\mathcal G\) per matrix at density \(4/8\) for each \(p_0\).}}
\label{fig:p0-effect-32}
\end{figure}

For each matrix and \(p_0\), the best circuit is selected lexicographically by
depth and then by \red{CNOT gate count}.
We also report the percentage of runs that terminate with an empty layer at a plateau.
\red{To isolate the effect of zero-gain exploration, runs that encounter an empty layer are terminated without Gaussian elimination and counted toward the 1,000 runs per matrix.}
Figure~\ref{fig:p0-effect-32} shows the distributions of the per-matrix best \((\mathcal D,\red{\mathcal G})\) results for a density of \(4/8\), with different colors representing different \(p_0\) values.
A small vertical offset is added to distinguish overlapping points.
Table~\ref{tab:hsum-density-p0-best-dg} reports the best \((\mathcal D,\red{\mathcal G})\) results for all densities, and Table~\ref{tab:hsum-density-p0-plateau} the percentages of runs with an empty layer.

\clearpage
\begin{table}[H]
\centering
\caption{Average per-matrix lexicographic best $(\mathcal D,\red{\mathcal G})$ under the $\Delta H_{\mathrm{sum}}$ score.
For each matrix, the best circuit is selected by depth first and \red{CNOT gate count} second from 1,000 runs.}
\label{tab:hsum-density-p0-best-dg}
\small
\setlength{\tabcolsep}{3.2pt}
\resizebox{\textwidth}{!}{%
\begin{tabular}{c c c c c c c c}
\toprule
& \multicolumn{7}{c}{Matrix density} \\
\cmidrule(lr){2-8}
$p_0$ & $1/8$ & $2/8$ & $3/8$ & $4/8$ & $5/8$ & $6/8$ & $7/8$ \\
\midrule
0
& $(12.96,\,120.54)$
& $(26.07,\,228.59)$
& $(32.55,\,274.62)$
& $(33.76,\,289.23)$
& $(33.75,\,291.48)$
& $(31.66,\,279.00)$
& $(16.55,\,177.57)$ \\

0.1
& $(12.89,\,121.05)$
& $(25.47,\,231.35)$
& $(31.82,\,276.30)$
& $(32.88,\,291.63)$
& $(32.99,\,296.01)$
& $(30.95,\,281.90)$
& $(16.51,\,178.59)$ \\

0.25
& $(12.77,\,122.12)$
& $(24.91,\,233.79)$
& $(30.82,\,279.39)$
& $(32.28,\,295.55)$
& $(32.24,\,299.88)$
& $(30.00,\,284.81)$
& $(16.43,\,180.31)$ \\

0.5
& $(12.70,\,123.91)$
& $(24.29,\,238.37)$
& $(29.85,\,283.20)$
& $(31.14,\,301.78)$
& $(31.54,\,304.60)$
& $(29.39,\,291.74)$
& $(16.42,\,181.75)$ \\

0.75
& $(12.72,\,125.44)$
& $(23.97,\,242.15)$
& $(29.31,\,289.44)$
& $(30.58,\,305.59)$
& $(30.65,\,309.52)$
& $(28.73,\,294.70)$
& $(16.36,\,183.24)$ \\

0.9
& $(12.67,\,125.84)$
& $(23.81,\,243.59)$
& $(29.11,\,291.32)$
& $(30.34,\,307.44)$
& $(30.27,\,311.82)$
& $(28.62,\,295.26)$
& $(16.29,\,183.45)$ \\

1
& $(12.76,\,126.22)$
& $(23.85,\,243.91)$
& $(28.99,\,293.45)$
& $(29.86,\,309.56)$
& $(30.05,\,311.51)$
& $(28.26,\,296.77)$
& $(16.26,\,184.27)$ \\
\bottomrule
\end{tabular}%
}
\end{table}

\begin{table}[H]
\centering
\caption{Percentage of runs with an empty layer for each matrix density and
$p_0$. Each entry is calculated over 100 matrices with 1,000 runs per matrix,
for a total of 100,000 runs. The same matrices are reused for every $p_0$.}
\label{tab:hsum-density-p0-plateau}
\footnotesize
\setlength{\tabcolsep}{5pt}
\renewcommand{\arraystretch}{1.12}
\adjustbox{max width=\linewidth}{%
\begin{tabular}{c r r r r r r r}
\toprule
& \multicolumn{7}{c}{Matrix density} \\
\cmidrule(lr){2-8}
$p_0$ & $1/8$ & $2/8$ & $3/8$ & $4/8$ & $5/8$ & $6/8$ & $7/8$ \\
\midrule
0
& 0.045\%
& 9.167\%
& 43.010\%
& 47.525\%
& 47.816\%
& 36.237\%
& 0.125\% \\

0.1
& 0
& 1.804\%
& 13.945\%
& 16.402\%
& 16.483\%
& 10.956\%
& 0 \\

0.25
& 0
& 0.169\%
& 2.400\%
& 2.909\%
& 2.985\%
& 1.776\%
& 0 \\

0.5
& 0
& 0.011\%
& 0.207\%
& 0.242\%
& 0.274\%
& 0.155\%
& 0 \\

0.75
& 0
& 0.003\%
& 0.026\%
& 0.044\%
& 0.045\%
& 0.020\%
& 0 \\

0.9
& 0
& 0
& 0.010\%
& 0.016\%
& 0.015\%
& 0.011\%
& 0 \\

1
& 0
& 0
& 0.002\%
& 0.004\%
& 0.004\%
& 0.001\%
& 0 \\
\bottomrule
\end{tabular}%
}
\end{table}
Across the tested densities, the experimental results show that increasing
\(p_0\) generally shifts the best circuit distributions toward lower depth, and
the percentage of runs with an empty layer decreases sharply.
This tendency is accompanied by an increase in \red{CNOT gate count}, indicating a
trade-off between the two circuit-quality objectives.
Consequently, \(p_0\) can be chosen according to the desired balance between
depth and \red{CNOT gate count}.

\clearpage

\section{New \red{Ancilla-Free CNOT} Circuits for AES MixColumn}
\label{app:CNOT-circuit-for-AES-MixColumns}

\red{This appendix gives the complete CNOT gate sequences for our AES MixColumn circuits.}
Tables~\ref{tab:appendix_aes_mixcolumns_circuit}, \ref{tab:appendix_aes_mixcolumns_circuit_d10}, \ref{tab:appendix_aes_mixcolumns_circuit_d16}, and~\ref{tab:appendix_aes_mixcolumns_circuit_d17} list the \((9,98)\), \((10,96)\), \((16,91)\), and \red{\((17,90)\)} circuits obtained by \SHAL.
\red{Within each byte, bits are indexed from least to most significant, starting at zero.}
\red{In each table, \(\CNOTgate{s}{d}\) acts on control qubit \(q_s\) and target qubit \(q_d\).}
\red{Gates at the same depth act on disjoint pairs of qubits.}
\red{The label \((y_i)\) identifies the last gate targeting the qubit that holds output \(y_i\).}
\par\medskip
\begin{circuitstable}{.88\linewidth}
\centering
\scriptsize
\setlength{\tabcolsep}{3.0pt}
\renewcommand{\arraystretch}{0.95}
\newcommand{\cnotop}[2]{\makebox[3.15cm][l]{$\CNOTgate{#2}{#1}$}}
\newcommand{\cnotout}[3]{\makebox[3.15cm][l]{$\CNOTgate{#2}{#1}$\hfill $(y_{#3})$}}
\caption{New AES MixColumn circuit with depth 9 and 98 \red{CNOT gates}.}
\label{tab:appendix_aes_mixcolumns_circuit}
\adjustbox{max width=\linewidth,max totalheight=.365\textheight}{%
\begin{tabular}{c|l|c|l|c|l}
\toprule
Depth & \red{Gate} & Depth & \red{Gate} & Depth & \red{Gate} \\
\midrule
1 & \cnotop{23}{15} & 3 & \cnotop{12}{19} & 7 & \cnotop{9}{8} \\
1 & \cnotop{9}{25} & 3 & \cnotop{21}{5} & 7 & \cnotout{17}{24}{1} \\
1 & \cnotop{6}{30} & 3 & \cnotop{8}{16} & 7 & \cnotop{30}{21} \\
1 & \cnotop{29}{13} & 4 & \cnotop{11}{18} & 7 & \cnotout{2}{26}{26} \\
1 & \cnotop{18}{10} & 4 & \cnotop{25}{24} & 7 & \cnotout{4}{12}{12} \\
1 & \cnotop{20}{28} & 4 & \cnotop{17}{16} & 8 & \cnotout{25}{17}{25} \\
1 & \cnotop{3}{19} & 4 & \cnotout{22}{13}{14} & 8 & \cnotout{15}{7}{15} \\
1 & \cnotop{27}{11} & 4 & \cnotout{5}{20}{21} & 8 & \cnotop{8}{0} \\
1 & \cnotop{0}{24} & 4 & \cnotop{3}{31} & 8 & \cnotout{30}{22}{30} \\
1 & \cnotop{2}{26} & 4 & \cnotop{19}{15} & 8 & \cnotop{21}{29} \\
1 & \cnotop{4}{12} & 4 & \cnotout{7}{6}{31} & 8 & \cnotout{11}{3}{27} \\
2 & \cnotop{15}{31} & 4 & \cnotop{12}{23} & 8 & \cnotop{14}{6} \\
2 & \cnotop{7}{23} & 5 & \cnotop{24}{31} & 8 & \cnotop{31}{23} \\
2 & \cnotop{13}{21} & 5 & \cnotop{18}{9} & 8 & \cnotop{1}{9} \\
2 & \cnotop{25}{1} & 5 & \cnotop{20}{3} & 8 & \cnotout{19}{27}{19} \\
2 & \cnotop{5}{29} & 5 & \cnotout{16}{23}{8} & 8 & \cnotout{10}{2}{10} \\
2 & \cnotop{19}{11} & 5 & \cnotop{13}{28} & 8 & \cnotout{26}{18}{2} \\
2 & \cnotop{24}{8} & 5 & \cnotop{25}{15} & 8 & \cnotout{12}{20}{4} \\
2 & \cnotop{30}{14} & 5 & \cnotop{6}{29} & 8 & \cnotout{28}{4}{28} \\
2 & \cnotop{16}{0} & 5 & \cnotop{17}{0} & 9 & \cnotout{8}{16}{16} \\
2 & \cnotop{22}{6} & 5 & \cnotop{19}{10} & 9 & \cnotout{21}{5}{5} \\
2 & \cnotop{17}{9} & 6 & \cnotop{28}{27} & 9 & \cnotout{31}{7}{7} \\
2 & \cnotop{28}{12} & 6 & \cnotop{9}{31} & 9 & \cnotout{14}{22}{22} \\
2 & \cnotop{10}{26} & 6 & \cnotop{20}{15} & 9 & \cnotout{1}{17}{17} \\
2 & \cnotop{27}{3} & 6 & \cnotop{23}{30} & 9 & \cnotout{9}{25}{9} \\
2 & \cnotop{4}{20} & 6 & \cnotop{10}{1} & 9 & \cnotout{0}{24}{0} \\
2 & \cnotop{2}{18} & 6 & \cnotop{29}{4} & 9 & \cnotout{3}{19}{3} \\
3 & \cnotop{0}{15} & 6 & \cnotop{3}{2} & 9 & \cnotout{29}{13}{29} \\
3 & \cnotop{31}{7} & 6 & \cnotout{13}{5}{13} & 9 & \cnotout{18}{10}{18} \\
3 & \cnotop{11}{23} & 6 & \cnotout{24}{16}{24} & 9 & \cnotout{6}{30}{6} \\
3 & \cnotop{26}{25} & 7 & \cnotop{28}{31} & 9 & \cnotout{20}{28}{20} \\
3 & \cnotop{1}{17} & 7 & \cnotout{27}{11}{11} & 9 & \cnotout{23}{15}{23} \\
3 & \cnotop{14}{22} & 7 & \cnotop{15}{14} & & \\
\bottomrule
\end{tabular}%
}
\end{circuitstable}
\vfill
\begin{circuitstable}{.88\linewidth}
\centering
\scriptsize
\setlength{\tabcolsep}{3.0pt}
\renewcommand{\arraystretch}{0.95}
\newcommand{\cnotop}[2]{\makebox[3.15cm][l]{$\CNOTgate{#2}{#1}$}}
\newcommand{\cnotout}[3]{\makebox[3.15cm][l]{$\CNOTgate{#2}{#1}$\hfill $(y_{#3})$}}
\caption{New AES MixColumn circuit with depth 10 and 96 \red{CNOT gates}.}
\label{tab:appendix_aes_mixcolumns_circuit_d10}
\adjustbox{max width=\linewidth,max totalheight=.365\textheight}{%
\begin{tabular}{c|l|c|l|c|l}
\toprule
Depth & \red{Gate} & Depth & \red{Gate} & Depth & \red{Gate} \\
\midrule
1 & \cnotop{18}{2} & 3 & \cnotop{0}{7} & 7 & \cnotop{17}{25} \\
1 & \cnotop{12}{28} & 4 & \cnotop{19}{2} & 7 & \cnotop{7}{6} \\
1 & \cnotop{6}{22} & 4 & \cnotout{5}{28}{29} & 7 & \cnotop{12}{31} \\
1 & \cnotop{9}{17} & 4 & \cnotop{25}{8} & 7 & \cnotout{11}{19}{11} \\
1 & \cnotop{21}{13} & 4 & \cnotout{30}{21}{14} & 7 & \cnotop{24}{23} \\
1 & \cnotop{27}{11} & 4 & \cnotop{31}{23} & 7 & \cnotout{28}{20}{28} \\
1 & \cnotop{23}{7} & 4 & \cnotout{26}{9}{10} & 8 & \cnotout{25}{0}{1} \\
1 & \cnotop{20}{4} & 4 & \cnotop{11}{18} & 8 & \cnotout{17}{8}{17} \\
1 & \cnotop{16}{24} & 4 & \cnotop{22}{13} & 8 & \cnotop{6}{29} \\
1 & \cnotop{31}{15} & 4 & \cnotop{4}{7} & 8 & \cnotop{23}{14} \\
2 & \cnotop{22}{14} & 5 & \cnotop{8}{16} & 8 & \cnotout{31}{15}{15} \\
2 & \cnotop{11}{3} & 5 & \cnotop{2}{17} & 8 & \cnotout{4}{12}{20} \\
2 & \cnotop{13}{29} & 5 & \cnotop{21}{12} & 8 & \cnotop{10}{18} \\
2 & \cnotop{5}{21} & 5 & \cnotop{27}{31} & 8 & \cnotop{3}{27} \\
2 & \cnotop{2}{10} & 5 & \cnotout{19}{7}{3} & 9 & \cnotout{0}{24}{16} \\
2 & \cnotop{24}{8} & 5 & \cnotop{18}{1} & 9 & \cnotop{29}{21} \\
2 & \cnotop{28}{4} & 5 & \cnotop{13}{20} & 9 & \cnotout{15}{23}{31} \\
2 & \cnotop{19}{27} & 5 & \cnotop{28}{23} & 9 & \cnotout{7}{31}{7} \\
2 & \cnotop{26}{18} & 5 & \cnotop{9}{24} & 9 & \cnotop{14}{6} \\
2 & \cnotop{30}{6} & 5 & \cnotout{22}{30}{22} & 9 & \cnotout{10}{26}{26} \\
2 & \cnotop{17}{1} & 6 & \cnotop{28}{27} & 9 & \cnotout{1}{25}{25} \\
2 & \cnotop{20}{12} & 6 & \cnotout{8}{7}{0} & 9 & \cnotout{9}{17}{9} \\
2 & \cnotop{25}{9} & 6 & \cnotop{12}{3} & 9 & \cnotout{3}{19}{19} \\
2 & \cnotop{7}{15} & 6 & \cnotop{16}{24} & 9 & \cnotout{18}{2}{18} \\
3 & \cnotop{3}{19} & 6 & \cnotop{17}{31} & 9 & \cnotout{27}{11}{27} \\
3 & \cnotop{24}{31} & 6 & \cnotop{11}{23} & 9 & \cnotout{12}{28}{12} \\
3 & \cnotop{10}{26} & 6 & \cnotout{2}{26}{2} & 10 & \cnotout{29}{5}{5} \\
3 & \cnotop{4}{11} & 6 & \cnotout{20}{4}{4} & 10 & \cnotout{21}{13}{21} \\
3 & \cnotop{29}{5} & 6 & \cnotop{1}{9} & 10 & \cnotout{14}{30}{30} \\
3 & \cnotop{1}{25} & 6 & \cnotout{13}{5}{13} & 10 & \cnotout{24}{16}{8} \\
3 & \cnotop{14}{30} & 7 & \cnotout{16}{0}{24} & 10 & \cnotout{6}{22}{6} \\
3 & \cnotop{15}{22} & 7 & \cnotop{27}{10} & 10 & \cnotout{23}{7}{23} \\
\bottomrule
\end{tabular}%
}
\end{circuitstable}
\newpage
\vspace*{\fill}
\begin{circuitstable}{.88\linewidth}
\centering
\scriptsize
\setlength{\tabcolsep}{3.0pt}
\renewcommand{\arraystretch}{0.95}
\newcommand{\cnotop}[2]{\makebox[3.15cm][l]{$\CNOTgate{#2}{#1}$}}
\newcommand{\cnotout}[3]{\makebox[3.15cm][l]{$\CNOTgate{#2}{#1}$\hfill $(y_{#3})$}}
\caption{New AES MixColumn circuit with depth 16 and 91 \red{CNOT gates}.}
\label{tab:appendix_aes_mixcolumns_circuit_d16}
\adjustbox{max width=\linewidth,max totalheight=.405\textheight}{%
\begin{tabular}{c|l|c|l|c|l}
\toprule
Depth & \red{Gate} & Depth & \red{Gate} & Depth & \red{Gate} \\
\midrule
1 & \cnotop{11}{3} & 6 & \cnotop{4}{28} & 10 & \cnotout{16}{0}{8} \\
1 & \cnotop{14}{30} & 6 & \cnotout{29}{12}{13} & 11 & \cnotout{18}{10}{2} \\
1 & \cnotop{2}{18} & 6 & \cnotout{5}{13}{5} & 11 & \cnotout{31}{15}{23} \\
1 & \cnotop{21}{5} & 6 & \cnotop{18}{1} & 11 & \cnotop{9}{0} \\
1 & \cnotop{15}{7} & 6 & \cnotop{9}{8} & 11 & \cnotout{24}{8}{16} \\
1 & \cnotop{10}{26} & 6 & \cnotout{6}{14}{22} & 11 & \cnotout{11}{7}{27} \\
1 & \cnotop{4}{12} & 6 & \cnotout{26}{2}{10} & 11 & \cnotout{12}{4}{12} \\
1 & \cnotop{8}{0} & 7 & \cnotop{28}{3} & 11 & \cnotout{19}{3}{11} \\
1 & \cnotop{1}{9} & 7 & \cnotop{12}{11} & 12 & \cnotop{10}{17} \\
2 & \cnotop{3}{27} & 7 & \cnotop{20}{4} & 12 & \cnotout{15}{22}{31} \\
2 & \cnotop{30}{22} & 7 & \cnotout{30}{6}{30} & 12 & \cnotout{8}{7}{24} \\
2 & \cnotop{7}{31} & 7 & \cnotop{1}{25} & 12 & \cnotout{3}{11}{3} \\
2 & \cnotop{29}{21} & 7 & \cnotop{8}{16} & 13 & \cnotout{10}{26}{26} \\
2 & \cnotop{12}{20} & 8 & \cnotop{17}{1} & 13 & \cnotop{2}{17} \\
2 & \cnotop{9}{17} & 8 & \cnotop{21}{20} & 13 & \cnotout{0}{8}{0} \\
2 & \cnotop{0}{24} & 8 & \cnotop{3}{15} & 13 & \cnotop{7}{14} \\
3 & \cnotop{22}{6} & 8 & \cnotout{4}{27}{20} & 13 & \cnotop{22}{13} \\
3 & \cnotop{31}{23} & 8 & \cnotop{16}{31} & 14 & \cnotout{23}{7}{15} \\
3 & \cnotop{27}{19} & 8 & \cnotop{25}{0} & 14 & \cnotout{2}{18}{18} \\
3 & \cnotop{13}{29} & 8 & \cnotop{11}{19} & 14 & \cnotop{14}{13} \\
3 & \cnotop{3}{7} & 9 & \cnotop{12}{3} & 14 & \cnotout{22}{6}{6} \\
4 & \cnotop{19}{26} & 9 & \cnotop{0}{15} & 14 & \cnotout{17}{25}{25} \\
4 & \cnotop{6}{5} & 9 & \cnotout{27}{11}{19} & 15 & \cnotout{7}{15}{7} \\
4 & \cnotop{23}{30} & 9 & \cnotop{19}{31} & 15 & \cnotout{14}{30}{14} \\
4 & \cnotop{27}{31} & 9 & \cnotout{20}{28}{28} & 15 & \cnotout{25}{9}{1} \\
4 & \cnotop{0}{7} & 9 & \cnotop{24}{16} & 15 & \cnotop{13}{21} \\
5 & \cnotop{19}{18} & 10 & \cnotop{3}{10} & 16 & \cnotout{13}{29}{29} \\
5 & \cnotop{5}{4} & 10 & \cnotout{28}{12}{4} & 16 & \cnotout{9}{1}{9} \\
5 & \cnotop{6}{29} & 10 & \cnotop{15}{23} & 16 & \cnotout{21}{5}{21} \\
5 & \cnotop{30}{21} & 10 & \cnotout{1}{24}{17} &  &  \\
5 & \cnotop{26}{9} & 10 & \cnotop{11}{2} &  &  \\
\bottomrule
\end{tabular}%
}
\end{circuitstable}
\vfill
\begin{circuitstable}{.88\linewidth}
\centering
\scriptsize
\setlength{\tabcolsep}{3.0pt}
\renewcommand{\arraystretch}{0.95}
\newcommand{\cnotop}[2]{\makebox[3.15cm][l]{$\CNOTgate{#2}{#1}$}}
\newcommand{\cnotout}[3]{\makebox[3.15cm][l]{$\CNOTgate{#2}{#1}$\hfill $(y_{#3})$}}
\caption{New AES MixColumn circuit with depth \red{17} and 90 \red{CNOT gates}.}
\label{tab:appendix_aes_mixcolumns_circuit_d17}
\adjustbox{max width=\linewidth,max totalheight=.405\textheight}{%
\begin{tabular}{c|l|c|l|c|l}
\toprule
Depth & \red{Gate} & Depth & \red{Gate} & Depth & \red{Gate} \\
\midrule
1 & \red{\cnotop{11}{3}} & 6 & \red{\cnotop{29}{4}} & \red{11} & \red{\cnotout{28}{20}{20}} \\
1 & \red{\cnotop{12}{4}} & 6 & \red{\cnotout{30}{6}{14}} & \red{11} & \red{\cnotop{9}{24}} \\
1 & \red{\cnotop{1}{9}} & 6 & \red{\cnotop{26}{9}} & \red{11} & \red{\cnotop{11}{31}} \\
1 & \red{\cnotop{2}{18}} & 6 & \red{\cnotout{18}{10}{2}} & \red{12} & \red{\cnotout{11}{2}{27}} \\
1 & \red{\cnotop{13}{21}} & 6 & \red{\cnotop{5}{13}} & \red{12} & \red{\cnotop{4}{3}} \\
1 & \red{\cnotop{6}{22}} & 6 & \red{\cnotout{22}{21}{6}} & \red{12} & \red{\cnotop{31}{14}} \\
1 & \red{\cnotop{16}{24}} & \red{6} & \red{\cnotop{1}{25}} & \red{12} & \red{\cnotout{24}{16}{8}} \\
1 & \cnotop{10}{26} & 7 & \red{\cnotop{25}{0}} & \red{12} & \red{\cnotout{7}{23}{15}} \\
1 & \red{\cnotop{23}{31}} & 7 & \red{\cnotop{17}{1}} & \red{13} & \red{\cnotout{20}{4}{12}} \\
2 & \red{\cnotop{21}{5}} & 7 & \red{\cnotout{26}{2}{10}} & \red{13} & \red{\cnotop{14}{5}} \\
2 & \cnotop{31}{7} & 7 & \red{\cnotop{4}{11}} & \red{13} & \cnotout{23}{6}{7} \\
2 & \cnotop{22}{14} & 7 & \red{\cnotout{13}{12}{5}} & \red{13} & \red{\cnotop{3}{10}} \\
2 & \red{\cnotop{8}{16}} & \red{7} & \red{\cnotop{9}{16}} & \red{13} & \red{\cnotop{2}{17}} \\
2 & \red{\cnotop{9}{17}} & 8 & \cnotout{0}{8}{24} & \red{13} & \red{\cnotout{15}{31}{23}} \\
2 & \red{\cnotop{3}{27}} & 8 & \cnotop{11}{19} & 14 & \red{\cnotout{19}{3}{11}} \\
2 & \red{\cnotop{4}{28}} & \red{8} & \red{\cnotop{12}{20}} & \red{14} & \red{\cnotop{6}{5}} \\
3 & \red{\cnotop{7}{15}} & \red{8} & \red{\cnotop{16}{23}} & \red{14} & \red{\cnotout{4}{12}{4}} \\
3 & \red{\cnotop{27}{19}} & 9 & \red{\cnotout{8}{7}{0}} & \red{14} & \red{\cnotop{10}{17}} \\
3 & \red{\cnotop{14}{30}} & \red{9} & \red{\cnotop{28}{12}} & \red{14} & \red{\cnotout{2}{18}{18}} \\
3 & \cnotop{24}{31} & \red{9} & \red{\cnotout{1}{16}{17}} & \red{14} & \red{\cnotout{31}{23}{31}} \\
4 & \cnotop{30}{13} & \red{9} & \red{\cnotop{19}{23}} & \red{14} & \red{\cnotout{14}{30}{30}} \\
4 & \cnotop{19}{18} & \red{9} & \red{\cnotop{20}{27}} & 15 & \red{\cnotout{3}{11}{3}} \\
4 & \cnotop{15}{22} & \red{10} & \red{\cnotout{12}{3}{28}} & \red{15} & \red{\cnotout{6}{22}{22}} \\
4 & \cnotop{27}{23} & \red{10} & \red{\cnotop{24}{8}} & \red{15} & \cnotout{17}{25}{25} \\
4 & \cnotop{0}{24} & \red{10} & \red{\cnotout{27}{11}{19}} & \red{15} & \red{\cnotout{10}{26}{26}} \\
4 & \cnotop{3}{31} & \red{10} & \red{\cnotop{23}{15}} & \red{15} & \cnotout{5}{29}{29} \\
5 & \red{\cnotop{18}{1}} & \red{10} & \red{\cnotop{21}{28}} & \red{16} & \cnotout{25}{9}{1} \\
5 & \red{\cnotop{19}{26}} & \red{10} & \red{\cnotop{16}{31}} & \red{16} & \cnotout{29}{21}{13} \\
5 & \cnotop{13}{29} & \red{11} & \red{\cnotout{16}{0}{16}} & \red{17} & \cnotout{9}{1}{9} \\
5 & \red{\cnotop{22}{30}} & \red{11} & \red{\cnotop{3}{7}} & \red{17} & \cnotout{21}{13}{21} \\
\bottomrule
\end{tabular}%
}
\end{circuitstable}

\vfill
\newpage

\section{Detailed Circuit Comparisons}
\label{app:detailed-circuit-comparisons}
\begingroup\small

Tables~\ref{tab:linear-circuit-comparison}, \ref{tab:cnot-depth-comparison},
and~\ref{tab:matrix-cnot-depth-comparison} cover 73 targets, including \red{59 with previously reported ancilla-free CNOT circuits}.
For each of these targets, we compare \SHAL with the prior \red{ancilla-free CNOT} circuit of the lowest depth.
Accordingly, the 73 targets are classified as follows.
\begin{enumerate}
\setlength{\parsep}{0pt}
\setlength{\itemsep}{0pt}
\setlength{\parskip}{0pt}
\item \textbf{\SHAL reduces the depth (45 targets).}
    While reducing the depth, \SHAL also reduces the \red{CNOT gate count} for 37 of these
    targets and preserves it for one, whereas it increases the \red{CNOT gate count} for the
    other seven.
\item \textbf{\SHAL matches the depth (14 targets).}
  At the same depth, \SHAL reduces the \red{CNOT gate count} for three of these targets
  and attains the same \red{CNOT gate count} for the other 11.
\item \textbf{\SHAL provides the first \red{ancilla-free CNOT} circuits (14 targets).}
No \red{such circuits} have been reported previously for these targets.
\end{enumerate}
For all 59 targets in the first two groups, \SHAL improves or matches the best reported \(\mathcal D\red{\mathcal G}\) value.

\par\endgroup
\subsection{Linear Components in Block Ciphers and Hash Functions}
\label{app:other-primitives}
\begingroup\small

Table~\ref{tab:cnot-depth-comparison} compares the results for 30 linear components used in block ciphers and hash functions.
The benchmark set includes algorithms adopted as national standards in Korea, China, Russia, and Ukraine, as well as algorithms standardized by ISO/IEC.
For every component with prior \red{ancilla-free CNOT} circuits, \SHAL achieves the same or a lower depth than the best prior result, and for several components, it reduces both the depth and the \red{CNOT gate count} of the lowest-depth prior circuit.
Notably, \SHAL improves on the depth records recently reported by Xu and Sun in ToSC~2026~\cite{ToSC:XuSun26} for Whirlwind~\(M_0\) and \(M_1\), while substantially reducing the corresponding \red{CNOT gate counts}: \((\mathcal D,\red{\mathcal G})\) decreases from \((17,200)\) to \((12,170)\) and from \((19,241)\) to \((12,148)\), respectively.
To the best of our knowledge, the table also presents the first reported \red{ancilla-free CNOT circuits for five 64-qubit targets, namely} Fox MU8, Gr{\o}stl, Kalyna, Streebog, and Whirlpool.
\par\endgroup
\medskip
\begin{circuitstable}{\linewidth}
\centering
\scriptsize
\caption{Circuit comparison for linear components of various block ciphers and hash functions.}
\label{tab:cnot-depth-comparison}

\setlength{\tabcolsep}{1pt}
\renewcommand{\arraystretch}{.94}

\adjustbox{width=.98\linewidth,max totalheight=.382\textheight}{%
\begin{tabular}{@{}lccccccc@{}}
\toprule
\multirow{2}{*}{Primitive}
& \multirow{2}{*}{$\mathcal{W}$}
& \multicolumn{6}{c}{Circuit metrics $(\mathcal{D},\red{\mathcal{G}},\mathcal{D}\red{\mathcal{G}})$} \\
\cmidrule(lr){3-8}
&
& \cite{ToSC:XZLBZ20}
& \cite{zhu2023optimizing}
& \cite{ToSC:YWSZZ24}
& \cite{AC:ShiFen24}
& \cite{ToSC:XuSun26}
& \textbf{This work} \\
\midrule

JOLTIK
& 16
& $(20,44,880)$
& $(17,44,748)$
& $(9,48,432)$
& $(7,52,364)$
& $(8,52,416)$
& $\mathbf{(7,48,336)}$ \\

LED
& 16
& $(16, 44, 704)$\textsuperscript{1} & -- & $(10, 47, 470)$\textsuperscript{1} & -- & --
& $\mathbf{(8,49,392)}$ \\

Midori
& 16
& $(3,24,72)$
& $(3,24,72)$
& $(4,24,96)$
& $(3,24,72)$
& $(3,24,72)$
&$(3,24,72)$ \\

PRIDE L0
& 16
& $(3,24,72)$
& $(3,24,72)$
& --
& $(3,24,72)$
& $(3,24,72)$
&$(3,24,72)$ \\

PRIDE L1
& 16
& $(5,24,120)$
& $(5,24,120)$
& --
& $(3,24,72)$
& -- 
&$(3,24,72)$ \\

PRIDE L2
& 16
& $(5,24,120)$
& $(5,24,120)$
& --
& $(3,24,72)$
& -- 
&$(3,24,72)$ \\

PRIDE L3
& 16
& $(5,24,120)$
& $(5,24,120)$
& --
& $(3,24,72)$
& $(4,24,96)$
&$(3,24,72)$ \\

PRINCE $M_0$
& 16
& $(6,24,144)$
& $(6,24,144)$
& --
& $(3,24,72)$
& $(4,28,112)$
&$(3,24,72)$ \\

PRINCE $M_1$
& 16
& $(6,24,144)$
& $(6,24,144)$
& --
& $(3,24,72)$
& $(4,28,112)$
&$(3,24,72)$ \\

QARMA64
& 16
& $(6,24,144)$
& $(5,24,120)$
& --
& $(3,24,72)$
& $(3,24,72)$
&$(3,24,72)$ \\

SKINNY64
& 16
& $(3,12,36)$
& $(3,12,36)$
& --
& $(3,12,36)$
& -- 
&$(3,12,36)$ \\

SmallScale AES
& 16
& $(20,43,860)$
& $(19,43,817)$
& $(10,46,460)$
& $(10,62,620)$
& $(8,53,424)$
& $\mathbf{(7,53,371)}$ \\

\midrule

ANUBIS
& 32
& $(26,99,2574)$
& $(20,98,1960)$
& $(14,102,1428)$
& $(10,119,1190)$
& $(10,117,1170)$
& $\mathbf{(9,103,927)}$ \\

CLEFIA $M_0$
& 32
& $(30,98,2940)$
& $(27,98,2646)$
& $(15,105,1575)$
& $(10,110,1100)$
& $(10,120,1200)$
& $\mathbf{(9,104,936)}$ \\

CLEFIA $M_1$
& 32
& $(21,103,2163)$
& $(16,103,1648)$
& $(13,106,1378)$
& $(10,128,1280)$
& $(11,124,1364)$
& $\mathbf{(9,107,963)}$ \\

Fox MU4
& 32
& $(55,136,7480)$
& $(48,136,6528)$
& $(31,161,4991)$
& $(21,265,5565)$
& -- 
& $\mathbf{(13,133,1729)}$ \\

QARMA128
& 32
& $(6,48,288)$
& $(5,48,240)$
& $(5,48,240)$
& $(3,48,144)$
& $(7,96,672)$
&$(3,48,144)$ \\

SM4 $L$
& 32
& $(20, 82, 1640)$\textsuperscript{2} & -- & -- & -- & --
& $\mathbf{(7,96,672)}$ \\

SM4 $L'$
& 32
& $(53, 78, 4134)$\textsuperscript{3} & -- & -- & -- & -- 
& $\mathbf{(11,98,1078)}$ \\

Twofish
& 32
& $(37,111,4107)$
& $(29,111,3219)$
& $(22,113,2486)$
& $(15,175,2625)$
& -- 
& $\mathbf{(11,131,1441)}$ \\

Whirlwind $M_0$
& 32
& $(65,183,11895)$
& $(51,183,9333)$
& $(46,249,11454)$
& $(28,331,9268)$
& $(17,200,3400)$
& $\mathbf{(12,170,2040)}$ \\

Whirlwind $M_1$
& 32
& $(69,190,13110)$
& $(54,190,10260)$
& $(50,264,13200)$
& $(22,290,6380)$
& $(19,241,4579)$
& $\mathbf{(12,148,1776)}$ \\

\midrule

Camellia\textsuperscript{\(\dagger\)}
& 64
& -- & -- & -- & -- & --
& ${(4,128,512)}$ \\

Fox MU8
& 64
& -- & -- & -- & -- & -- 
& $\mathbf{(64,1025,65600)}$ \\

Gr{\o}stl
& 64
& -- & -- & -- & -- & --
& $\mathbf{(19,440,8360)}$ \\

Kalyna
& 64
& -- & -- & -- & -- & -- 
& $\mathbf{(52,833,43316)}$ \\

KHAZAD
& 64
& $(54,366,19764)$
& $(30,366,10980)$
& -- & -- & --
& $\mathbf{(17,412,7004)}$ \\

Streebog
& 64
& -- & -- & -- & -- & -- 
& $\mathbf{(72,1256,90432)}$ \\

Whirlpool
& 64
& -- & -- & -- & -- & -- 
& $\mathbf{(53,906,48018)}$ \\

\midrule

ARIA
& 128
& $(17,376,6392)$\textsuperscript{4}
& -- & -- & -- & --
& $\mathbf{(7,384,2688)}$ \\
\bottomrule
\end{tabular}%
}

\par\smallskip
\begin{minipage}{\linewidth}
\scriptsize
Boldface indicates either an improvement over the best previously reported \(\red{\mathcal D\mathcal G}\) value or a first reported \red{ancilla-free CNOT} circuit.\\
Superscripts \(1\)--\(4\) indicate results obtained using the method identified in the corresponding column and subsequently reported in \cite{INDOCRYPT:WJBCLC25}, \cite{lin2023quantum}, \cite{zou2022new}, and \cite{SVCC:OJYS24}, respectively.\\
\textsuperscript{\(\dagger\)}
The \red{ancilla-free CNOT} circuit reported in~\cite{zou2022some} corresponds to
\((\mathcal D,\red{\mathcal G})=(4,128)\); the synthesis method is not specified.
\par
\end{minipage}

\end{circuitstable}

\newpage
\subsection{Other Diffusion Matrices}
\label{app:standalone-diffusion-matrices}

Table~\ref{tab:matrix-cnot-depth-comparison} compares \red{ancilla-free CNOT circuits} for 29 diffusion matrices proposed in prior studies.
For the involutory diffusion matrix of width 64~\cite{FSE:SKOP15}, \SHAL improves on the best prior depth while also reducing the corresponding \red{CNOT gate count}: \((\mathcal D,\red{\mathcal G})\) decreases from \((22,484)\) to \((16,392)\). Compared with the lowest prior \red{CNOT gate count}, \SHAL reduces the depth from \(37\) to \(16\) at the cost of increasing the \red{CNOT gate count} from \(348\) to \(392\).
\par
For the other five diffusion matrices of the same width, \SHAL provides the first reported \red{ancilla-free CNOT} circuits, addressing the efficiency limitations previously reported for large $64\times64$ instances.
For all 24 matrices with \red{previously reported ancilla-free CNOT circuits}, \SHAL achieves a smaller
\(\mathcal D\red{\mathcal G}\) value than every previously reported circuit.
\par
\bigskip
\begin{circuitstable}{\linewidth}
\centering
\scriptsize
\caption{Circuit comparison for diffusion matrices.}
\label{tab:matrix-cnot-depth-comparison}

\begingroup
\setlength{\tabcolsep}{2.7pt}
\renewcommand{\arraystretch}{1.15}

\adjustbox{width=.96\linewidth,max totalheight=.68\textheight}{%
\begin{tabular}{@{}llcccccc@{}}
\toprule
\multirow{2}{*}{Matrix}
& \multirow{2}{*}{$\mathcal{W}$}
& \multicolumn{6}{c}{Circuit metrics $(\mathcal{D},\red{\mathcal{G}},\mathcal{D}\red{\mathcal{G}})$} \\
\cmidrule(lr){3-8}
&
& \cite{ToSC:XZLBZ20}
& \cite{zhu2023optimizing}
& \cite{ToSC:YWSZZ24}
& \cite{AC:ShiFen24}
& \cite{ToSC:XuSun26}
& \textbf{This work} \\
\midrule

\multicolumn{8}{c}{%
\textit{$4 \times 4$ matrices over $\mathrm{GL}(4,\mathbb{F}_{2})$}} \\
\midrule

\cite{C:BeiKraLea16}
& 16
& $(23,41,943)$
& $(21,41,861)$
& $(10,43,430)$
& $(10,59,590)$
& $(11,70,770)$
& $\mathbf{(8,46,368)}$ \\

\cite{ToSC:JPST17}
& 16
& $(24,41,984)$
& $(18,41,738)$
& $(9,45,405)$
& $(9,49,441)$
& --
& $\mathbf{(8,44,352)}$ \\

\cite{FSE:LiuSim16}
& 16
& $(27,44,1188)$
& $(26,44,1144)$
& $(12,49,588)$
& $(11,63,693)$
& $(10,68,680)$
& $\mathbf{(8,52,416)}$ \\

\cite{FSE:LiWan16}
& 16
& $(29,44,1276)$
& $(27,44,1188)$
& $(12,48,576)$
& $(11,62,682)$
& $(10,65,650)$
& $\mathbf{(8,52,416)}$ \\

\cite{FSE:SKOP15}
& 16
& $(25,44,1100)$
& $(22,44,968)$
& $(11,47,517)$
& $(11,59,649)$
& $(8,58,464)$
& $\mathbf{(7,50,350)}$ \\

\cite{SarSye16}
& 16
& $(22,41,902)$
& --
& --
& --
& --
& $\mathbf{(8,47,376)}$ \\

\midrule

\cite{ToSC:JPST17} (Involutory)
& 16
& $(15,41,615)$
& $(14,41,574)$
& --
& $(9,54,486)$
& --
& $\mathbf{(7,45,315)}$ \\

\cite{FSE:LiWan16} (Involutory)
& 16
& $(27,44,1188)$
& $(25,44,1100)$
& --
& $(7,52,364)$
& $(9,59,531)$
& $\mathbf{(7,48,336)}$ \\

\cite{FSE:SKOP15} (Involutory)
& 16
& $(19,44,836)$
& $(16,44,704)$
& --
& $(7,52,364)$
& $(8,52,416)$
& $\mathbf{(7,48,336)}$ \\

\cite{SarSye16} (Involutory)
& 16
& $(12,38,456)$
& $(11,38,418)$
& --
& $(8,46,368)$
& --
& $\mathbf{(6,42,252)}$ \\

\midrule

\multicolumn{8}{c}{%
\textit{$4 \times 4$ matrices over $\mathrm{GL}(8,\mathbb{F}_{2})$}} \\
\midrule

\cite{C:BeiKraLea16}
& 32
& $(56,114,6384)$
& $(47,114,5358)$
& $(26,132,3432)$
& $(18,208,3744)$
& $(18,226,4068)$
& $\mathbf{(13,135,1755)}$ \\

\cite{ToSC:JPST17}
& 32
& $(26,82,2132)$
& $(22,82,1804)$
& $(13,86,1118)$
& $(9,100,900)$
& --
& $\mathbf{(8,90,720)}$ \\

\cite{FSE:LiuSim16}
& 32
& $(67,121,8107)$
& $(54,121,6534)$
& $(29,136,3944)$
& $(21,235,4935)$
& $(17,207,3519)$
& $\mathbf{(13,147,1911)}$ \\

\cite{FSE:LiWan16}
& 32
& $(55,110,6050)$
& $(42,104,4368)$
& $(27,129,3483)$
& $(13,164,2132)$
& $(16,185,2960)$
& $\mathbf{(11,120,1320)}$ \\

\cite{FSE:SKOP15}
& 32
& $(23,90,2070)$
& $(20,90,1800)$
& $(14,96,1344)$
& $(10,112,1120)$
& $(9,116,1044)$
& $\mathbf{(7,104,728)}$ \\

\cite{SarSye16}
& 32
& $(47,114,5358)$
& $(40,114,4560)$
& $(26,147,3822)$
& $(20,218,4360)$
& --
& $\mathbf{(13,137,1781)}$ \\

\midrule

\cite{ToSC:JPST17} (Involutory)
& 32
& $(18,83,1494)$
& $(14,83,1162)$
& $(11,85,935)$
& $(9,102,918)$
& --
& $\mathbf{(7,92,644)}$ \\

\cite{FSE:LiWan16} (Involutory)
& 32
& $(19,87,1653)$
& $(19,87,1653)$
& $(11,96,1056)$
& $(8,99,792)$
& $(8,110,880)$
& $\mathbf{(7,96,672)}$ \\

\cite{FSE:SKOP15} (Involutory)
& 32
& $(18,91,1638)$
& $(16,91,1456)$
& $(13,94,1222)$
& $(8,101,808)$
& $(8,104,832)$
& $\mathbf{(7,96,672)}$ \\

\cite{SarSye16} (Involutory)
& 32
& $(19,93,1767)$
& $(18,93,1674)$
& $(13,98,1274)$
& $(10,121,1210)$
& --
& $\mathbf{(8,102,816)}$ \\

\midrule

\multicolumn{8}{c}{%
\textit{$8 \times 8$ matrices over $\mathrm{GL}(4,\mathbb{F}_{2})$}} \\
\midrule

\cite{FSE:SKOP15}
& 32
& $(59,170,10030)$
& $(49,170,8330)$
& $(48,249,11952)$
& $(28,349,9772)$
& $(20,230,4600)$
& $\mathbf{(15,177,2655)}$ \\

\cite{ACISP:SarSye17}
& 32
& $(54,183,9882)$
& $(44,183,8052)$
& $(49,247,12103)$
& $(29,351,10179)$
& --
& $\mathbf{(18,203,3654)}$ \\

\midrule

\cite{FSE:SKOP15} (Involutory)
& 32
& $(47,185,8695)$
& $(37,185,6845)$
& $(46,248,11408)$
& $(29,337,9773)$
& $(23,261,6003)$
& $\mathbf{(11,158,1738)}$ \\

\midrule

\multicolumn{8}{c}{%
\textit{$8 \times 8$ matrices over $\mathrm{GL}(8,\mathbb{F}_{2})$}} \\
\midrule

\cite{C:BeiKraLea16}
& 64
& --
& --
& --
& --
& --
& $\mathbf{(52,959,49868)}$ \\

\cite{FSE:LiuSim16}
& 64
& --
& --
& --
& --
& --
& $\mathbf{(51,861,43911)}$ \\

\cite{FSE:SKOP15}
& 64
& --
& --
& --
& --
& --
& $\mathbf{(56,967,54152)}$ \\

\cite{ACISP:SarSye17}
& 64
& --
& --
& --
& --
& --
& $\mathbf{(\red{67},1335,\red{89445})}$ \\

\midrule

\cite{ToSC:JPST17} (Involutory)
& 64
& --
& --
& --
& --
& --
& $\mathbf{(54,937,50598)}$ \\

\cite{FSE:SKOP15} (Involutory)
& 64
& $(50,348,17400)$
& $(37,348,12876)$
& --
& $(22,484,10648)$
& --
& $\mathbf{(16,392,6272)}$ \\

\bottomrule
\end{tabular}%
}

\endgroup
\end{circuitstable}

\end{document}